\documentclass[%
reprint,
superscriptaddress,
amsmath,amssymb,
aps,longbibliography,
prx,
]{revtex4-2}

\usepackage{graphicx}
\usepackage{verbatim}
\usepackage[version=4]{mhchem}
\usepackage{xcolor}
\usepackage{tabularx}
\usepackage{booktabs}
\usepackage[normalem]{ulem}
\usepackage{pdfpages}
\usepackage{pgffor}
\usepackage{capt-of}

\usepackage{siunitx}
\usepackage{booktabs}
\usepackage{threeparttable}
\usepackage{longtable} 
\usepackage{multirow}
\usepackage{array}
\usepackage{tabularx}
\usepackage{adjustbox}

\usepackage{tikz}
\usetikzlibrary{positioning, arrows.meta, shapes.geometric, calc}

\usepackage{tikz}
\usepackage{amsmath}
\usepackage{amssymb}
\usetikzlibrary{positioning, arrows.meta, fit, calc, backgrounds, shapes.geometric}

\renewcommand{\selectlanguage}[1]{}

\newif\ifhighlight
\highlighttrue

\newcommand{\editor}[2]{%
  \expandafter\newcommand\csname #1note\endcsname[1]{%
  \textcolor{#2}{(\textbf{#1note:} \textsc{##1})}}%
  \expandafter\newcommand\csname #1\endcsname[1]{%
  \ifhighlight\textcolor{#2}{##1} \else ##1\fi}%
  \expandafter\newcommand\csname #1add\endcsname[1]{%
  \textcolor{#2}{##1}}%
  \expandafter\newcommand\csname #1cancel\endcsname[1]{%
  \ifhighlight\textcolor{#2}{\sout{##1}}\fi}%
  \expandafter\newcommand\csname #1change\endcsname[2]{%
  \ifhighlight\textcolor{#2}{\sout{##1} ##2}\else ##2\fi}%
  \newenvironment{#1text}{\ifhighlight\color{#2}\fi}{\color{black}}
}
\definecolor{tangerine}{rgb}{0.944,0.522,0}
\definecolor{verde}{rgb}{0.,0.6,0}

\editor{resub}{cyan}
\editor{MC}{purple}
\editor{CM}{tangerine}
\editor{MF}{green}

\makeatletter
\def\newlabel#1#2{\@newl@bel r{#1}{#2}\@newl@bel r{SI-#1}{#2}\@newl@bel r{main-#1}{#2}}
\let\SIhangfromsection\@hangfrom@section
\let\SIsectioncntformat\@sectioncntformat
\let\SIthesubsection\thesubsection
\let\SIthesubsubsection\thesubsubsection
\makeatother

\makeatletter
\AtBeginDocument{\let\LS@rot\@undefined}
\makeatother

\begin{document}

\title{Universal machine-learning potentials for solvation chemistry with r$^2$SCAN accuracy}

\author{Markus~Fasching}
\affiliation{Laboratory of Computational Science and Modeling, Institut des Mat\'eriaux, \'Ecole Polytechnique F\'ed\'erale de Lausanne, 1015 Lausanne, Switzerland}

\author{Qianjun~Xu}
\affiliation{Laboratory of Computational Science and Modeling, Institut des Mat\'eriaux, \'Ecole Polytechnique F\'ed\'erale de Lausanne, 1015 Lausanne, Switzerland}

\author{Natalie~E.~Hooven}
\affiliation{Laboratory of Computational Science and Modeling, Institut des Mat\'eriaux, \'Ecole Polytechnique F\'ed\'erale de Lausanne, 1015 Lausanne, Switzerland}

\author{Rosa~Verni}
\affiliation{Laboratory of Computational Science and Modeling, Institut des Mat\'eriaux, \'Ecole Polytechnique F\'ed\'erale de Lausanne, 1015 Lausanne, Switzerland}

\author{Simin~Liu}
\affiliation{Laboratory of Computational Science and Modeling, Institut des Mat\'eriaux, \'Ecole Polytechnique F\'ed\'erale de Lausanne, 1015 Lausanne, Switzerland}

\author{Cesare~Malosso}
\email{cesare.malosso@epfl.ch}
\affiliation{Laboratory of Computational Science and Modeling, Institut des Mat\'eriaux, \'Ecole Polytechnique F\'ed\'erale de Lausanne, 1015 Lausanne, Switzerland}

\author{Michele~Ceriotti}
\email{michele.ceriotti@epfl.ch}
\affiliation{Laboratory of Computational Science and Modeling, Institut des Mat\'eriaux, \'Ecole Polytechnique F\'ed\'erale de Lausanne, 1015 Lausanne, Switzerland}

\newcommand{\CSM}[1]{{\color{red}#1}}

\date{\today}

\begin{abstract}
Solvation determines the thermodynamics, reactivity and transport of essentially every liquid-phase process.
Conformational sampling, the balance of ionic and dispersion interactions and bond-breaking events challenge both ``universal'' machine-learning potentials and the electronic-structure methods they are trained on, whose accuracy in solution is rarely tested beyond a handful of systems.
To assess both, we generate MAD-SOL, a combinatorial dataset of realistic solution configurations covering 17 solvents, 78 cations and 35 anions, computed with r$^2$SCAN, the level of theory of the MAD-1.5 dataset,
and compare the zero-shot universal potential PET-MAD-1.5 with PET-SOL, fine-tuned on MAD-SOL.
Solvation-specific data dramatically improve the test-set accuracy, so that PET-SOL simulations act as a proxy for the reference energetics and allow a direct comparison with experiment for the hydration of 31 monatomic ions, 1\,M electrolyte solutions, molecular liquids, deep eutectic solvents and the autoionization of water.
PET-MAD-1.5 is mostly qualitatively correct, and usually closer to its quantum target than the target is to experiment.
r$^2$SCAN captures hydration structure and its trends across the periodic table and, with a D3 dispersion correction, the densities and viscosities of organic liquids, but underestimates the p$K_\mathrm{w}$ of water, which fine-tuning on a hybrid functional brings close to experiment.
This paints a very positive picture for the field, in which universal models can be used with confidence to tackle subtle out-of-domain questions, and can be made much more accurate using a carefully curated but computationally affordable problem-specific dataset, which is especially useful when the underlying level of electronic structure theory is not sufficiently accurate for the problem at hand.

\end{abstract}

\maketitle

\section{Introduction}
From electrolytes and batteries to separations, homogeneous catalysis and pharmaceutical formulation, the behavior of a solute in a liquid is set as much by its surrounding solvent as by the solute itself~\cite{Reichardt2010,Marcus2015,Xu2004,Dyson2016}. Relevant quantities, such as coordination numbers, water-exchange rates, activity coefficients and ionic mobilities, are not properties of a single molecule but emergent properties of the first solvation shell and of its exchange with the bulk~\cite{ohtaki_structure_1993,helm_inorganic_2005,impey_hydration_1983,robinson_electrolyte_1959}. Molecular Dynamics (MD) simulations are an important tool for studying solvation on an atomistic level~\cite{Banerjee2024}. However, resolving macroscopic observables demands statistics gathered over hundreds of atoms and nanosecond time scales, at an accuracy that still balances ion--solvent, solvent--solvent and dispersion interactions correctly. No established approach reaches that regime. On one side,  classical force fields reach the necessary size and length scales, and optimized parameterizations now cover most of the periodic table, including the alkali, alkaline-earth, halide and lanthanide ions~\cite{joung_determination_2008,li_systematic_2015,li_taking_2014,li_parameterization_2015,zeron_force_2019,blazquez_madrid-2019_2022, migliorati_development_2017,Lin2026}. These models are, however, fitted almost exclusively to thermodynamic and structural targets, with water-exchange kinetics constrained for only a handful of ions~\cite{mamatkulov_force_2018,grotz_optimized_2022}, and they treat polarization and charge transfer only effectively. A force field that reproduces the first-shell structure may therefore still misrepresent the exchange barriers that govern residence times. \emph{Ab initio} molecular dynamics (AIMD) avoids these assumptions by treating ion--water polarization and many-body effects explicitly, but it is typically limited to a few hundred atoms and tens to hundreds of picoseconds, suffering from insufficient sampling or finite-size effects \cite{wang_density_2020}. Data-driven many-body potentials fitted to coupled-cluster references offer an accurate alternative: building on MB-pol for water~\cite{medd+14jctc}, the MB-nrg potentials of Paesani and co-workers describe the hydration structure, vibrational spectra and hydration free energies of the alkali-metal and halide ions~\cite{savoj_molecular_2024,agnew_molecular_2025,rashmi2025,saha2026}, the distribution of halides at the air/water interface~\cite{agnew2026} and even solvated peptides~\cite{zhou2025}; see Ref.~\cite{paesani2026} for a recent review. Because each new species, together with its two- and three-body interactions with every partner, has to be fitted individually, and molecular identities are fixed, this route has so far been restricted to a handful of chemically well-defined, non-reactive systems.

Machine-learned interatomic potentials (MLIPs) promise both accuracy and speed. The approach has been available for quite some time to fit dedicated, high-accuracy potentials to an individual salt~\cite{Zhang2022,Avula2023,falkner2026}, usually from trajectory snapshots of that system. More recently, universal models have been fitted over a broad chemical space, e.g. PET-MAD~\cite{mazi+25ncomm,malosso_high-quality_2026}, MACE-MP-0~\cite{bata+25jcp}, and more recently MACE-POLAR-1~\cite{batatia_mace-polar-1_2026}, which adds explicit long-range electrostatics and was shown to describe several solvated systems. Universal machine-learned interatomic potentials (uMLIPs) are transferable by construction and, when trained on a single, consistent level of theory, act as a surrogate of that reference across the periodic table at a cost that allows converged sampling. They therefore offer the opportunity to study solvation systematically, both as simulation engines in their own right and as probes of the electronic-structure method they were trained on. Their training sets, however, contain few, if any, dense, highly coordinated liquid structures, and solvation is not the regime they were optimized for. Whether this omission actually limits them is an open question, the first of two this work aims to answer: does describing solvation chemistry require solvation-specific training data, or is chemical diversity alone enough?

The second question concerns the reference electronic structure method. Every \emph{ab initio} route, MLIPs included, relies on the choice of an electronic-structure method, which for condensed-phase simulations is almost always a density functional. How accurate a given functional is for solution chemistry is, however, surprisingly poorly established. AIMD benchmarks cover only a few systems and short trajectories, so functional errors are confounded with sampling and finite-size errors~\cite{wang_density_2020}. Where sampling has been converged, typically with a dedicated potential trained on a single system, qualitative deficiencies have emerged, such as the elevated melting point and over-structured liquid of SCAN water~\cite{piaggi_phase_2021} and its strongly overestimated autoionization constant~\cite{calegari2023probing}. r$^2$SCAN~\cite{Sun2015,r2scan} is an attractive general-purpose reference and the level of theory of recent large-scale datasets such as MATPES~\cite{kaplan2025foundationalpotentialenergysurface} and MAD-1.5~\cite{malosso_high-quality_2026}, but its accuracy across ions, solvents and concentrations has not been assessed systematically.

Both questions can be answered with the same strategy: fine-tuning a foundation model on configurations that sample the target domain, labeled at the same level of theory as its original training set and mixed with it. This brings the model into much closer agreement with its reference in the new domain without sacrificing its general coverage. The fine-tuned model serves as an assessment of the quality of the foundation model, and comparing it with experiment measures the accuracy of the functional used for training. To do this we build MAD-SOL, a dataset that treats solvation combinatorially: 78 cations and 35 anions combined with 17 solvents, giving 38\,909 condensed-phase configurations that span 80 elements, computed at the r$^2$SCAN~\cite{Sun2015,r2scan} level with settings identical to those of the parent MAD-1.5~\cite{malosso_high-quality_2026} dataset so that the two can be merged into a single training pool. Fine-tuning the PET-MAD-1.5 foundation model, built on the PET architecture~\cite{pozd-ceri23nips}, on that pool yields PET-SOL, which we release in a production (S) and a lightweight (XS) size and, for systems where dispersion dominates, with an optional Grimme-D3 correction~\cite{grimme_consistent_2010} (Appendix~\ref{sec:d3-wrapper}).

Measured against the reference electronic structure, the added data improves the accuracy substantially. On solvated configurations PET-SOL is six times more accurate in energy and twice as accurate in forces than the foundation model, while remaining as accurate on the MAD-1.5 test set. Despite this, model differences in simulation matter much less. We compare models across a scan of solvation structure and dynamics of 31 monatomic ions spanning the alkali, alkaline-earth, halide and lanthanide series. The infinite dilution limit, in which a single ion only interacts with water, provides a natural setup for comparing ion-solvent interactions.  We compare the base model and the solvation-specific PET-SOL on structural parameters, described by the Radial Distribution Function (RDF), and dynamical properties such as the mean residence time (MRT) of water molecules within the first solvation shell. This part of the work not only validates model accuracy, but also acts as a systematic, consistent analysis of ion solvation across chemical space.   We further benchmark the models on macroscopic observables at finite concentration for $1$\,M \ce{NaCl}, \ce{CsCl}, \ce{CaCl2} and \ce{MgCl2} solutions. We compare solvation structure, diffusivities, activity derivatives and lyotropic behavior via self-diffusion and water-reorientation dynamics.  In order to assess performance on more complex ionic systems, we also compare densities and viscosities of the deep eutectic solvents (DESs) reline and ethaline. Further, we compute densities, viscosities and self-diffusion of 16 common solvents spanning polar protic (water, methanol, ethanol, propan-2-ol, acetic acid), polar aprotic (DMSO, DMF, ethylene carbonate, ethyl methyl carbonate, THF) and apolar or weakly polar (hexane, benzene, toluene, \ce{CCl4}, \ce{CHCl3}, diethyl ether) liquids, to test transferability beyond aqueous environments. Results indicate that chemical diversity alone is largely enough. Across these tests, both PET-MAD-1.5-S and PET-SOL-S reproduce first-shell structure and residence times across the ion series, with differences that are captured by the calibrated committee uncertainty of the foundation model. To our knowledge, the 31-ion scan provides the first consistent \emph{ab initio}-based map of hydration structure and water-exchange kinetics across the alkali, alkaline-earth, halide and lanthanide series, and the benchmarks beyond the dilute limit show that PET-SOL is considerably more confident but only slightly more accurate on most macroscopic observables. We show that inclusion of dispersion effects is crucial for simulating solvents, and that PET-SOL-S + D3 improves results on deep eutectic solvents compared to the base PET-MAD-1.5-S + D3. Finally, we test the models on the autoionization constant of water, which requires a good description of O--H bond breaking and proton transfer. 

With the model error under control, the same benchmarks answer the second question: where simulation and experiment disagree, the foundation and fine-tuned models typically disagree in the same way, which indicates that the discrepancy is due to the reference and not to the model approximation error. r$^2$SCAN describes hydration structure remarkably well, reproducing the structural trends across all four ion series, including the lanthanide contraction seen by EXAFS~\cite{persson_hydration_2008}. As for most density functionals, r$^2$SCAN displays substantial deviations from experiments: even though the D3 correction brings the densities of organic liquids within a few per cent of experiment, it makes water 12\,\% too dense. More generally, classical simulations at 330\,K agree better with room-temperature experiments than with experiments at the same temperature, consistent with the elevated melting point of the SCAN family~\cite{piaggi_phase_2021}. The thermodynamic factor of CaCl$_2$ is underestimated by 14--17\,\% in every model, which points to the reference rather than to the models. Finally, r$^2$SCAN underestimates p$K_\mathrm{w}$; the deviation persists when the model is further fine-tuned on additional r$^2$SCAN bulk-water configurations, and fine-tuning PET-SOL on revPBE0-D3 data instead~\cite{cheng_ab_2019} brings p$K_\mathrm{w}$ close to experiment.

The paper is organized as follows. Section~\ref{sec:space} describes the design of the MAD-SOL chemical space, Sec.~\ref{sec:dft} the reference calculations and Sec.~\ref{sec:training} the fine-tuning of PET-MAD-1.5 into PET-SOL, while the simulation and analysis protocols are given in Sec.~\ref{sec:ion-hydration-methods}. The results open with the scan of single ions at infinite dilution (Sec.~\ref{sec:infinite-dilution}), followed by 1\,M electrolyte solutions (Sec.~\ref{sec:finite-conc}), neat solvents (Sec.~\ref{sec:solvents}), deep eutectic solvents (Sec.~\ref{sec:des}) and the autoionization of water (Sec.~\ref{sec:autoionization}). Section~\ref{sec:conclusions} summarizes our conclusions.

\section{Methods}
\subsection{Design of the chemical space}
\label{sec:space}

To build MAD-SOL we combine a wide set of ions with a diverse selection of solvents and sample the resulting systems combinatorially. The dataset comprises 78 cations, 35 anions (Table~\ref{tab:cations}) and 17 solvents (Table~\ref{tab:solvents}).

\paragraph{Solvated ions} The cations span 69 monatomic species with formal oxidation states ranging from $+1$ to $+7$: the
alkali and alkaline-earth metals, the $3d$--$5d$ transition metals, the complete lanthanide
series and the actinides up to No, together with nine molecular cations,
among them the hydronium and ammonium ions, two tetraalkylammonium ions and three
imidazolium ionic-liquid cations. The anions comprise four halides and 31 polyatomic
species with charges from $-1$ to $-3$, spanning simple oxoanions, the carboxylates, the
phosphate and sulfur series, the weakly coordinating fluorinated anions and the
transition-metal oxoanions. The solvents cover protic and aprotic, polar and apolar, and
battery-relevant classes.

\begin{table*}[tbp]
\caption{Cations and anions in the MAD-SOL dataset, grouped by the formal charge used to construct
neutral formula units.}
\label{tab:cations}
\centering
\begin{tabular*}{\textwidth}{@{\extracolsep{\fill}}cl@{}}
  \toprule
Formal charge & Species \\
\midrule
$+1$ & Ag, Cs, Fr, K, Li, Na, Np, Pu, Rb \\
$+2$ & Ba, Be, Ca, Cd, Co, Cu, Hg, Mg, Mn, Ni, No, Pd, Pt, Sr, U, Zn \\
$+3$ & Ac, Am, Au, Bk, Ce, Cf, Cm, Cr, Dy, Er, Es, Eu, Fe, Fm, Gd, Ho, Ir, \\ & La, Lu,
Md, Nd, Pm, Pr, Rh, Ru, Sc, Sm, Tb, Tm, V, Y, Yb \\
$+4$ & Hf, Os, Th, Ti, Zr \\
$+5$ & Nb, Pa, Ta \\
$+6$ & Mo, W \\
$+7$ & Re, Tc \\
\midrule
$+1$ & \ce{H3O+}, \ce{NH4+},
\ce{N(CH3)4+}, \ce{N(C2H5)4+},
\ce{C5H5NH+}, \ce{CH6N3+},
\ce{C6H11N2+} ([Emim]$^+$), \\ 
&  \ce{C8H15N2+} ([Bmim]$^+$), \ce{C10H19N2+} ([Hmim]$^+$) \\
    \midrule
    $-1$ & \ce{F-}, \ce{Cl-}, \ce{Br-}, \ce{I-}, \ce{OH-}, \ce{CN-}, \ce{OCN-}, \ce{SCN-},
           \ce{NO3-}, \ce{HCOO-}, \ce{CH3COO-}, \ce{C6H5COO-}, \\ & \ce{CH3SO3-},
           \ce{CF3SO3-}, \ce{HCO3-}, \ce{H2PO4-}, \ce{ClO2-}, \ce{ClO3-}, \ce{ClO4-},
           \ce{BrO3-}, \ce{IO3-}, \ce{MnO4-}, \ce{BF4-}, \ce{PF6-} \\
    $-2$ & \ce{CO3^2-}, \ce{SO4^2-}, \ce{HPO4^2-}, \ce{S2O3^2-}, \ce{S4O6^2-},
           \ce{S2^2-}, \ce{CrO4^2-}, \ce{Cr2O7^2-}, \ce{MoO4^2-}, \ce{WO4^2-} \\
    $-3$ & \ce{PO4^3-} \\
    \bottomrule
  \end{tabular*}
\end{table*}

\begin{table*}[tbp]
  \caption{Solvents in the MAD-SOL dataset. $N_\mathrm{at}$ is the number of atoms per
  molecule and $\rho$ is the mass density from PubChem used to set the box volume of the
  NVT simulations. Unless otherwise indicated, densities were obtained at ambient conditions.}
  \label{tab:solvents}
  \centering
  \begin{tabular*}{\linewidth}{@{\extracolsep{\fill}}l l r l r r@{}}
    \toprule
    Solvent & IUPAC name & PubChem CID & Formula & $N_\mathrm{at}$ & $\rho$ (g\,cm$^{-3}$) \\
    \midrule
    Water                    & oxidane                &    962 & \ce{H2O}    &  3 & 0.9950 \\
    Ammonia                  & azane                  &    222 & \ce{NH3}    &  4 & 0.6819\footnote{Density at the boiling point 240\,K.} \\
    Methanol                 & methanol               &    887 & \ce{CH4O}   &  6 & 0.7866 \\
    Ethanol                  & ethanol                &    702 & \ce{C2H6O}  &  9 & 0.7893 \\
    Propan-2-ol              & propan-2-ol            &   3776 & \ce{C3H8O}  & 12 & 0.7851 \\
    Acetic acid              & acetic acid             &    176 & \ce{C2H4O2} &  8 & 1.0446 \\
    N,N-Dimethylformamide  & N,N-dimethylformamide  &   6228 & \ce{C3H7NO} & 12 & 0.9500 \\
    Dimethyl sulfoxide       & methylsulfinylmethane  &    679 & \ce{C2H6OS} & 10 & 1.1000 \\
    Tetrahydrofuran          & oxolane                &   8028 & \ce{C4H8O}  & 13 & 0.8833 \\
    Diethyl ether             & ethoxyethane            &   3283 & \ce{C4H10O} & 15 & 0.7134 \\
    Ethylene carbonate       & 1,3-dioxolan-2-one     &   7303 & \ce{C3H4O3} & 10 & 1.3214\footnote{Density at 313\,K.} \\
    Ethyl methyl carbonate   & ethyl methyl carbonate  & 522046 & \ce{C4H8O3} & 15 & 1.0130 \\
    Benzene                  & benzene                 &    241 & \ce{C6H6}   & 12 & 0.8756 \\
    Toluene                  & toluene                 &   1140 & \ce{C7H8}   & 15 & 0.8600 \\
    Hexane                   & hexane                  &   8058 & \ce{C6H14}  & 20 & 0.6606 \\
    Chloroform               & chloroform              &   6212 & \ce{CHCl3}  &  5 & 1.4840 \\
    Tetrachloromethane       & tetrachloromethane      &   5943 & \ce{CCl4}   &  5 & 1.5940 \\
    \bottomrule
  \end{tabular*}
\end{table*}

\begin{table*}[tbp]
  \caption{Composition of the released MAD-SOL dataset. $\max|F|$ is the largest atomic force
  magnitude encountered in the subset. The \texttt{solvent\_soup} entry is a single
  composition sampled in bulk and at a vacuum interface.}
  \label{tab:composition}
  \centering
  \begin{tabular*}{\linewidth}{@{\extracolsep{\fill}}l r c r r r r@{}}
    \toprule
    Subset & Configurations & Atoms/config. & Atoms & Distinct systems & Elements
      & $\max|F|$ (eV\,\AA$^{-1}$) \\
    \midrule
    \texttt{solvated\_ions}      & 36\,144 & 131--150 & 5\,253\,234 & 36\,144 &  80 & 19.9 \\
    \texttt{solvent\_soup}      &  2\,000 & 174      &   348\,000 &       1 &   6 & 11.8 \\
    \texttt{solvent\_interfaces} &     765 & 171--200 &   145\,655 &     153 &   6 &  7.2 \\
    \midrule
    Total                        & 38\,909 &      148 & 5\,746\,889 &         & 80 &      \\
    \bottomrule
  \end{tabular*}
\end{table*}

For every cation--anion pair with formal charge equal to $q_+$ and $\,q_-$ respectively, we select the smallest charge-neutral stoichiometry $(m,n)$ so that $m\,q_+ + n\,q_- = 0$ and every configuration in the dataset is charge
neutral. Each system is then built as a periodic cubic box subject to a hard constraint of 150 atoms, a
compromise between accommodating a genuine solvation shell and keeping DFT computational effort tractable across tens of thousands of configurations. Realized system sizes therefore range from 131 to 150 atoms. The cell edge is fixed from the experimental solvent density
$\rho$ at ambient conditions (see Table~\ref{tab:solvents}). Atomic coordinates are generated with \textsc{Packmol}~\cite{martinez_p_2009}.

Enumerating $78 \times 35 \times 17$ gives 46\,410 nominal
solute/solvent systems, of which 46\,321 ($99.8\,\%$) are successfully constructed; the
remaining 89 involve high-charge cations whose counter-ion stoichiometry leaves no room for
solvent within the atom number constraint defined above. Each structure is then
relaxed with the \textsc{PET-MAD-1.5-S} uMLIP~\cite{malosso_high-quality_2026}, evaluated through its dedicated \texttt{metatomic} ASE
calculator~\cite{bigi+26jcp,HjorthLarsen2017}. 
Each relaxed system is propagated with PET-MAD-1.5-S in the NPT ensemble using the isotropic Martyna--Tobias--Klein integrator~\cite{mart+94jcp} as implemented in ASE~\cite{HjorthLarsen2017}, with a thermostat damping time of $50$\,fs and a barostat damping time of $500$\,fs. Initial velocities are drawn from a Maxwell--Boltzmann distribution at the target temperature. Rather than fixing a single thermodynamic state, each system is assigned its own randomly drawn temperature $T$ and pressure $p$: $T$ is sampled uniformly from $300$--$800$\,K and $p$ uniformly from $\{0.1, 0.2, \ldots, 1.0\}$\,GPa. This spreads the dataset over a broad range of densities and degrees of thermal disorder at no additional cost and includes compressed, superheated liquid states that a purely ambient dataset would never visit. The timestep is set to $0.5$\,fs and each trajectory is propagated for $10$\,ps, with configurations collected every $50$\,fs. Ten configurations are randomly drawn from each simulation, giving a pool of 463\,210 PET-MAD-labeled configurations. One configuration per
unique cation/anion/solvent system is selected by farthest-point sampling (FPS)~\cite{elda+97ieee} in the PET-MAD-1.5-S
feature space, retaining the most diverse out of each system's candidates. The
resulting 46\,321 configurations constitute the set submitted to DFT.

Together with these structures, two auxiliary subsets are generated beyond solvated-ion systems.

\paragraph{Solvent interfaces}
Solvent interfaces are generated for all 136 unique binary solvent combinations. For each mixture, boxes of the two component solvents at experimental density are stacked on top of one another in a single box, with the number of molecules of each component chosen to give similar volumes at experimental density such that the total system does not exceed 200 atoms. In addition, each of the 17 solvents is simulated individually at a vacuum interface.
Following a $20$\,ps NVT equilibration at $350$\,K, a $50$\,ps NVT production run and a $50$\,ps NPT simulation at $350$\,K and $1$\,atm are run for each system with PET-MAD-1.5-S in \textsc{i-PI}~\cite{litm+24jcp}. 
For the solvent-vacuum interface systems, the NPT run is replaced by an NVT run. For all NVT simulations a generalized Langevin thermostat~\cite{ceri+09prl} is used. For NPT simulations we use the same thermostat coupled to a Bussi--Parrinello barostat~\cite{buss+09jcp}.
Snapshots are taken every $1$\,ps and five maximally diverse frames per trajectory are selected by
FPS in a PET-MAD-1.5-S feature space, yielding $(136 + 17) \times 5 = 765$ structures. \\

\paragraph{Solvent soup}
In order to sample more diverse solvent-solvent interactions, replica-exchange MD is employed on a single box containing one molecule of each of the 17 solvents (174 atoms), sampled both in the bulk and at a liquid-vacuum interface. The bulk system is simulated in a cubic box at the mean of the solvents' experimental densities (box length $12.87$\,\AA{}). The interface system is built from the same composition by first assembling a cubic box at experimental density before adding vacuum along one dimension. Both systems are sampled by temperature replica-exchange molecular dynamics (REMD)~\cite{sugita_replica-exchange_1999} with PET-MAD-1.5-S in the NVT ensemble with \textsc{i-PI}, using 20 replicas geometrically spaced between $100$ and $1000$\,K, exchanges between replicas attempted every $50$\,fs, and a combined colored-noise/stochastic-velocity-rescaling thermostat~\cite{ceri+09prl,bussi_canonical_2007} on each replica; the timestep is $0.5$\,fs and each replica is propagated for $\approx100$\,ps. Configurations are then subsampled every $2$\,ps from each replica and pooled across the ladder, giving $\sim $1000 candidates per cell (2000 in total, 1000 bulk and 1000 interface).

\subsection{DFT calculations}
\label{sec:dft}

All reference calculations are performed using FHI-aims (version 250806), an all-electron electronic-structure code based on numeric atom-centered orbitals~\cite{AIMS}. The input parameters are standardized across the dataset and are those used for MAD-1.5~\cite{malosso_high-quality_2026}: the two datasets are computed at the same level of theory with the same numerical conventions, and are therefore fully consistent with one another, so that they can be merged into a single training pool without introducing any relative offset between their reference energies.

As the exchange--correlation functional we use the meta-GGA r$^2$SCAN~\cite{Sun2015,r2scan}. It improves accuracy significantly with respect to the GGAs used in most available DFT datasets, while keeping the computational cost affordable. It substantially improves formation enthalpies across a wide range of solids~\cite{kotha+acs2023,PhysRevMaterials.6.013801} and, like SCAN, it describes hydrogen bonding far better than GGAs~\cite{sun+nchem2016,Chen2017,Zhang2021}, which is crucial for an accurate description of the first solvation shell and most of the structural observables targeted by this dataset. Robust convergence is enforced with an $8$\,\AA$^{-1}$ k-point density grid, together with self-consistency thresholds of $10^{-6}$\,eV on the total energy, $10^{-4}$\,eV\,\AA$^{-1}$ on the forces and $10^{-5}$\,$e\,a_0^{-3}$ on the electron density. Each calculation yields the total energy and the atomic forces.

The converged dataset comprises 38\,909 configurations totaling 5\,746\,889 atoms, each carrying r$^2$SCAN energies and forces. Its composition is summarized in Table~\ref{tab:composition}. Element coverage includes 80 elements in the condensed-phase configurations and maximum force magnitudes remain below $20$\,eV\,\AA$^{-1}$ throughout, indicating that the uMLIP-driven sampling does not generate pathological close contacts.

\begin{table}[tbp]
  \caption{Architecture of the two released models. Both inherit every hyperparameter from the corresponding PET-MAD-1.5 foundation model except the adaptive neighbor count $n_\mathrm{adapt}$, which is raised to 40 before fine-tuning (values in parentheses are those of the original foundation model).}
  \label{tab:arch}
  \centering
  \begin{tabular*}{\linewidth}{@{\extracolsep{\fill}}l r r@{}}
    \toprule
    Hyperparameter & XS & S \\
    \midrule
    Radial cutoff $r_\mathrm{c}$ (\AA)            & 7.5     & 8.0       \\
    Adaptive neighbor count $n_\mathrm{adapt}$   & 40 (8)  & 40 (16)   \\
    Edge feature dimension                        & 128     & 256       \\
    GNN layers                                    & 2       & 3         \\
    Attention layers                              & 1       & 1         \\
    Parameters                                    & 4.5M    & 25.9M     \\
    \bottomrule
  \end{tabular*}
\end{table}

\begin{table}[tbp]
  \caption{Composition of the training, validation and test splits. Configuration counts
  are given per split; the last column is the total number of atoms contributed by each
  dataset. The 102 isolated-atom configurations are counted with MAD-1.5 and, like its
  dimer and trimer subsets, are assigned entirely to the training split.}
  \label{tab:splits}
  \centering
  \begin{tabular*}{\linewidth}{@{\extracolsep{\fill}}l r r r r r@{}}
    \toprule
    Source & Train & Validation & Test & Total & Atoms \\
    \midrule
    MAD-SOL           &  31\,127 &  3\,890 &  3\,892 &  38\,909 & 5\,746\,889 \\
    MAD-1.5           & 180\,184 & 18\,305 & 18\,314 & 216\,803 & 3\,272\,044 \\
    \midrule
    Total             & 211\,311 & 22\,195 & 22\,206 & 255\,712 & 9\,018\,933 \\
    \bottomrule
  \end{tabular*}
\end{table}

\begin{table}[tbp]
  \caption{Training settings.}
  \label{tab:training}
  \centering
  \begin{tabular*}{\linewidth}{@{\extracolsep{\fill}}l c@{}}
    \toprule
    Setting & Value \\
    \midrule
    Initial weights & PET-MAD-1.5, $n_\mathrm{adapt} = 40$ \\
    Fine-tuning     & full (all weights trainable) \\
    Epochs          & 250 \\
    Targets         & energy, forces \\
    Loss weights    & energy 10, forces 1 \\
    Learning rate   & $10^{-4}$, cosine annealed \\
    Batch size      & 256 (S), 512 (XS) \\
    \bottomrule
  \end{tabular*}
\end{table}

\subsection{Model training}
\label{sec:training}

Alongside the dataset, two potentials with different capacities are released: a
production model, \mbox{PET-SOL-S}, and a lightweight model, \mbox{PET-SOL-XS}. Both are obtained by fine-tuning the corresponding PET-MAD-1.5 foundation models~\cite{malosso_high-quality_2026} on the union of the parent MAD-1.5 dataset and MAD-SOL. The models use the point-edge transformer (PET) architecture~\cite{pozd-ceri23nips} exactly as for PET-MAD-1.5. Only one architectural hyperparameter is modified before fine-tuning. PET-MAD-1.5 uses an \emph{adaptive cutoff}, in which the cutoff radius of each atom is set so that its neighborhood contains the $n_\mathrm{adapt}$ nearest neighbors. The released PET-MAD-1.5 models use $n_\mathrm{adapt} = 8$ (XS) and $16$ (S), values appropriate to describe largely crystalline and molecular environments. Dense molecular liquids, however, are considerably more crowded and the number of atoms within a physically meaningful interaction range far exceeds these values. The relevant hyperparameters are collected in Table~\ref{tab:arch}.

Fine-tuning solely on MAD-SOL would specialize the models to solvated systems at the cost of the general-purpose coverage that makes PET-MAD-1.5 useful as a starting point. Both models are therefore fine-tuned on the union of MAD-1.5 and MAD-SOL, so that solvation chemistry is added to, rather than substituted for, the parent chemical space. The combined dataset comprises 255\,712 configurations, of which MAD-SOL contributes 38\,909 (15.2\,\%); because the solvated systems are an order of magnitude larger than the average
MAD-1.5 structure, they nevertheless account for 63.7\,\% of its 9\,018\,933 atoms. The MAD-SOL dataset is divided 80:10:10 into training, validation and test sets within each constituent subset and added to the corresponding released splits of MAD-1.5 (Table~\ref{tab:splits}).

The learning target is the atomization energy, computed by subtracting the isolated-atom
references from the total energy, together with its positional gradient. Both models are fully fine-tuned for 250 epochs, minimizing a weighted sum of mean-squared errors. The remaining settings are
collected in Table~\ref{tab:training}. The fine-tuning is repeated with four random seeds
for each model size, which changes the validation MAEs by less than $1\,\%$. 
\begin{table*}[tbp]
  \caption{Accuracy of the released models on the MAD-SOL and MAD-1.5 test sets, compared with the PET-MAD-1.5-S foundation models and with the control PET-MAD-1.5-S-40nn, i.e.\
  the S foundation model with $n_\mathrm{adapt} = 40$ fine-tuned on MAD-1.5 alone. Energies are per atom, referred to the atomization energy; forces are
  per Cartesian component.}
  \label{tab:accuracy}
  \centering
  \begin{tabular*}{\linewidth}{@{\extracolsep{\fill}}l r r r r@{}}
    \toprule
    & \multicolumn{2}{c}{MAD-SOL test (3\,892 config.)}
    & \multicolumn{2}{c}{MAD-1.5 test (18\,314 config.)} \\
    \cmidrule(lr){2-3} \cmidrule(lr){4-5}
    & $E$ (meV\,atom$^{-1}$) & $F$ (meV\,\AA$^{-1}$)
    & $E$ (meV\,atom$^{-1}$) & $F$ (meV\,\AA$^{-1}$) \\
    Model & MAE (RMSE) & MAE (RMSE) & MAE (RMSE) & MAE (RMSE) \\
    \midrule
    PET-SOL-S             &  1.37 \phantom{0}(2.19) & 19.6 \phantom{0}(46.2) & 10.48 (44.22) & 38.2 \phantom{0}(79.3) \\
    PET-MAD-1.5-S-40nn    &  5.69 \phantom{0}(9.31) & 39.1 \phantom{0}(94.2) & 10.48 (45.10) & 36.3 \phantom{0}(75.7) \\
    PET-MAD-1.5-S         &  8.14 (11.41) & 42.9 \phantom{0}(97.9) & 11.09 (45.69) & 36.8 \phantom{0}(68.6) \\
    PET-SOL-XS            &  3.45 \phantom{0}(5.20) & 38.1 \phantom{0}(77.5) & 15.31 (52.50) & 67.0 (125.3) \\
    PET-MAD-1.5-XS        & 15.10 (18.54) & 74.9 (138.2) & 18.73 (54.38) & 86.4 (148.1) \\
    \bottomrule
  \end{tabular*}
\end{table*}
Table~\ref{tab:accuracy} reports the errors of the two released models on the MAD-SOL and MAD-1.5 test sets, against two references: the unmodified PET-MAD-1.5 foundation models and PET-MAD-1.5-S-40nn, a control obtained by applying the identical recipe --- same architecture with
$n_\mathrm{adapt} = 40$, same training settings --- to
MAD-1.5 alone. The control allows us to separate the contribution of the MAD-SOL data itself from that of the larger neighbor count.

On MAD-SOL, fine-tuning lowers the energy and force MAEs by factors of six and two for the S model, and by factors of four and two for the XS model. For the PET-MAD-1.5 models, a large part of the energy error comes from a systematic overbinding of the solvated configurations, which is removed only when MAD-SOL is included in the training set. The control model, which shares the larger neighbor count of PET-SOL-S but is fine-tuned on MAD-1.5 alone, reduces the energy MAE only from $8.1$ to $5.7$\,meV\,atom$^{-1}$, against $1.4$\,meV\,atom$^{-1}$ for PET-SOL-S. The increase in $n_\mathrm{adapt}$ therefore accounts for about a third of the improvement, and the MAD-SOL data for the rest. On the MAD-1.5 test set, PET-SOL-S matches the energy accuracy of both the control and the foundation model to within $0.6$\,meV\,atom$^{-1}$, so adding solvation chemistry to the training pool does not degrade accuracy on the parent chemical space. Parity plots for all five models on both test sets are collected in Sec.~\ref{SI-sec:si-parity} of the Supporting Information. For a comparison between architecturally equivalent models, we henceforth compare PET-SOL-S against the control model PET-MAD-1.5-S-40nn, hereafter called PET-MAD-1.5-S.

\subsection{Molecular Dynamics Simulations}
\label{sec:ion-hydration-methods}

\subsubsection{General simulation protocol}
\label{sec:ion-protocol}
Unless stated otherwise, all production simulations are run with \textsc{LAMMPS}~\cite{thompson_lammps_2022} with the models loaded through the \texttt{metatomic} pair style~\cite{bigi+26jcp}. The equations of motion are integrated with a timestep of $0.5$\,fs. NVT simulations use a canonical-sampling-velocity-rescaling thermostat~\cite{bussi_canonical_2007} at $330$\,K and a damping time of $50$\,fs. NPT simulations use a Nos\'e--Hoover thermostat and isotropic barostat~\cite{mart+94jcp} at $330$\,K and $1$\,bar with damping times of $50$\,fs and $500$\,fs, respectively. All simulations are run at $330$\,K instead of room temperature unless stated otherwise. The higher temperature speeds up the dynamics, so slow processes, such as water exchange in the first shell of strongly binding ions and the decay of the stress autocorrelation for viscosities, are sampled better within the simulated time. How this choice affects the comparison with room-temperature experiments is discussed in Sec.~\ref{sec:solvents} and, for the structure of bulk water, in Sec.~\ref{SI-sec:si-water-rdf} of the SI. Experimental references are taken at ambient conditions unless stated otherwise.

\subsubsection{Single ion simulations}
\label{sec:single-ion-methods}
The dilute-limit single-ion scan and Fe--Cl simulations share the same six-stage protocol. Initial configurations are generated with \textsc{Packmol}~\cite{martinez_p_2009} and subsequently relaxed by conjugate-gradient energy minimization. A $10$\,ps NVT equilibration is followed by a $150$\,ps NPT run to sample the equilibrium density. The first $50$\,ps are discarded and the remaining $100$\,ps are averaged to obtain the mean cell volume. The box is isotropically rescaled to that mean volume over a further $2.5$\,ps of dynamics. A second, $10$\,ps NVT equilibration relaxes the system at the fixed, rescaled volume. Production is run for $5$\,ns in NVT and used for all of the structural and dynamical analysis below, with configurations saved every $50$\,fs. 

For the ion scan, each of the 31 ions is placed in a cubic box with 256 water molecules, without a counter-ion. The initial volume is chosen to match the model's density of water. For the Fe--Cl series, a single Fe is placed with the respective number of chloride ions.

\subsubsection{Finite-concentration electrolyte simulations}
\label{sec:finite-conc-methods}
Beyond the single-ion boxes of Sec.~\ref{sec:single-ion-methods}, CsCl, NaCl, CaCl$_2$ and MgCl$_2$ are additionally simulated at finite concentration ($\approx 1$\,M) with PET-SOL-S + D3, PET-SOL-S and PET-MAD-1.5-S. Initial configurations are generated with \textsc{Packmol}~\cite{martinez_p_2009} in cubic boxes of $25$\,\AA{} edge length. The number of formula units follows from the target molarity and the box volume, rounded to an integer (Table~\ref{SI-tab:high-conc-1M-composition} in the SI). The number of water molecules is chosen such that the total mass of the box matches the experimental density of the solution at that concentration~\cite{haynes_crc_2016}. The ions are placed first, with a minimum separation of $5$\,\AA{} between them, before packing the water around them. Because the water equilibrium density of each model differs from experiment, the box is expected to change size during the NPT equilibration.  Hence, the equilibrated concentration would differ from the nominal one. We therefore correct the nominal starting molarity for the offset of each model's water density from experiment, so that all models are expected to equilibrate to the same concentration. Four replicas are run for each salt and each model. Every replica is equilibrated for $10$\,ps in NVT, followed by $150$\,ps NPT equilibration at $330$\,K and $1$\,atm. Equilibrium volumes from the last $50$\,ps from each replica  are averaged to obtain the mean volume $\langle V\rangle$. This is followed by isotropic rescaling of the boxes to $L_\mathrm{final} = \langle V\rangle^{1/3}$ over $2.5$\,ps, $10$\,ps NVT re-equilibration at the fixed, rescaled volume, and NVT production for 2.5\,ns for each replica. Production configurations are saved every $50$\,fs as for the dilute limit simulations.

\subsubsection{Bulk solvents}
For each solvent, a box of $\approx 1000$ atoms is built at the experimental density, minimized by conjugate gradients, and equilibrated for $50$\,ps in the NVT ensemble. Densities are then computed from NPT production runs, which are continued until the density is converged. Convergence is assessed from the time series of the density using PyMBAR~\cite{shir-chod08jcp}. Additional details on implementation are included in the SI. NPT production runs are $2.0$--$7.0$\,ns long, of which $1.5$--$6.5$\,ns are retained for averaging. Viscosities are then obtained from $5$\,ns NVT runs at the equilibrium density. Ammonia is left out of this analysis since it is found to evaporate at the simulation temperature of $330$\,K. Diethyl ether (boiling point 307.6\,K) remains a metastable liquid throughout the simulations and is retained; its experimental reference is the saturated liquid at the boiling point.

\subsubsection{Deep eutectic solvents}
Densities of reline--water and ethaline--water mixtures are obtained via NPT simulations with 3.5~ns of production time for each system. Densities are calculated by averaging over the last 2.5~ns of simulation. Standard errors are estimated by dividing this interval into 10 equally sized blocks and performing block averaging. The viscosity of reline and ethaline systems is then obtained by deforming the final configuration of the NPT simulations to the simulated density, performing 50~ps of NVT equilibration at this targeted density, and then 5.5~ns of NVT production with the off-diagonal components of the stress tensor sampled every 2~fs. Cepstral analysis is performed using SporTran~\cite{ercole_sportran_2022} for final calculation of viscosities and the corresponding uncertainties.

\subsubsection{Water autoionization}
PET-MAD-1.5-S, PET-SOL-S and MACE-POLAR-1, along with two fine-tuned versions of PET-SOL-S, are used in the simulations of this section. The dataset of Ref.~\cite{cheng_ab_2019} is used for fine-tuning. This dataset was originally labeled with revPBE0-D3. In this paper, we relabel it with r$^{2}$SCAN using FHI-aims with exactly the same settings as in Sec.~\ref{sec:dft}. Details about the fine-tuning procedure are reported in the Supporting Information.

The autoionization and path integral simulations are run with \textsc{i-PI}~\cite{litm+24jcp} and its \texttt{metatomic}~\cite{bigi+26jcp} and \texttt{PLUMED}~\cite{PLUMED} interfaces. A cubic box of 128 water molecules is created at the room-temperature density of water, serving as the starting structure of the metadynamics simulations.
All simulations are run with a timestep of \SI{0.5}{fs} in the NPT ensemble with the canonical-sampling-velocity-rescaling thermostat and the Bussi-Zykova-Parrinello barostat at \SI{1}{bar} with damping times of \SI{20}{fs} and \SI{100}{fs}, respectively. Simulations driven by r$^2$SCAN models (PET-MAD-1.5-S, PET-SOL-S, and its D3-corrected version and one of its fine-tuned versions) are employed to compute the $\mathrm{p}K_\mathrm{w}$ at \SI{330}{K}. All other models are employed to compute the $\mathrm{p}K_\mathrm{w}$ at \SI{300}{K}. 

We follow the same approach as outlined in Ref.~\cite{xu2026quantitativemodelingacidbaseequilibria}. First, metadynamics simulations are conducted, with a bias height of $1\,k_\mathrm{B}T$ and a width of 0.3\,\AA{} deposited every 1000 steps along the charge-separation coordinate $s$, which represents the distance between the hydronium and hydroxide as defined in Ref.~\cite{xu2026quantitativemodelingacidbaseequilibria}. Bias deposition is stopped after several dissociation-association events between the hydronium and hydroxide ions are observed. This means that a reasonable bias potential has been established, resulting in trajectories of at least \SI{1.75}{ns} length. In order to allow efficient sampling of the underlying free energy, ten independent runs, starting from snapshots of the initial metadynamics trajectory, are run with the frozen bias potential.  To further accelerate the sampling, temperature replica exchange MD is employed. The settings of replica exchange MD are different for different models. For the models used to compute the $\mathrm{p}K_\mathrm{w}$ at \SI{300}{K}, 12 replicas are used, with temperatures of \SIlist{300;314;330;344;361;378;396;415;434;456;477;500}{K}. For the other models, for which the $\mathrm{p}K_\mathrm{w}$ is computed at \SI{330}{K}, the 10 replicas of the same set between \SI{330}{K} and \SI{500}{K} are used. Simulations of at least \SI{100}{ps} are performed for each replica. A thermodynamic integration method is then employed to promote the classical water autoionization constant to the quantum-corrected constant~\cite{vanicek_efficient_2007,habe-mano11jcp,ceri-mark13jcp} where path-integral molecular dynamics (PIMD) simulations are conducted with a local Langevin thermostat attached to the centroid mode and an optimal-sampling Langevin to each normal mode~\cite{ceri+10jcp}, where each atom is represented by a 32-bead ring polymer. The PIMD trajectories are at least \SI{100}{ps} long.

\subsection{Analysis}
\subsubsection{Radial distribution functions}
\label{sec:rdf-methods}
\begin{figure}[tb]
  \centering
  \includegraphics[width=\columnwidth]{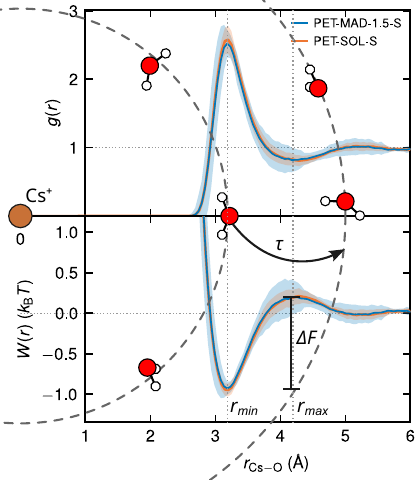}
  \caption{Cs$^+$--O radial distribution function $g(r)$ (top) and potential of mean force
  $W(r)=-k_\mathrm{B}T\ln g(r)$ (bottom) for PET-MAD-1.5-S and PET-SOL-S at 330\,K.
  Shading indicates the LLPR committee uncertainty. ($r_\mathrm{max}$, $r_\mathrm{min}$, $\Delta F$, $r_\mathrm{c}$) are read off
  these curves for every ion. The arrow shows a schematic path of a water molecule leaving the first solvation shell.}
  \label{fig:rdf-pmf-cs}
\end{figure}
Ion--O, ion--ion and O--O radial distribution functions (RDFs) are computed from the production trajectories with \texttt{MDAnalysis}~\cite{michaudagrawal_mdanalysis_2011}.  The potential of mean force (PMF) $W_{ion\text{-}O}(r)=-k_\mathrm{B}T\ln g_{ion\text{-}O}(r)$ is the reversible work required to bring a water oxygen from the bulk to a distance $r$ from the ion, averaged over all other degrees of freedom~\cite{chan87book}. Its minimum lies at $r_\mathrm{min}$ and the barrier separating the first from the second hydration shell at $r_\mathrm{max}$, so that
\begin{equation}
  \Delta F_{ion\text{-}O} = - k_\mathrm{B}T \ln\frac{g_{ion\text{-}O}(r_\mathrm{max})}{g_{ion\text{-}O}(r_{\mathrm{min}})}
  \label{eq:dF}
\end{equation}

is the free-energy barrier for leaving the first shell, as shown in Fig.~\ref{fig:rdf-pmf-cs}. The RDFs are histogrammed in 200 bins up to half the box length ($\approx0.05$\,\AA); $r_\mathrm{min}$ is refined by a parabola through the three bins around the peak, which gives sub-bin resolution, while $r_\mathrm{max}$ is taken at the bin center. The first-shell coordination number is $\mathrm{CN} = 4\pi\rho_\mathrm{O}\int_0^{r_\mathrm{max}} g(r)\,r^2\,\mathrm{d}r$, with $\rho_\mathrm{O}$ the bulk number density of water oxygens. 

\subsubsection{Uncertainty quantification} 
Model uncertainties are estimated with a last-layer prediction rigidity (LLPR) committee~\cite{bigi+24mlst} of 64 members. Trajectories are reweighted to each committee member, using a first order cumulant expansion of the PMF or densities~\cite{imba+21jcp}. The uncertainties of $\Delta F$, CN, RDF extrema or densities are the standard deviation over the 64 members of the LLPR committee, obtained by reweighting the RDF of the baseline model (SI Sec.~\ref{SI-subsec:uq})~\cite{kell-ceri24mlst}. The uncertainties of $r_\mathrm{max}$ and $r_\mathrm{min}$ are obtained from the extrema of each member's reweighted RDF, whereas $\Delta F$ and CN of each member are evaluated at the $r_\mathrm{max}$ and $r_\mathrm{min}$ of the baseline RDF. For $\Delta F$, the reweighting shift of each member is averaged over $\pm 2$ bins ($\pm 0.1$\,\AA) around $r_\mathrm{max}$ and $r_\mathrm{min}$, which reduces the sampling noise of sparsely populated bins while leaving the committee-mean $\Delta F$ unchanged.

\subsubsection{Mean residence times}
\label{sec:mrt-methods}
Water residence times in the first hydration shell are computed from the survival function of Impey, Madden and McDonald~\cite{impey_hydration_1983}. For every water oxygen $j$, an indicator $h_j(t)\in\{0,1\}$ records whether it lies within the shell cutoff $r_\mathrm{c}$ of the ion in frame $t$. The number of shell waters that survive a lag $t$,
\begin{equation}
  n(t) = \Big\langle \sum_j P_j(t_0, t; t^*) \Big\rangle_{t_0} ,
  \label{eq:survival}
\end{equation}
is averaged over all time origins $t_0$. Here $P_j(t_0,t;t^*)=1$ if water $j$ is inside the shell at $t_0$ and at $t_0+t$ and has not left it for a continuous period longer than $t^*$ in between, and $P_j=0$ otherwise. Brief excursions across the cutoff therefore do not end a residence, while a departure that lasts longer than $t^*$ counts as an exchange. We use $t^*=2$\,ps, as in the original definition~\cite{impey_hydration_1983} and in recent work on ion hydration~\cite{agnew_molecular_2025}. By construction $n(0)$ is the mean number of waters inside $r_\mathrm{c}$, and the normalized survival function $C(t)=n(t)/n(0)$ decays from one. The mean residence time (MRT) is its integral,
\begin{equation}
  \langle\tau\rangle = \int_0^{t_\mathrm{max}} C(t)\,\mathrm{d}t ,
  \label{eq:mrt}
\end{equation}
evaluated with the trapezoidal rule on 1000 logarithmically spaced lag times between $0$ and the analyzed trajectory length $t_\mathrm{max}$. The logarithmic grid resolves the first picoseconds of the decay, which dominate the integral for the fast-exchanging ions. The shell cutoff $r_\mathrm{c}$ is determined for every ion and model from its own ion--O RDF. Instead of taking $r_\mathrm{max}$ to define the first shell cutoff, we use the inflection point of the running coordination number $n(r)=4\pi\rho_\mathrm{O}\int_0^r g(r')\,r'^2\,\mathrm{d}r'$, i.e.\ the first minimum of $r^2g(r)$, following Ref.~\cite{savoj_molecular_2024}. This is particularly important for weakly hydrated ions such as Cs$^+$ or I$^-$ where the first minimum is shallow and broad, whereas the inflection point gives more robust results. Residence times are computed from the same $5$\,ns NVT production trajectories, analyzed at a frame spacing of $0.5$\,ps. Their uncertainty is the standard error over five consecutive $1$\,ns blocks. For ions with residence times in the ns scale or higher, e.g. Be$^{2+}$, neither $\langle\tau\rangle$ nor its error is reliable.

\subsubsection{Diffusion coefficients}
\label{sec:diffusion-methods}
The coefficients $D(L)$ are obtained from the production NVT runs via a linear fit of the mean-squared displacement (MSD) of the ions, taking only the linear part into account. Given the limited box size and artificial boundaries, a finite-size correction is applied~\cite{yeh_system-size_2004}:
\begin{equation}
  D(\infty) = D(L) + \frac{k_B T \zeta}{6 \pi \eta L},
\end{equation}
where $k_B$ is the Boltzmann constant, $T$ the temperature, $\zeta \approx 2.837297$ a 
geometric factor for cubic boxes, $\eta$ the shear viscosity, and $L$ the box length.
For $\eta$ we use the pure-water viscosity simulated with the same model (Table~\ref{tab:simulated_solvent_properties_330K}). The uncertainty of the viscosity estimation is propagated to the diffusion coefficients. 

\subsubsection{Water reorientation}
\label{sec:reorientation-methods}
Water reorientation is characterized by the second-order Legendre correlation function of the O--H bond unit vector $\mathbf{u}$, $C_2(t)=\langle P_2[\mathbf{u}(t_0)\cdot\mathbf{u}(t_0+t)]\rangle$ with $P_2(x)=(3x^2-1)/2$, treating the two O--H bonds of each water as independent~\cite{laag-hyne06science}. Bond vectors are sampled every $0.1$\,ps, with time origins every $1$\,ps and lags up to $15$\,ps. At each time origin $t_0$, a water is assigned to the cation (anion) shell if its oxygen lies within the first minimum of the cation--O (anion--O) RDF of the same system, and to bulk otherwise; the assignment is made only at $t_0$. For each population, $C_2(t)$ is accumulated over all O--H bonds and time origins of a replica before normalizing. Each replica's $C_2(t)$ is fit with a bi-exponential, $A e^{-t/\tau_1} + B e^{-t/\tau_2}$, and the reorientation time $\tau_\mathrm{reor}=A\tau_1+B\tau_2$ is averaged over replicas. Ion effects are reported as $\tau_\mathrm{reor}^\mathrm{shell}/\tau_\mathrm{reor}^\mathrm{bulk}$.

\subsubsection{Activity-coefficient derivative}
\label{sec:activity-methods}
To study ion-ion association and the effect of solvation, we  compute the salt's thermodynamic (activity) factor $\Gamma \equiv \partial \ln a_{\pm}/\partial \ln c = 1 + \partial \ln\gamma_{\pm}/\partial \ln c$, which is obtained through the Kirkwood--Buff (KB) formalism~\cite{Kirkwood1951}.  For each species pair $ij$ the KB integral
\begin{equation}
  G_{ij} = \int_0^\infty 4\pi r^2 \big[g_{ij}(r) - 1\big]\,\mathrm{d}r
  \label{eq:kbi}
\end{equation}
is computed from the ion--ion and ion--water RDFs (cation--cation, anion--anion,
cation--anion, cation--O, anion--O) using \texttt{kbkit}~\cite{peroutka_kbkit_2026}. Because $g_{ij}(r)$ is only known up to half the (finite) box edge, Eq.~\eqref{eq:kbi} is evaluated with the analytical hypersphere finite-volume weighting of Kr\"uger~\emph{et al.}~\cite{kruger_kirkwoodbuff_2013,kruger_size_2018}, applied to an RDF first corrected for the finite-system particle-number depletion of Ganguly and van~der~Vegt~\cite{ganguly_convergence_2013}, following the general finite-volume KB framework reviewed in Ref.~\cite{simon_kirkwoodbuff_2022}. We report  $u_2$ corrected KB integrals~\cite{kruger_size_2018}.

The KB integrals enter the activity derivative through the mean-ion-convention expression used for 1:1 electrolytes (NaCl, CsCl) by Weerasinghe and Smith~\cite{weerasinghe_kirkwoodbuff_2003} and Zhang~\emph{et al.}~\cite{zhang_scalable_2023}:
\begin{align}
  \Gamma = \frac{\partial \ln a_{\pm}}{\partial \ln c}
  &= \frac{1}{1 + \rho_\mathrm{ion}\left(G_{cc} - G_{co}\right)}, \label{eq:activity-derivative-11} \\
  G_{cc} &= \tfrac{1}{4}\!\left(G_{++} + G_{--} + 2G_{+-}\right), \\
  G_{co} &= \tfrac{1}{2}\!\left(G_{+O} + G_{-O}\right),
\end{align}
with $\rho_\mathrm{ion}=\nu\rho_\mathrm{salt}$ the total ion number density, $\rho_\mathrm{salt}$ the formula-unit number density and $\nu$ the number of ions per formula unit. For the 2:1 electrolytes CaCl$_2$ and MgCl$_2$, $G_{cc}$ and $G_{co}$ are instead weighted by the ion mole fractions $x_c = \nu_c/\nu$, $x_a = \nu_a/\nu$ ($\nu_c=1$, $\nu_a=2$, $\nu=3$), as used for MgCl$_2$ by Grotz \emph{et al.}~\cite{grotz_optimized_2021}, following
Refs.~\cite{weerasinghe_kirkwoodbuff_2003,Mamatkulov2013}:
\begin{align}
  G_{cc} &= \tfrac{1}{9}\!\left[G_{++} + 4\left(G_{--} + G_{+-}\right)\right], \\
  G_{co} &= \tfrac{1}{3}G_{+O} + \tfrac{2}{3}G_{-O},
  \label{eq:activity-derivative-21}
\end{align}
with $\Gamma$ still given by Eq.~\eqref{eq:activity-derivative-11}. $\Gamma$ is computed on the molarity scale and converted to the molality scale of the experimental reference as $\Gamma_m = \Gamma_c\,(1-w)\,\rho/\rho_\mathrm{w}$, where $w$ is the mass fraction of salt, $\rho$ the simulated solution density and $\rho_\mathrm{w}$ the density of the same model's pure water, which assumes a density linear in $c$ between pure water and the simulated solution.

\subsubsection{Calculation of bulk solvent densities and shear viscosities}
\label{sec:solvent-methods}


The density is recorded every $50$\,fs. The equilibrated part of each NPT run is selected with PyMBAR~\cite{shir-chod08jcp}: for every candidate starting time $t_0$, the effective number of uncorrelated samples $N_\mathrm{eff}(t_0)$ of the remaining density time series is obtained from its statistical inefficiency, and the earliest $t_0$ with $N_\mathrm{eff}(t_0)\geq0.95\,\max N_\mathrm{eff}$ is chosen, under the constraint that at least $1.5$\,ns remain. At least the first $0.5$\,ns are discarded, and up to $4.95$\,ns where PyMBAR detects a later equilibration (acetic acid and chloroform with PET-SOL-S + D3, benzene with PET-MAD-1.5-S + D3). Densities are computed from the retained part of the NPT production runs. We use LLPR reweighting to estimate model uncertainty. Sampling uncertainty is estimated via block-averaging using 10 equivalent blocks. 

Shear viscosities are computed from the NVT production runs using the Green--Kubo relation~\cite{green1954,kubo1957},
\begin{equation}
  \eta = \frac{V}{k_\mathrm{B}T}\int_0^\infty \langle \sigma_s(t)\,\sigma_s(0)\rangle\,\mathrm{d}t = \frac{V}{2k_\mathrm{B}T}\,S(0),
  \label{eq:gk-viscosity}
\end{equation}
where $\sigma_s$ is any of the off-diagonal stress components $\sigma_{xy}$, $\sigma_{xz}$, $\sigma_{yz}$ and $S(\omega)$ is their power spectrum. Rather than integrating the noisy autocorrelation function, we estimate $S(0)$ by cepstral analysis~\cite{ercole2017,Malosso2022} as implemented in \texttt{SporTran}~\cite{ercole_sportran_2022}: the logarithm of the sample spectrum, averaged over the three components, is low-pass filtered by retaining its first $P^*$ Fourier (cepstral) coefficients, after resampling the spectrum to a cutoff frequency of $1$\,THz. The number of coefficients is $P^* = c\,P^*_\mathrm{AIC}$, with $P^*_\mathrm{AIC}$ from the Akaike information criterion~\cite{Akaike1998}. Since $P^*_\mathrm{AIC}$ can be too small to resolve a narrow low-frequency feature of the spectrum, $c$ is increased on the grid $1, 2, 3, 4, 5, 6, 8, 10, 15, 20$ until $\eta$ agrees with its values at the next two grid points within their statistical uncertainties. The estimate of $\ln\eta$ is normally distributed with an analytically known standard deviation; to this statistical uncertainty we add in quadrature half the range of $\eta$ for $c$ between the selected value and $10$, which accounts for a residual dependence on $P^*$.

Self-diffusion coefficients of the liquids are computed as for the ions (Sec.~\ref{sec:diffusion-methods}), from a linear fit of the mean-squared displacement of the molecular centers of mass, here taken from the NVT production runs used for the viscosities. The finite-size correction uses the box length and the model's own viscosity of the same liquid; further details are given in SI Sec.~\ref{SI-sec:si-solvent-diffusion}.


\subsection{Water autoionization simulations}
\subsubsection{$\mathrm{p}K_\mathrm{w}$ calculation}
The autoionization constant is obtained through the potential of mean force $A(r)$:
\begin{equation}
    K = \frac{1}{{c^\circ}^2V}\left\{\int_0^{r_\mathrm{c}} 4\pi r^2 \exp\left[-\beta \left(A(r) - C\right) \right] \mathrm{d}r\right\}^{-1},
    \label{eq:equilib-const}
\end{equation}
where $r_\mathrm{c}=7$\,\AA, $\beta=1/k_\mathrm{B}T$, $c^\circ$ is converted into $(\SI{1660.5391}{\angstrom^{3}})^{-1}$, $V$ is the volume of the simulation box, and $C$ is a constant for removing the size effect caused by the box shape, calculated in the same way as defined in Ref.~\cite{xu2026quantitativemodelingacidbaseequilibria}.

$A(r)$ is accessible from the free energy curve $G(s)$, which is calculated through reweighting via
\begin{equation}
    G(s) = -\frac{1}{\beta}\ln
    \frac{\left\langle\delta\left(s-s(\mathbf{R})\right)e^{\beta V_\mathrm{bias}\left(s(\mathbf{R})\right)}\right\rangle_\mathrm{bias}}
    {\left\langle e^{\beta V_\mathrm{bias}\left(s(\mathbf{R})\right)}\right\rangle_\mathrm{bias}},
    \label{eq:reweight}
\end{equation}
where $\langle\cdot\rangle_\mathrm{bias}$ indicates an average over the biased ensemble, $\delta(\cdot)$ is the Dirac delta, $s$ denotes the charge-separation coordinate, and $\mathbf{R}$ represents the positions of the atoms in the simulation system.
The free energy curve is converted into the potential of mean force by
\begin{equation}
    A(r)=G(r)+{k_\mathrm{B}T}\ln{(4\pi r^2)},
\end{equation}
where we replace the charge-separation coordinate $s$ with the radial distance $r$ between the hydronium and hydroxide.

\subsubsection{Nuclear quantum effects correction}
Quantum thermodynamic integration~\cite{kirkwood_statistical_1935, tuckerman_statistical_2023, chen-ceri18prb} allows us to calculate the quantum correction to the classical free energy through: 
\begin{equation}
    \Delta\Delta G_\mathrm{NQE} = 2\int_{0}^{1}\frac{\left\langle T\right\rangle^\mathrm{D}_{1/y^2} - \left\langle T\right\rangle^\mathrm{A}_{1/y^2}}{y}\,\mathrm{d}y,
    \label{eq:ddg-nqe}
\end{equation}
where $\mathrm{D}$ and $\mathrm{A}$ stand for the dissociated and associated states, respectively, and $y^2=m^\mathrm{phys}/m$, representing the ratio of the real particle masses and the simulation particle masses.

\section{Results}
\subsection{Systematic exploration of monatomic ions in water}
\label{sec:infinite-dilution}

\begin{figure*}[!t]
  \centering
  \includegraphics[]{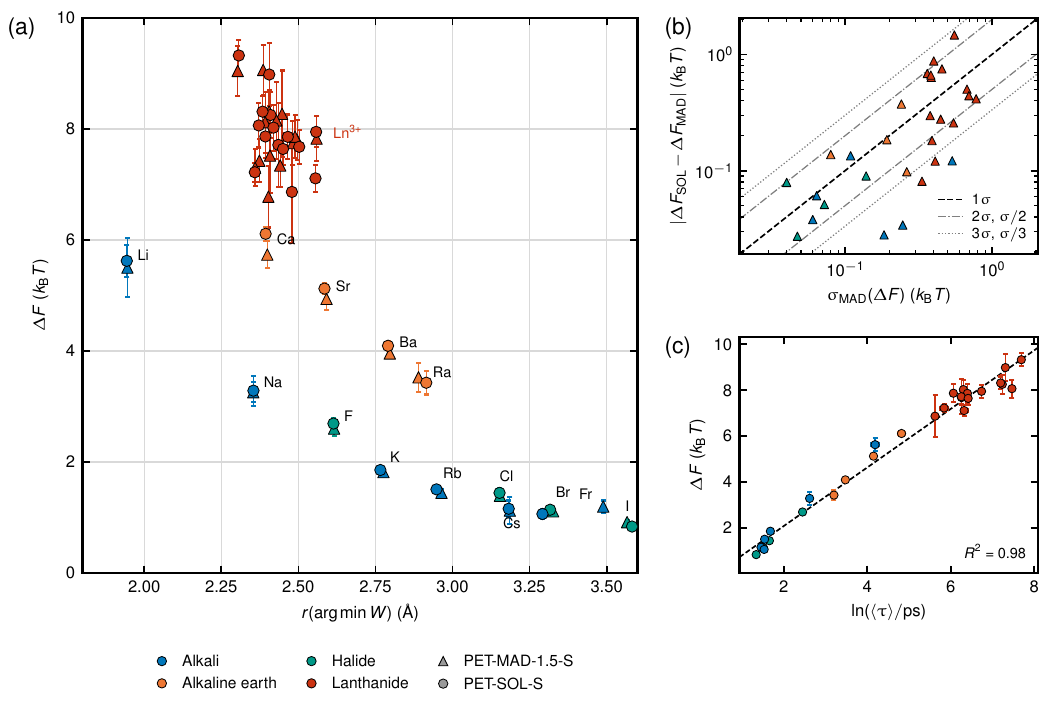}
  \caption{(a) First-shell free energy difference $\Delta F$ against the position of the PMF minimum
  (first RDF peak), $r_\mathrm{min}=\arg\min W$, for every ion in the dilute limit from 5\,ns NVT trajectories,
  comparing PET-MAD-1.5-S (triangles) and PET-SOL-S (circles) on the same axes. (b) Absolute model difference
  $|\Delta F_\mathrm{SOL}-\Delta F_\mathrm{MAD}|$ between PET-SOL-S and PET-MAD-1.5-S against the LLPR committee
  uncertainty $\sigma_\mathrm{MAD}(\Delta F)$ of PET-MAD-1.5-S for each ion (log-log); the lines mark 1, 2 and
  3$\sigma$. (c) $\Delta F$ vs the logarithm of mean residence time $\tau$ across the ion set for PET-SOL-S, with error
  bars as defined in Sec.~\ref{sec:mrt-methods}. }
  \label{fig:ion-scan}
\end{figure*}
The 31 monatomic ions of the alkali, alkaline-earth, halide (F$^-$ to I$^-$)
and lanthanide series are simulated as a single ion in a periodic box of water without a compensating
counter-ion. Ra$^{2+}$ is the only one of these ions that is not part of MAD-SOL (Table~\ref{tab:cations}), so it probes how the models extrapolate to an ion without solvated training data. It continues the alkaline-earth trend, with $r_\mathrm{min}=2.91$\,\AA{} for PET-SOL-S beyond the $2.79$\,\AA{} of Ba$^{2+}$, and all three models agree to within $0.03$\,\AA{} at an LLPR uncertainty only slightly larger than for Ba$^{2+}$. For every ion we obtain the ion--O RDF and PMF and from them the first-shell barrier $\Delta F$ (Eq.~\eqref{eq:dF},
Fig.~\ref{fig:rdf-pmf-cs}), together with the mean residence time $\langle\tau\rangle$ of water in the
first shell (Sec.~\ref{sec:mrt-methods}). All values are collected in Table~\ref{SI-tab:shell_summary} of
the SI. We compare three models: PET-MAD-1.5-S, PET-SOL-S and PET-SOL-S + D3. We find that the D3 correction degrades the accuracy of ion--O
and O--O RDFs (as already observed for the revPBE-D3 functional~\cite{Kostal2023}), which is why in the following results the focus is on the difference between the universal PET-MAD-1.5-S and PET-SOL-S models, without D3 terms.
Figure~\ref{fig:ion-scan}(a) places all ions on a common free-energy scale, plotting $\Delta F$ against
the position of the PMF minimum, $r_\mathrm{min}$. Be$^{2+}$ and Mg$^{2+}$ are not shown: for Be$^{2+}$ with all models and for Mg$^{2+}$ with PET-MAD-1.5-S, no water is found at the first RDF minimum within $5$\,ns ($g_\mathrm{min}=0$), so $\Delta F$ is not finite, and for Mg$^{2+}$ with PET-SOL-S the residence time exceeds $2.5$\,ns, so that $\Delta F\approx12\,k_\mathrm{B}T$ rests on very few exchange events. $\Delta F$ spans more than an order of magnitude, from below
$1\,k_\mathrm{B}T$ for the heavy halides to $6.8$--$9.3\,k_\mathrm{B}T$ for the lanthanides, and decreases with increasing $r_\mathrm{min}$ within each
group, following the decreasing charge density of the ion. This ordering reproduces the classical distinction between strongly hydrated ions, whose first-shell water exchanges more slowly than in bulk water, and weakly hydrated ions such as Rb$^+$, Cs$^+$ or I$^-$, whose shell water exchanges about as fast as bulk water~\cite{helm_inorganic_2005}. The two models agree closely on both coordinates: the median absolute difference in $\Delta F$ is $0.18\,k_\mathrm{B}T$, and the PMF minima coincide to within a few hundredths of an \AA{} for all ions except Fr$^+$.
Nonetheless, uncertainty quantification via LLPR shows that PET-SOL-S is much more confident in the PMF than PET-MAD-1.5-S. This is especially relevant in weakly associating larger ions such as Cs$^+$, shown in Fig.~\ref{fig:rdf-pmf-cs}. Figure~\ref{fig:ion-scan}(b) relates the PET-MAD-1.5-S committee uncertainties in $\Delta F$ to the absolute PET-MAD-1.5-S vs PET-SOL-S differences $\Delta \Delta F$. $66\%$ of the ions are within $1\sigma$, $93\%$ within $2\sigma$ and all ions within $3\sigma$. The results are roughly Gaussian distributed, suggesting that the uncertainty provided by the LLPR committee is a good measure for assessing how far the model is from a ground truth, which is approximated by the fine-tuned model. 

The MRT $\langle \tau \rangle$ (Eq.~\eqref{eq:mrt}) of first-shell water is the standard measure of ion--water exchange dynamics. In classical transition state theory~\cite{Glasstone1941TheTO}, the exchange rate follows an Arrhenius-type expression,
\begin{equation}
    k_\mathrm{ex} = \langle \tau \rangle^{-1} = A_0\, e^{-\beta\Delta F},
\end{equation}
where $A_0$ is an attempt frequency and $\Delta F$ the free-energy barrier, so that
\begin{equation}
    \ln \langle \tau \rangle = \beta\Delta F - \ln A_0 .
\end{equation}
If $A_0$ is approximately ion-independent, $\ln\langle\tau\rangle$ should therefore vary linearly with $\beta\Delta F$ with unit slope. Figure~\ref{fig:ion-scan}(c) confirms the linear relation: for PET-SOL-S, $\ln\langle\tau\rangle$ correlates with $\beta\Delta F$ across 29 ions ($R^2 = 0.98$; Be$^{2+}$ and Mg$^{2+}$ are not included, as in panel (a)). Exchange is thus barrier-dominated, and the static $g(r)$ alone is sufficient to rank ions by their exchange times. The slope of $\beta\Delta F$ against $\ln\langle\tau\rangle$, however, is $1.28$ rather than $1$, so the radial barrier systematically overestimates differences in the effective barrier to exchange. This indicates that the ion--oxygen distance alone is not a complete reaction coordinate for the exchange process, with the true reaction coordinate depending on solvent and hydrogen bond reorganization among other contributions. Furthermore, the slope also depends on the cutoff used to define the survival function.

Within the alkali series, both models reproduce the increase of the first-shell radius $r_\mathrm{min}$, Li$^+<$ Na$^+<$ K$^+<$ Rb$^+$~\cite{mahler_study_2012}, and the corresponding decrease of the residence times, Li$^+>$ Na$^+>$ K$^+>$ Rb$^+$~\cite{helm_inorganic_2005}. The two models differ for the heaviest alkali ion Fr$^+$. PET-SOL-S continues the alkali series smoothly: Fr$^+$ has its first shell
$0.11$\,\AA{} further out than Cs$^+$ and a slightly lower barrier ($1.06$ vs.\ $1.16\,k_\mathrm{B}T$),
but a slightly longer residence time ($4.61\pm0.08$ vs.\ $4.28\pm0.06$\,ps). A residence time of Fr$^+$
longer than that of Cs$^+$ was also found in ab initio MD, where it was attributed to non-equilibrium
solvent effects rather than to a higher barrier~\cite{roy_finding_2018}. PET-MAD-1.5-S places the Fr$^+$
shell $0.30$\,\AA{} further out than Cs$^+$, with a higher barrier ($1.20$ vs.\ $1.12\,k_\mathrm{B}T$) and a residence time of $6.4$\,ps.
\par
For the alkaline-earth ions, both models reproduce the increase of $r_\mathrm{min}$, Be$^{2+}<$ Mg$^{2+}<$ Ca$^{2+}<$ Sr$^{2+}$~\cite{pappalardo_hydration_2021}, and the decrease of the MRT, Be$^{2+}>$ Mg$^{2+}>$ Ca$^{2+}>$ Sr$^{2+}$~\cite{helm_inorganic_2005}.  For the halides, $r_\mathrm{min}$ increases as F$^-<$Cl$^-<$Br$^-<$I$^-$ and the MRT decreases as F$^->$ Cl$^->$ Br$^->$ I$^-$, reproducing the trend in $r_\mathrm{min}$ from experiment \cite{antalek_solvation_2016} and the MRT trend from simulations with higher-level many-body potentials \cite{agnew_molecular_2025}.  Both models capture the lanthanide contraction. The first-shell peak moves from $2.56$\,\AA{} for La$^{3+}$ to $2.30$\,\AA{} for Lu$^{3+}$, with larger steps at the beginning of the series, in agreement with the Ln--O distances from EXAFS~\cite{persson_hydration_2008}, and the coordination number decreases gradually from $8.9$ to $7.9$. The decrease is not strictly monotonic. Dy$^{3+}$ lies $\approx0.015$\,\AA{} further out than Tb$^{3+}$, which is close to the resolution of our analysis, and Yb$^{3+}$ lies $\approx0.1$\,\AA{} further out than expected from the series, in both models. Since Yb$^{3+}$ is the lanthanide closest to a closed $4f$ shell, this might reflect a partially divalent description of Yb in the reference calculations. In contrast to the structure, the first-shell dynamics and $\Delta F$ show no clear trend along the series. $\Delta F$ varies between $6.9$ and $9.3\,k_\mathrm{B}T$ without a systematic dependence on the atomic number, and the differences between neighboring ions are comparable to the committee uncertainty. Resolving such subtle trends across the lanthanide series would, however, require spin-polarized reference calculations that explicitly treat the open shells and the multi-reference character of $f$-block elements. \\

To show that our single-ion boxes correspond to the correct charge state and do not depend on the counter-ion balance, we simulate several FeCl$_x$ salts for $x=0,1,2,3,4$, with the same setup, i.e. a single Fe ion and the stoichiometric amount of Cl. Comparison of the resulting RDFs shows that there is no jump in $r_\mathrm{min}$ of the Fe--O RDF with increasing counterion number. This suggests that, even for ambiguous ions, the ion's effective charge or oxidation state predicted by PET-SOL-S does not depend on the number of counterions, at least at low concentration. This is also a clear example of a limitation of PET-SOL and PET-MAD. As short-range models that do not treat charge explicitly, they cannot distinguish between charge states, nor infer them from an assumption of overall charge neutrality. The very fact that we can obtain meaningful ion solvation data from single-ion boxes indicates that this family of local models infers the most likely charge state for an ion rather than using information on the global state. More details on this comparison and representative individual RDFs, and within-group $\Delta F$ vs $\ln{\langle \tau \rangle}$ plots for PET-MAD-1.5-S, PET-SOL-S and PET-SOL-S + D3 for the full ion scan are collected in Secs.~\ref{SI-sec:multivalent} and~\ref{SI-sec:si-mrt-scan} of the Supporting Information.

\subsection{Finite-concentration electrolyte solutions}
\label{sec:finite-conc}

CsCl, NaCl, CaCl$_2$ and MgCl$_2$ are simulated at finite concentration
(Sec.~\ref{sec:finite-conc-methods}) with PET-MAD-1.5-S, PET-SOL-S and PET-SOL-S+D3 to
probe ion--ion correlations, thermodynamics and dynamics that the single-ion boxes cannot
access. The four salts span the lyotropic series from the strongly hydrated kosmotropes Mg$^{2+}$ and Ca$^{2+}$ over Na$^+$ to the chaotropic Cs$^+$. The chloride salts are simulated at $\approx 1$\,M, with box sizes of roughly $25$\,\AA{}; the exact numbers of ions and
water molecules in each box are listed in Table~\ref{SI-tab:high-conc-1M-composition} of the SI.
Table~\ref{tab:high-conc-summary} collects the self-diffusion coefficients, the thermodynamic
factor $\Gamma$, the first-shell cation--O structure and the water reorientation around the cation; Fig.~\ref{fig:electrolyte-1M} compares the cation diffusivity relative to water (a), $\Gamma$ (b), the
first-shell cation--O distance (c), the contact ion pairing (d) and the water reorientation in the cation
hydration shell (e) between salts, including experimental references when available.

\begin{table*}[htbp]
  \footnotesize
  \caption{Transport, thermodynamic and structural properties of the $\approx1$\,M
  finite-concentration electrolyte solutions (Sec.~\ref{sec:finite-conc-methods}):
  self-diffusion coefficients ($10^{-5}$\,cm$^2$\,s$^{-1}$) of the cation, Cl$^-$ and
  water O from Einstein-relation MSD fits (Sec.~\ref{sec:diffusion-methods}),
  Yeh-Hummer-corrected using the model's own pure-water viscosity; the salt
  thermodynamic factor $\Gamma\equiv\partial\ln a_\pm/\partial\ln c$ from the
  $u_2$-corrected KBI estimator (Sec.~\ref{sec:activity-methods}), converted from the
  simulated molarity scale to the molality scale of the experimental reference; the position
  $r_\mathrm{min}$ (\AA) of the first cation--O RDF peak and the cation--O coordination number CN to
  the first minimum (Sec.~\ref{sec:rdf-methods}); and the water reorientation time in the first
  hydration shell of the cation relative to bulk water,
  $\tau_\mathrm{reor}^\mathrm{shell}/\tau_\mathrm{reor}^\mathrm{bulk}$
  (Sec.~\ref{sec:reorientation-methods}). Uncertainties are the combined-replica SEM ($D$,
  $\tau_\mathrm{reor}$ ratio) or the SEM over 12 blocks ($\Gamma$, $r_\mathrm{min}$, CN).
  $\Gamma_\text{exp}$ is the Pitzer-equation value~\cite{pitzer_thermodynamics_1973} evaluated at each
  system's own simulated molality (averaged over the three models' slightly different
  simulated concentrations), with the 298\,K parameters, whereas the simulations are at 330\,K; experimental $r_\mathrm{min}$ and CN are the range of the X-ray and neutron diffraction and EXAFS values compiled in
  Ref.~\cite{ohtaki_structure_1993}.}
  \label{tab:high-conc-summary}
  \centering
  \begin{tabular*}{\linewidth}{@{\extracolsep{\fill}}l l c c c c c c c@{}}
    \toprule
    Salt & Model / reference & $D_\text{cation}$ & $D_{\text{Cl}^-}$ & $D_\text{O}$ & $\Gamma$ & $r_\mathrm{min}$ & CN & $\tau_\mathrm{reor}^\mathrm{shell}/\tau_\mathrm{reor}^\mathrm{bulk}$ \\
    \midrule
        \multirow{4}{*}{CsCl (Cs$^+$)}
      & PET-MAD-1.5-S & $2.76 \pm 0.12$ & $2.75 \pm 0.05$ & $3.41 \pm 0.02$ & $0.838 \pm 0.024$ & $3.18 \pm {<}0.01$ & $9.9 \pm 0.1$ & $0.97 \pm {<}0.01$ \\
      & PET-SOL-S & $2.80 \pm 0.15$ & $2.88 \pm 0.04$ & $3.40 \pm 0.04$ & $0.875 \pm 0.014$ & $3.18 \pm {<}0.01$ & $10.1 \pm 0.1$ & $0.96 \pm {<}0.01$ \\
      & PET-SOL-S + D3 & $2.48 \pm 0.04$ & $2.72 \pm 0.14$ & $3.22 \pm 0.02$ & $0.825 \pm 0.022$ & $3.19 \pm {<}0.01$ & $11.6 \pm {<}0.1$ & $1.03 \pm {<}0.01$ \\
      & experiment & $1.87$\textsuperscript{\citenum{chakrabarti_cation_1994}} & $1.75$\textsuperscript{\citenum{mills_self-diffusion_1957}} & $2.45$\textsuperscript{\citenum{muller__1996}} & $0.852$ & 2.95--3.15\textsuperscript{\citenum{ohtaki_structure_1993}} & 6--8\textsuperscript{\citenum{ohtaki_structure_1993}} & -- \\
    \midrule
    \multirow{4}{*}{NaCl (Na$^+$)}
      & PET-MAD-1.5-S & $2.02 \pm 0.05$ & $2.81 \pm 0.03$ & $3.21 \pm 0.03$ & $0.945 \pm 0.031$ & $2.35 \pm {<}0.01$ & $5.5 \pm {<}0.1$ & $1.15 \pm 0.01$ \\
      & PET-SOL-S & $2.05 \pm 0.08$ & $2.58 \pm 0.06$ & $3.18 \pm 0.03$ & $0.909 \pm 0.023$ & $2.36 \pm {<}0.01$ & $5.4 \pm {<}0.1$ & $1.12 \pm 0.01$ \\
      & PET-SOL-S + D3 & $1.73 \pm 0.03$ & $2.61 \pm 0.08$ & $2.94 \pm 0.02$ & $0.941 \pm 0.022$ & $2.36 \pm {<}0.01$ & $5.7 \pm {<}0.1$ & $1.33 \pm 0.01$ \\
      & experiment & $1.25$\textsuperscript{\citenum{wang_tracer-diffusion_1952}} & $1.77$\textsuperscript{\citenum{wang_tracer-diffusion_1952-2}} & $2.17$\textsuperscript{\citenum{muller__1996}} & $0.978$ & 2.37--2.50\textsuperscript{\citenum{ohtaki_structure_1993,galib_revisiting_2017}} & 4--8\textsuperscript{\citenum{ohtaki_structure_1993}} & -- \\
    \midrule
    \multirow{4}{*}{CaCl$_2$ (Ca$^{2+}$)}
      & PET-MAD-1.5-S & $1.06 \pm 0.03$ & $2.32 \pm 0.05$ & $2.79 \pm 0.03$ & $1.197 \pm 0.035$ & $2.40 \pm {<}0.01$ & $7.1 \pm {<}0.1$ & $1.63 \pm {<}0.01$ \\
      & PET-SOL-S & $1.04 \pm 0.03$ & $2.40 \pm 0.04$ & $2.81 \pm 0.04$ & $1.175 \pm 0.036$ & $2.40 \pm {<}0.01$ & $7.0 \pm {<}0.1$ & $1.67 \pm 0.01$ \\
      & PET-SOL-S + D3 & $1.05 \pm 0.02$ & $2.33 \pm 0.08$ & $2.61 \pm 0.02$ & $1.147 \pm 0.041$ & $2.40 \pm {<}0.01$ & $7.3 \pm {<}0.1$ & $1.96 \pm 0.01$ \\
      & experiment & $0.62$\textsuperscript{\citenum{wang_tracer-diffusion_1953}} & $1.54$\textsuperscript{\citenum{wang_tracer-diffusion_1953}} & $1.88$\textsuperscript{\citenum{muller__1996}} & $1.388$ & 2.36--2.46\textsuperscript{\citenum{ohtaki_structure_1993}} & 5.5--10\textsuperscript{\citenum{ohtaki_structure_1993}} & -- \\
    \midrule
    \multirow{4}{*}{MgCl$_2$ (Mg$^{2+}$)}
      & PET-MAD-1.5-S & $0.99 \pm 0.02$ & $2.28 \pm 0.09$ & $2.69 \pm 0.03$ & $1.286 \pm 0.026$ & $2.07 \pm {<}0.01$ & $6.0 \pm {<}0.1$ & $2.70 \pm 0.02$ \\
      & PET-SOL-S & $0.95 \pm 0.03$ & $2.27 \pm 0.06$ & $2.70 \pm 0.03$ & $1.289 \pm 0.044$ & $2.07 \pm {<}0.01$ & $6.0 \pm {<}0.1$ & $2.67 \pm 0.01$ \\
      & PET-SOL-S + D3 & $0.91 \pm 0.03$ & $2.22 \pm 0.08$ & $2.47 \pm 0.02$ & $1.300 \pm 0.055$ & $2.06 \pm {<}0.01$ & $6.0 \pm {<}0.1$ & $3.25 \pm 0.03$ \\
      & experiment & $0.53$\textsuperscript{\citenum{harris_effect_1978}} & $1.38$\textsuperscript{\citenum{harris_effect_1978}} & $1.69$\textsuperscript{\citenum{muller__1996}} & $1.452$ & 2.00--2.12\textsuperscript{\citenum{ohtaki_structure_1993}} & 6--8.1\textsuperscript{\citenum{ohtaki_structure_1993}} & -- \\
    \bottomrule

  \end{tabular*}
  \vspace{8pt}
  \centering
  \includegraphics[width=7.0in]{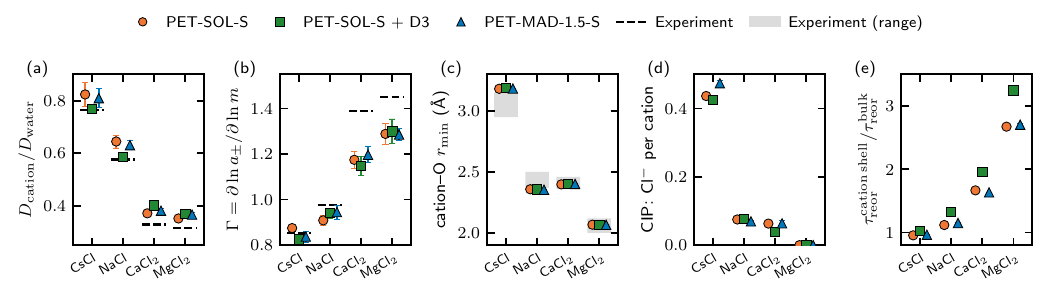}
  \captionof{figure}{Finite-concentration ($\approx1$\,M) observables against experiment and between
  salts (values in Table~\ref{tab:high-conc-summary} where listed), for PET-SOL-S, PET-SOL-S + D3 (open markers) and PET-MAD-1.5-S;
  dashed segments are experiment. (a) Cation self-diffusion coefficient relative to that of water in the
  same simulation (Yeh--Hummer corrected as in Table~\ref{tab:high-conc-summary}). (b) Thermodynamic factor
  $\Gamma$ on the molality scale against the Pitzer value. (c) Position of the first cation--O RDF peak against several experimental results. (d) Number of Cl$^-$ in contact with a cation (contact ion
  pairs), integrated to the first minimum of the cation--Cl RDF. (e) Water reorientation time ($C_2$,
  amplitude-weighted mean) in the first hydration shell of the cation, defined by the first minimum of
  the cation--O RDF, relative to bulk water. Error bars are replica (a, e) or block (b--d) standard
  errors.}
  \label{fig:electrolyte-1M}
\end{table*}

\paragraph{Hydration structure}
The first-shell structure of the cations is essentially unchanged from the dilute limit. The first
cation--O peak (Table~\ref{tab:high-conc-summary}, Fig.~\ref{fig:electrolyte-1M}c) lies at
$2.06$--$2.07$\,\AA{} for Mg$^{2+}$, $2.35$--$2.36$\,\AA{} for Na$^+$, $2.40$\,\AA{} for Ca$^{2+}$ and $3.18$--$3.19$\,\AA{} for Cs$^+$ in all
three models, within $0.01$\,\AA{} of the single-ion simulations (Table~\ref{SI-tab:shell_summary}). Compared
with the experimental range, the Mg$^{2+}$ and Ca$^{2+}$ distances lie within it and Cs$^+$ lies $0.03$--$0.04$\,\AA{} above
its upper end. For Na$^+$, earlier diffraction studies report $2.41$--$2.50$\,\AA{}~\cite{ohtaki_structure_1993},
but a recent X-ray diffraction study with higher spatial resolution ($Q_\mathrm{max}=24$\,\AA$^{-1}$), confirmed by
Na K-edge EXAFS, resolves the Na--O peak from the O--O peak of water and finds a shorter distance of
$2.37$--$2.38$\,\AA{}~\cite{galib_revisiting_2017}, in line with our $2.35$--$2.36$\,\AA{}. Experimental hydration numbers scatter widely between methods and
concentrations~\cite{ohtaki_structure_1993}, from $4$ to $8$ for Na$^+$, $6$ to $8.1$ for Mg$^{2+}$, $5.5$ to $10$ for Ca$^{2+}$ and $6$
to $8$ for Cs$^+$. The coordination numbers of Mg$^{2+}$ ($6.0$ in all three models, at the lower end of the experimental range), Na$^+$ ($5.4$--$5.7$) and Ca$^{2+}$ ($7.0$--$7.3$) lie within
these ranges. For Cs$^+$ ($9.9$--$11.6$) they lie above, but the first minimum of the cation--O RDF is shallow and broad, so that the coordination
number changes by more than one water molecule when the cutoff is shifted by $0.2$\,\AA{} and is not a
reliable comparison. Contact ion pairs (Fig.~\ref{fig:electrolyte-1M}d) are absent for Mg$^{2+}$ and rare in the solutions of the other
strongly hydrated cations, with $0.04$--$0.07$ (Ca$^{2+}$) and $0.07$--$0.08$ (Na$^+$) Cl$^-$ per cation,
but frequent for Cs$^+$ ($0.43$--$0.47$): Mg$^{2+}$, Ca$^{2+}$ and Na$^+$ retain their hydration shells, whereas the
weakly hydrated Cs$^+$ and Cl$^-$ readily pair. The three models agree closely; the D3 correction slightly
increases the coordination numbers of all cations and reduces the number of Ca$^{2+}$--Cl$^-$ contact
pairs.

\paragraph{Diffusivity}
In order to assess the models' capabilities in reproducing transport properties
of ionic solutions, we compare self-diffusivities of ions and water molecules. This is not possible for the single-ion dilute-limit simulations, due to a lack of statistics. All three models simulated at $330$\,K systematically
overestimate ionic self-diffusion with respect to the $298$\,K references. Water
diffusion $D_\text{O}$ is fastest in every system but is itself overestimated by
$31$--$60$\,\%, so that a large part of the bias originates in the water network rather than in ion-specific solvation. Relative to pure water simulated with the same model (Table~\ref{tab:simulated_solvent_properties_330K} and SI Sec.~\ref{SI-sec:si-solvent-diffusion}), all three models reproduce the experimental ordering of the salt effect on water mobility, $D_\text{O}/D_\text{O}^\text{pure}$ decreasing from CsCl ($1.00$--$1.06$) over NaCl ($0.91$--$1.00$) and CaCl$_2$ ($0.81$--$0.87$) to MgCl$_2$ ($0.77$--$0.84$), compared with $1.07$, $0.94$, $0.82$ and $0.74$ from the experimental values at $298$\,K. To account for the thermal effect, we normalize the ion diffusivity by the self-diffusivity of water from the same simulations. The
\emph{relative} cation/water mobility tracks hydration strength correctly across all three models: $D_\text{cation}/D_{\text{H$_2$O}}$ is smallest for the kosmotropic Mg$^{2+}$ and Ca$^{2+}$,
intermediate for Na$^+$ and close to unity for chaotropic Cs$^+$. Clearly, lyotropic tendencies are well captured, as the ion mobility follows the hydration strength. This is expected, as a strong hydration shell slows down ion movement. Absolute diffusivities thus mainly reflect the temperature difference with the references, while the relative mobilities, which largely cancel it, are well reproduced. Model differences are smaller than the discrepancy with experiment. 

\paragraph{Hydration shell dynamics}
A good estimator for structure-making or structure-breaking is the autocorrelation of water orientation around the ions. Relative to bulk water the reorientation is slowed down in the first solvation shell for Mg$^{2+}$ by a factor of $2.7$--$3.2$, for Ca$^{2+}$ by a factor of $1.6$--$2.0$ and a factor of $1.1$--$1.3$ for Na$^+$, while water reorients roughly at the same rate around Cs$^+$. In bulk water, the slow time constant of the bi-exponential fit, $\tau_2=1.8$--$2.5$\,ps, is close to the experimental reorientation time of $2.5$\,ps at room temperature~\cite{rezus_orientational_2005}. The three models agree on the ordering, with the dispersion correction strengthening the slowdown for Mg$^{2+}$, Ca$^{2+}$ and Na$^{+}$. Further, we compare water--water hydrogen bond dynamics. We find that hydrogen bonds are more stable in the solvation shells of Mg$^{2+}$ (by a factor of $1.9$--$2.0$) and Ca$^{2+}$ (by $15$--$26$\,\%), while there is not a strong influence of Na$^{+}$ and Cs$^{+}$ on hydrogen bond lifetimes, relative to the bulk. Results are shown in Table~\ref{SI-tab:si-hbond-ratios} of the SI. \\
The mean residence time of water in the first shell of the cation, computed as in the dilute limit
(Table~\ref{SI-tab:si-hbond-ratios}), follows the same hydration-strength ordering, Ca$^{2+}$ ($79$--$100$\,ps)
$\gg$ Na$^+$ ($13.3$--$13.9$\,ps) $\gg$ Cs$^+$ ($4.2$--$5.0$\,ps), and stays close to the dilute-limit values
(Table~\ref{SI-tab:shell_summary}), which supports the picture of strongly kosmotropic Ca$^{2+}$ and weakly chaotropic Cs$^+$. For Mg$^{2+}$, the water survival function of the first shell does not decay within the trajectories, so $\langle\tau\rangle$ cannot be determined, consistent with its experimental water-exchange time of the order of microseconds~\cite{helm_inorganic_2005}.

\begin{figure*}[ht]
  \centering
  \includegraphics[width=\textwidth]{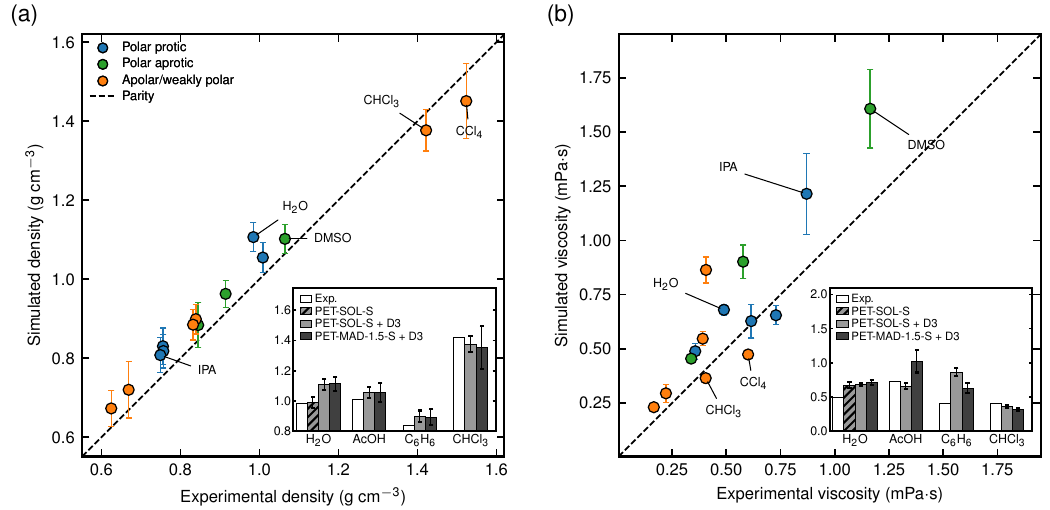}  
  \caption{Parity plots of solvent densities (a) and viscosities (b) obtained from PET-SOL-S + D3 at 330\,K, compared with experiment at 330\,K.
  Insets show results from multiple models for comparison. Densities are obtained from bulk NPT simulations, while viscosities are obtained from stress autocorrelation in NVT simulations. Density error bars show model uncertainty obtained from LLPR. Viscosity error bars combine the statistical uncertainty of the cepstral analysis with its dependence on the number of cepstral coefficients (Sec.~\ref{sec:solvent-methods}).}
  \label{fig:solvent_properties_parity_plot}
\end{figure*}
\paragraph{Thermodynamics}
The thermodynamic factor $\Gamma$ is a measure of non-ideality of a component. It is tightly linked to the excess volume around the ions, and can be derived from ion--ion and ion--O Kirkwood--Buff integrals. For an ideal solution $\Gamma=1$. We find that the NaCl and CsCl thermodynamic factors agree well with the experimental reference from Pitzer~\cite{pitzer_thermodynamics_1973}. However, all models significantly underestimate the correction to CaCl$_2$. Since the deviation is shared by all models and MgCl$_2$ shows a similar one (see below) without any contact ion pairs, it most likely originates in the reference DFT data rather than in a specific Ca--Cl interaction. Fine-tuning on salt specific data could alleviate the deficiency, but is outside the scope of this work. For MgCl$_2$, all three models agree ($\Gamma=1.29$--$1.30$) and underestimate the Pitzer value of $1.452$ by $10.5$--$11.5$\,\%. The Pitzer references are evaluated with 298\,K parameters, whereas the simulations are at 330\,K; we do not correct for this, and the temperature dependence of $\Gamma$ may account for part of the deviation for the divalent salts. \\
All three models follow the same trend across the four salts, and their $\Gamma$ values agree with each other
within the sampling uncertainty (at most two combined standard errors, for CsCl), so the choice of model does not
affect $\Gamma$ beyond the statistical error. The largest deviation from experiment is found for CaCl$_2$, which every
model underestimates by $14$--$17$\,\%.

\subsection{Bulk solvent densities and viscosities}
\label{sec:solvents}

\begin{table*}[htbp]
  \caption{Simulated and experimental liquid densities and viscosities, and simulated self-diffusion coefficients, with the experimental values at the simulation temperature of 330\,K, from reference equations of state~\cite{Bell2014} (water, methanol, ethanol, benzene, toluene, hexane) and DIPPR correlations~\cite{Green2008} (all other solvents); no 330\,K density and viscosity data are available for ethylene carbonate and ethyl methyl carbonate; room-temperature values are in SI Table~\ref{SI-tab:si-solvent-properties-rt}. All models are PET-SOL-S + D3 unless otherwise specified. Density uncertainties are the LLPR committee uncertainty $\sigma_\mathrm{LLPR}$, obtained by reweighting the NPT trajectory onto the committee members with the linear cumulant expansion of Ref.~\cite{imba+21jcp}. D3 is not included in the committee and does not contribute to $\sigma_\mathrm{LLPR}$. The statistical (block) standard errors of the densities are at most $0.003$\,g\,cm$^{-3}$, at least 19 times smaller than $\sigma_\mathrm{LLPR}$. Viscosity uncertainties combine the statistical uncertainty of the cepstral analysis with its dependence on the number of cepstral coefficients (Sec.~\ref{sec:solvent-methods}). Self-diffusion coefficients $D$ are molecular center-of-mass values from the NVT viscosity runs, Yeh--Hummer corrected with the model's own viscosity; their uncertainties combine the block standard error with the propagated viscosity uncertainty. Methods for $D$ are given in Sec.~\ref{SI-sec:si-solvent-diffusion} of the SI.}
  \label{tab:simulated_solvent_properties_330K}
  \centering
  \begin{tabular*}{\linewidth}{@{\extracolsep{\fill}}l c c c c c@{}}
    \toprule
    Solvent (model) & $\rho$ & Expt. $\rho$ & $\eta$ & Expt. $\eta$ & $D$ \\
     & (g cm$^{-3}$) & (g cm$^{-3}$) & (mPa $\cdot$ s) & (mPa $\cdot$ s) & ($10^{-9}$\,m$^2$\,s$^{-1}$) \\
    \midrule
        Water & $1.11 \pm 0.04$ & $0.9848$ & $0.68 \pm 0.03$ & $0.4891$ & $3.22 \pm 0.03$ \\
    Water (PET-SOL-S) & $0.99 \pm 0.04$ & $0.9848$ & $0.67 \pm 0.04$ & $0.4891$ & $3.35 \pm 0.04$ \\
    Water (PET-MAD-1.5-S) & $0.9982 \pm 0.0003$\footnote{No LLPR evaluation; block standard error of the density.} & $0.9848$ & $0.70 \pm 0.03$ & $0.4891$ & $3.21 \pm 0.04$ \\
    Water (PET-MAD-1.5-S + D3) & $1.11 \pm 0.05$ & $0.9848$ & $0.71 \pm 0.04$ & $0.4891$ & $3.09 \pm 0.03$ \\
    Methanol & $0.83 \pm 0.05$ & $0.7559$ & $0.49 \pm 0.04$ & $0.3569$ & $2.98 \pm 0.08$ \\
    Ethanol & $0.82 \pm 0.04$ & $0.7570$ & $0.63 \pm 0.08$ & $0.6150$ & $1.47 \pm 0.08$ \\
    Propan-2-ol & $0.81 \pm 0.04$ & $0.7493$ & $1.2 \pm 0.2$ & $0.8704$ & $0.86 \pm 0.05$ \\
    Acetic acid & $1.06 \pm 0.04$ & $1.0088$ & $0.66 \pm 0.04$ & $0.7291$ & $1.47 \pm 0.04$ \\
    Acetic acid (PET-MAD-1.5-S + D3) & $1.06 \pm 0.07$ & $1.0088$ & $1.0 \pm 0.2$ & $0.7291$ & $1.35 \pm 0.05$ \\
    N,N-dimethylformamide & $0.96 \pm 0.03$ & $0.9146$ & $0.90 \pm 0.08$ & $0.5778$ & $1.80 \pm 0.03$ \\
    Dimethyl sulfoxide & $1.10 \pm 0.04$ & $1.0648$ & $1.6 \pm 0.2$ & $1.1638$ & $1.00 \pm 0.03$ \\
    Tetrahydrofuran & $0.88 \pm 0.06$ & $0.8451$ & $0.46 \pm 0.02$ & $0.3382$ & $3.39 \pm 0.07$ \\
    Diethyl ether & $0.72 \pm 0.07$ & $0.6691$\textsuperscript{b} & $0.23 \pm 0.01$ & $0.1659$\footnote{Saturated liquid (normal boiling point 307.6\,K).} & $5.7 \pm 0.1$ \\
    Ethylene carbonate & $1.33 \pm 0.03$ & -- & $2.3 \pm 0.2$ & -- & $0.75 \pm 0.03$ \\
    Ethyl methyl carbonate & $1.01 \pm 0.05$ & -- & $0.60 \pm 0.07$ & -- & $2.3 \pm 0.1$ \\
    Benzene & $0.90 \pm 0.04$ & $0.8392$ & $0.86 \pm 0.06$ & $0.4065$ & $1.93 \pm 0.05$ \\
    Benzene (PET-MAD-1.5-S + D3) & $0.89 \pm 0.05$ & $0.8392$ & $0.63 \pm 0.08$ & $0.4065$ & $2.35 \pm 0.07$ \\
    Toluene & $0.89 \pm 0.04$ & $0.8322$ & $0.55 \pm 0.03$ & $0.3914$ & $2.28 \pm 0.05$ \\
    Hexane & $0.67 \pm 0.05$ & $0.6250$ & $0.30 \pm 0.04$ & $0.2217$ & $4.4 \pm 0.2$ \\
    Chloroform & $1.38 \pm 0.05$ & $1.4221$ & $0.37 \pm 0.02$ & $0.4051$ & $3.66 \pm 0.07$ \\
    Chloroform (PET-MAD-1.5-S + D3) & $1.4 \pm 0.1$ & $1.4221$ & $0.32 \pm 0.02$ & $0.4051$ & $4.23 \pm 0.08$ \\
    Tetrachloromethane & $1.45 \pm 0.10$ & $1.5237$ & $0.47 \pm 0.02$ & $0.6008$ & $2.49 \pm 0.04$ \\
    \bottomrule

  \end{tabular*}
\end{table*}
Figure~\ref{fig:solvent_properties_parity_plot} and Table~\ref{tab:simulated_solvent_properties_330K} compare the densities and shear viscosities of the molecular liquids, simulated with PET-SOL-S+D3 at 330\,K, with experiment at the same temperature. Of the 16 liquids, 14 have experimental data at 330\,K; ethylene carbonate and ethyl methyl carbonate are compared with room-temperature experiment only (SI Table~\ref{SI-tab:si-solvent-properties-rt}). Because r$^2$SCAN recovers only short- and intermediate-range dispersion, the D3 correction~\cite{grimme_consistent_2010} is essential for the apolar and weakly polar liquids, whose cohesion is dominated by van der Waals interactions. With it, densities are reproduced with a mean absolute relative error of 6.6\%. Twelve of the 14 liquids are too dense: the polar aprotic solvents DMF, DMSO and THF by 3.5--5.3\%, acetic acid by 4.6\%, the aromatics, hexane and diethyl ether by 6--8\%, the alcohols by 8--10\% and water by 12\%. Only chloroform and \ce{CCl4} are too light, by 3\% and 5\%, and \ce{CCl4} also carries the largest LLPR uncertainty of the series.

Water behaves differently. PET-SOL-S without dispersion gives 0.989\,g\,cm$^{-3}$, within 0.5\% of experiment. Adding D3 makes water 12\% too dense, presumably because r$^2$SCAN already binds the hydrogen-bond network strongly and the correction double-counts part of the attraction. PET-MAD-1.5-S shows the same behavior, so this is a property of the reference level rather than of the fine-tuning. The viscosity of water is essentially unaffected by the correction: 0.68 and 0.67\,mPa\,s with and without D3, 38\% above experiment, consistent with an overestimation of the H-bond strength.

Viscosity is a far more demanding test than density, as it depends on the time scales of molecular rearrangements, and errors in the intermolecular interactions are amplified exponentially through the activation energy of viscous flow. Across the series the mean absolute relative error is 37\%, and 10 of the 14 liquids are too viscous, from 33\% for hexane to 113\% for benzene. Ethanol agrees with experiment within its uncertainty, acetic acid and chloroform are 10\% too fluid and \ce{CCl4} 21\%; for the chlorinated solvents this is consistent with their underestimated density. For the four liquids also simulated with PET-MAD-1.5-S + D3, fine-tuning on MAD-SOL changes densities by less than 2\% but viscosities by up to a factor of 1.6, without a consistent improvement with respect to experiment: the parent model is closer for benzene, PET-SOL-S for acetic acid and chloroform, and for water both are 39--45\% too viscous.

Overall, r$^2$SCAN + D3 overbinds most liquids, which the self-diffusion coefficients confirm: they are too low in most cases (SI Figs.~\ref{SI-fig:si-solvent-diffusion} and \ref{SI-fig:si-solvent-density-models}b). Simulating at 330\,K therefore partly compensates for the overbinding. Compared with room-temperature experiment (SI Table~\ref{SI-tab:si-solvent-properties-rt} and Sec.~\ref{SI-sec:si-solvent-density-models}), the mean absolute relative error for the same 14 liquids drops from 6.6\% to 3.6\% for densities and from 37\% to 22\% for viscosities. Only for the underbound \ce{CHCl3} and \ce{CCl4} does the deviation grow.

\subsection{Deep Eutectic solvents}
\label{sec:des}
\begin{figure*}[!t]
    \centering
    \includegraphics[]{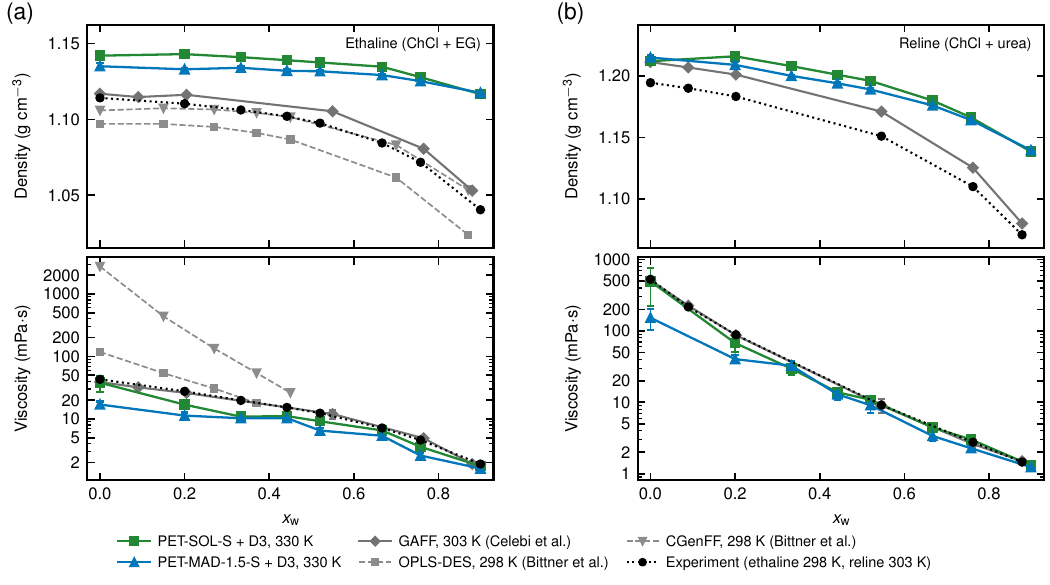}

    \caption{Densities (top) and viscosities (bottom, logarithmic scale) of (a) ethaline and (b) reline as a function of the water mole fraction $x_\mathrm{w}$, simulated with PET-SOL-S + D3 and PET-MAD-1.5-S + D3 at 330\,K and compared with experiment (dotted) at 298\,K for ethaline and at 303\,K for reline (Ref.~\cite{yadav_densities_2014}), the classical GAFF simulations with scaled charges of Ref.~\cite{celebi_structural_2019} at 303\,K, and OPLS-DES and CGenFF for aqueous ethaline at 298\,K (dashed, digitized from Ref.~\cite{bittner_comparison_2021}). Error bars are block standard errors (density) and cepstral-analysis uncertainties (viscosity).}
    \label{fig:DES_viscosities}
\end{figure*}

Deep eutectic solvents (DESs) are solvents composed of a binary or ternary mixture of compounds whose melting temperature is lower than those of the pure components. Generally, DESs are composed of hydrogen bond acceptors and neutral hydrogen bond donors that, when mixed, form a complex hydrogen bonding network with interactions between neutral and charged species. As opposed to traditional organic solvents, DESs are highly biodegradable, nonflammable, and have low vapor pressures, making them more environmentally friendly \cite{velez_simulation_2022}. Additionally, mixtures formed with DESs and water allow for tunable static and dynamic properties \cite{bittner_comparison_2021}. 

Due to the complex intermolecular interactions present in DESs, their simulation with molecular dynamics is quite difficult. When fitted to DES experimental data, classical force fields like OPLS-DES can often reproduce static properties of DESs quite well (e.g. density) \cite{velez_simulation_2022, bittner_comparison_2021}. However, for dynamic properties like viscosity, classical force fields can often fail by several orders of magnitude. The strong interactions present in DESs lead to long structural relaxation times, requiring longer simulation times to converge the viscosity due to long-lived stress correlations. Additionally, viscosity is much more sensitive to the potential being used than density because of the dependence of viscosity on intermolecular forces and the timescales of molecular rearrangements that are governed by the underlying potential. Scaling charges and adjusting Lennard-Jones parameters in classical force fields can help improve agreement with experiment, but no universal scheme exists for all DES systems \cite{velez_simulation_2022}. Consequently, the accurate simulation of DESs presents a challenging test case for evaluating the capabilities of PET-SOL on systems with strong intermolecular interactions and slow dynamics that are far outside of PET-SOL's training set. Here, we evaluate PET-SOL-S + D3 and PET-MAD-1.5-S + D3 on two DES systems, reline and ethaline mixed with various molar fractions of water, and compare their predictions of density and viscosity against experimental measurements. 

Reline and ethaline are both 1:2 mixtures of choline chloride with the hydrogen bond donors urea and ethylene glycol, respectively. Importantly, reline exhibits significant urea-urea hydrogen bonding. The strong urea--urea and urea--Cl$^-$ intermolecular interactions present in reline result in a substantially higher viscosity of reline compared to ethaline at lower molar fractions of water \cite{celebi_structural_2019}. Therefore, reline mixtures serve as an even harder test case for our models than ethaline mixtures given their strong intermolecular interactions and slow dynamics.

As shown in Fig.~\ref{fig:DES_viscosities}, both PET-SOL-S + D3 and PET-MAD-1.5-S + D3 reproduce experimental densities of reline and ethaline fairly well across the range of molar fractions of water chosen, with deviations under 8\% for all compositions. For both models and both DESs, however, as the molar fraction of water increases, the discrepancy between density obtained via simulation and experimental density also increases. This can be attributed to the D3 term overcorrecting for the attractive dispersion forces, consistent with the higher water density for D3-corrected models. 

A much more difficult test of these models' capabilities is estimating the viscosity for these DES systems. These results are shown in Fig.~\ref{fig:DES_viscosities}. For lower molar fractions of water where DESs have higher viscosities, cepstral analysis yields larger uncertainties in estimated viscosities because of longer relaxation times that cause stress correlations to converge more slowly. While our estimated viscosities at these lower mole fractions of water deviate more from experiment in absolute terms than those of the less viscous, water-rich mixtures, they remain within the correct order of magnitude. Additionally, our PET-SOL-S + D3 model outperforms the PET-MAD-1.5-S + D3 model in estimating neat ($x_w=0$) viscosities of reline and ethaline, even though both yield the correct qualitative behavior. For neat ethaline, the experimental viscosity falls within the uncertainty of the PET-SOL-S + D3 estimated viscosity. Longer simulation times would help to reduce the uncertainties associated with these more slowly relaxing systems, though systematic errors related to the models would remain. Importantly, though, our results showcase that PET-SOL-S + D3 can predict viscosities of strongly interacting DESs within reasonable accuracy despite these systems lying far outside of its training distribution and without any model-specific fine-tuning. For comparison, Fig.~\ref{fig:DES_viscosities} also shows the classical GAFF simulations with scaled charges of Celebi et al.~\cite{celebi_structural_2019} at 303\,K for both DESs. For the neat DESs, GAFF gives $39\pm4$\,mPa\,s for ethaline and $511\pm25$\,mPa\,s for reline, compared with $38\pm11$ and $494\pm271$\,mPa\,s for PET-SOL-S + D3 and $17\pm2$ and $153\pm50$\,mPa\,s for PET-MAD-1.5-S + D3, so that PET-SOL-S + D3 is comparable to a classical force field parametrized specifically for these liquids. The comparison is only qualitative, since experiment, GAFF and the MLIP simulations refer to 298, 303 and 330\,K, respectively. 

\subsection{Water autoionization}
\label{sec:autoionization}
\begin{figure}[htbp]
  \centering
  \includegraphics[width=\columnwidth]{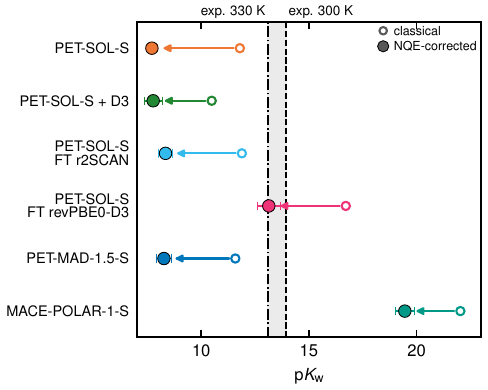}
  \caption{Water autoionization constants, expressed as $\mathrm{p}K_\mathrm{w}$. The empty symbols represent the values directly from Eq.~\eqref{eq:equilib-const}. The filled symbols include the NQE correction. PET-SOL-S, PET-SOL-S + D3, PET-SOL-S FT r$^2$SCAN, and PET-MAD-1.5-S are employed to calculate the $\mathrm{p}K_\mathrm{w}$ at \SI{330}{K}, and the others are employed to calculate the $\mathrm{p}K_\mathrm{w}$ at \SI{300}{K}. The experimental values at these two temperatures~\cite{Bandura2005} are shown as dashed lines.}
  \label{fig:pKw}
\end{figure}

All demonstrations we have considered so far do not involve chemical reactivity. Given that the ability to describe covalent bond formation is one of the main advantages of MLIPs, we now test one of the simplest, but most important, processes, namely water self-dissociation. We apply the same method as in Ref.~\cite{xu2026quantitativemodelingacidbaseequilibria} and compute the $\mathrm{p}K_\mathrm{w}$ with PET-MAD-1.5-S, PET-SOL-S, PET-SOL-S + D3, and fine-tuned versions of PET-SOL-S, as shown in Fig.~\ref{fig:pKw}.

The classical values of $\mathrm{p}K_\mathrm{w}$ given by PET-MAD-1.5-S and PET-SOL-S are close, 11.58 and 11.79, respectively. After the nuclear quantum effect (NQE) corrections are added, $\mathrm{p}K_\mathrm{w}$ becomes 8.27 and 7.71, which substantially underestimate the experimental value of 13.10 at \SI{330}{K}~\cite{Bandura2005}, consistent with the conclusion of Ref.~\cite{calegari2023probing} on the SCAN functional. Adding the D3 correction to PET-SOL lowers the classical value further (10.49), but does not show significant influence on the quantum-corrected value (7.77). To test whether the underestimation originates from poor coverage of the transition state in the training dataset, we relabel the bulk water dataset of Ref.~\cite{cheng_ab_2019} at the level of theory of this work, and fine-tune PET-SOL on it. The improvement is marginal: the classical value remains almost unchanged (11.89) and the quantum-corrected value becomes 8.34. These results, along with a previous study~\cite{calegari2023probing}, suggest that r$^2$SCAN might not be sufficiently accurate to study water autoionization.

Given the good performance of revPBE0-D3 on water~\cite{cheng_ab_2019} and acid-base equilibria~\cite{xu2026quantitativemodelingacidbaseequilibria}, we fine-tune PET-SOL on the original dataset of Ref.~\cite{cheng_ab_2019}. The results are greatly improved. The classical value becomes 16.71, and the quantum-corrected value is 13.14, much closer to the experimental value of 13.94 at \SI{300}{K}. However, both values are lower than the values reported in Ref.~\cite{xu2026quantitativemodelingacidbaseequilibria}, which might be attributed to the fact that the dataset of Ref.~\cite{cheng_ab_2019} is not designed for the purpose of studying water autoionization, and thus the coverage of the water dissociation region is worse than in Ref.~\cite{xu2026quantitativemodelingacidbaseequilibria}. These benchmarks show that, for a short-range PET architecture, data has a small impact on the predicted $\mathrm{p}K_\mathrm{w}$, and the level of theory of the reference is the most important consideration to achieve quantitative accuracy. To assess a different universal model, we also repeat the calculations with MACE-POLAR-1-S, which is trained at the $\omega$B97M-V level of theory and includes an explicit description of long-range interactions, including charge-transfer effects. The model substantially overestimates the $\mathrm{p}K_\mathrm{w}$, with a classical value of 22.03 which quantum corrections bring down to 19.45. This shows that there is still work to do to achieve quantitative predictions of reactive solution chemistry, and that for the moment PET-SOL provides a good compromise between simplicity and qualitative accuracy, which can be fine-tuned easily when a more suitable level of theory is available.  This comparison also suggests that, at least for models with a large receptive field, explicit long-range terms are neither sufficient nor strictly necessary to achieve a good description of acid-base chemistry.

The current results demonstrate that our foundation models, PET-MAD and PET-SOL, are able to describe the reaction of water autoionization and sample the related chemical space.
Though the results deviate from the experimental value due to the inaccurate DFT reference, the foundation models can serve as a chemical space explorer and help build the dataset for fine-tuning efficiently.

\section{Conclusions}
\label{sec:conclusions}

We introduce MAD-SOL, a dataset of 38\,909 solvated configurations that combines 78 cations, 35 anions and 17 solvents across 80 elements, computed at the same r$^2$SCAN level as MAD-1.5. Fine-tuning PET-MAD-1.5 on the union of the two datasets yields PET-SOL, released in an S and an XS size with an optional D3 correction, which serves as a surrogate of a single, consistent reference across the chemical space of solvation.

Solvation-specific data improve the test-set accuracy substantially without degrading the accuracy on MAD-1.5. In simulation, however, the foundation and the fine-tuned model agree closely. Across the ion scan, the median difference in the first-shell free-energy barrier is $0.18\,k_\mathrm{B}T$, and the remaining differences are captured by the calibrated LLPR uncertainty of the foundation model; the two models also agree on the structure, transport and thermodynamics of 1\,M electrolytes and on the densities of molecular liquids. Chemical diversity in the MAD-1.5 dataset alone is therefore largely enough to describe solvation, and the main benefit of the new data is a considerably more confident model. Beyond validation, the scan provides a consistent \emph{ab initio}-based map of hydration structure and water-exchange kinetics across the alkali, alkaline-earth, halide and lanthanide series.

With the model error under control, the comparison with experiment becomes a test of the reference functional. r$^2$SCAN describes hydration structure remarkably well, including the lanthanide contraction and the short Na--O distance resolved by recent X-ray diffraction. For the molecular liquids, simulations at 330\,K agree better with room-temperature experiments than with experiments at the same temperature: the mean absolute errors in density and viscosity decrease from 6.6 to 3.6\,\% and from 37 to 22\,\%. Nuclear quantum effects are not included in these simulations, and might have an impact on this comparison. The main deviations from experiment are shared by the foundation and the fine-tuned model, and are therefore properties of the reference: with the D3 correction, most molecular liquids are overbound; the thermodynamic factor of CaCl$_2$ is underestimated by 14--17\,\%; and p$K_\mathrm{w}$ is strongly underestimated. When the reference is the limiting factor, the same strategy offers a remedy: fine-tuning on revPBE0-D3 data brings p$K_\mathrm{w}$ to 13.14, close to experiment, whereas additional r$^2$SCAN data has only a marginal effect.

Overall, these results paint a positive picture for universal potentials in solution chemistry. A general-purpose model gives qualitatively correct results outside its training distribution, and its calibrated uncertainty indicates how far its predictions can be trusted. A carefully curated but computationally affordable problem-specific dataset turns it into a confident proxy of its reference, which can be compared directly with experiment or moved to a more accurate level of theory when the functional is not sufficient for the problem at hand. The short-range treatment of charge states, the lack of spin-polarized references for $f$-block ions and the accuracy of the functional remain the main limitations, and indicate natural directions for future datasets and models. MAD-SOL and the PET-SOL models are released to support these developments.

\clearpage

\section*{Supporting Information}
Parity plots of the released and baseline models on the MAD-SOL and MAD-1.5 test sets; inference speed; validation of the DFT-D3 wrapper; mean residence times and first-shell properties across the ion scan; composition of the finite-concentration electrolyte boxes and water--water hydrogen-bond dynamics; FeCl$_x$ series; uncertainty quantification; densities, self-diffusion coefficients and room-temperature properties of the bulk solvents; bulk water structure; fine-tuning details for water autoionization (appended after the references).

\begin{acknowledgments}
M.F. acknowledges support from a Research Agreement with Novartis Pharma AG.
N.H. acknowledges support from the NCCR MARVEL, a National Centre of Competence in Research, funded by the Swiss National Science Foundation (grant number 205602). 
C.M. and M.C. acknowledge support by the NCCR Separations, a National Centre of Competence in Research funded by the Swiss National Science Foundation (grant number 229280).
All authors acknowledge computational resources at the Swiss National Supercomputing Centre (CSCS), Switzerland, with project IDs lp133 and lp196 on Daint and ID mr31 under MARVEL's share on Eiger, as well as the SCITAS platform at EPFL.

\end{acknowledgments}

\section*{Data availability}
The full MAD-SOL dataset and the production trajectories are available as separate records~\cite{MAD-SOL-mca,MAD-SOL-trj-mca} on the Materials Cloud Archive~\cite{tarl+20sd}. The PET-SOL-S and PET-SOL-XS models, including their D3 variants, are available in the public \texttt{upet} GitHub repository \url{https://github.com/lab-cosmo/upet}. The scripts used for the analysis and to generate the figures and tables are available at \url{https://github.com/MarkusFas/pet-sol}.

\appendix
\section{D3 Wrapper}
\label{sec:d3-wrapper}

Dispersive interactions are crucial for correctly describing chemical and biological processes, especially when the process is dominated by non-covalent interactions.
DFT often fails to account for this weak interaction correctly.
Dispersion correction methods, such as DFT-D3~\cite{grimme_consistent_2010}, are widely used to improve the accuracy of DFT calculations.
MLIPs, as a surrogate model of DFT, also suffer from the same problem.
Though generating training data with dispersion correction is a straightforward solution, such as OMol25~\cite{levine2026openmolecules2025omol25}, most of the existing datasets are without dispersion correction~\cite{mazi+25sd, malosso_high-quality_2026, barrosoluque2026openmaterials2024omat24,kaplan2025foundationalpotentialenergysurface,cavignac2026ai}.
The lack of dispersion correction is partially due to the low importance of the dispersive interaction in the systems of interest of these datasets, but as the transferability to chemical and biological systems of the foundation MLIPs has been proven, this lack limits the further application of these models to systems where dispersive interactions play a significant role.
Therefore, we propose a \emph{wrapper} to add the dispersion correction on top of the existing models to grant them the ability to describe dispersive interactions without relabeling the training data and retraining the models.

DFT-D3 correction~\cite{grimme_consistent_2010} with the BJ damping~\cite{grimme_effect_2011} is implemented in the \texttt{metatomic} package~\cite{bigi+26jcp} as a proof-of-concept.
{DFT-D3} is implemented as a \emph{wrapper}, which does not modify the existing models; instead, it adds an extra operation after the evaluation of the wrapped model: it takes the calculated energy from the model, calculates the correction based on the input configuration, and adds the {dispersion} correction to the energy output.
The correction of the forces and the stresses are calculated through {automatic differentiation}.
The correction energy {reads:}
\begin{equation}
    E = -\frac{1}{2}\sum_{A\neq B}\sum_{n=6,8}s_n \frac{C^{AB}_n}{r^n_{AB}+f(R^{AB}_0)^n},
\end{equation}
where $A$ and $B$ denote atoms, $s_n$ is a functional-dependent parameter, $r_{AB}$ is the distance between the $AB$ atom pair, with
\begin{equation}
    R_0^{AB} = \sqrt{\frac{C_8^{AB}}{C_6^{AB}}},
\end{equation}
and
\begin{equation}
    f(R_0^{AB})= a_1R^{AB}_0+a_2,
\end{equation}
where $a_1$ and $a_2$ are also functional-dependent parameters, and $C_n^{AB} = C_6^{AB}\left(\text{CN}^A,\text{CN}^B\right)$ represents the $n$-th order dispersion coefficients of atom pair $AB$ under the given local environment represented by the coordination numbers $\text{CN}^A$ and $\text{CN}^B$.
The dispersion coefficients are interpolated between precomputed reference values, following Ref.~\cite{grimme_consistent_2010}, using the reference values of \texttt{simple-dftd3}~\cite{simple-dft-d3}.
It should be noted that the Axilrod--Teller--Muto 3-body term is not included in the current implementation yet.
The current implementation supports the correction for periodic, non-periodic, and mixed systems, to be compatible with the existing models.
The correctness of the implementation is validated by comparing the correction energy, force, and stress with the \texttt{simple-dftd3} package~\cite{simple-dft-d3}, as shown in SI Fig. S3.

To select the optimal cutoff radius, we {scan} different cutoff radii of {the DFT-D3} correction, as shown in SI Fig. S4.
When the radius is set {to} \SI{20}{\angstrom}, the correction {recovers 99.5\,\%} of the {value obtained} with a \SI{40}{\angstrom} cutoff, while {being} much faster {to compute.}
Therefore, we choose \SI{20}{\angstrom} as the cutoff radius of the correction of the S model, and choose \SI{15}{\angstrom} as the cutoff radius of the correction of the XS model.

The functional-dependent parameters are chosen to be the same as the parameters optimized for r$^2$SCAN, where $a_1=0.49484001, s_8=0.78981345, a_2=5.73083694, s_6=1.0$~\cite{ehlert2021r2scan}.

\bibliography{others,biblio,bibliographies/bibliography}

\clearpage
\onecolumngrid
\begin{center}
\textbf{\large Supporting Information for: Universal machine-learning potentials for solvation chemistry with r$^2$SCAN accuracy}
\end{center}

\makeatletter
\let\@hangfrom@section\SIhangfromsection
\let\@sectioncntformat\SIsectioncntformat
\let\thesubsection\SIthesubsection
\let\thesubsubsection\SIthesubsubsection
\@removefromreset{equation}{section}
\makeatother

\setcounter{section}{0}
\setcounter{figure}{0}
\setcounter{table}{0}
\setcounter{equation}{0}
\renewcommand{\thesection}{S\arabic{section}}
\renewcommand{\thefigure}{S\arabic{figure}}
\renewcommand{\thetable}{S\arabic{table}}
\renewcommand{\theequation}{S\arabic{equation}}


\section{Parity plots for the released models}
\label{sec:si-parity}

\begin{figure*}[htbp]
  \includegraphics[width=\textwidth]{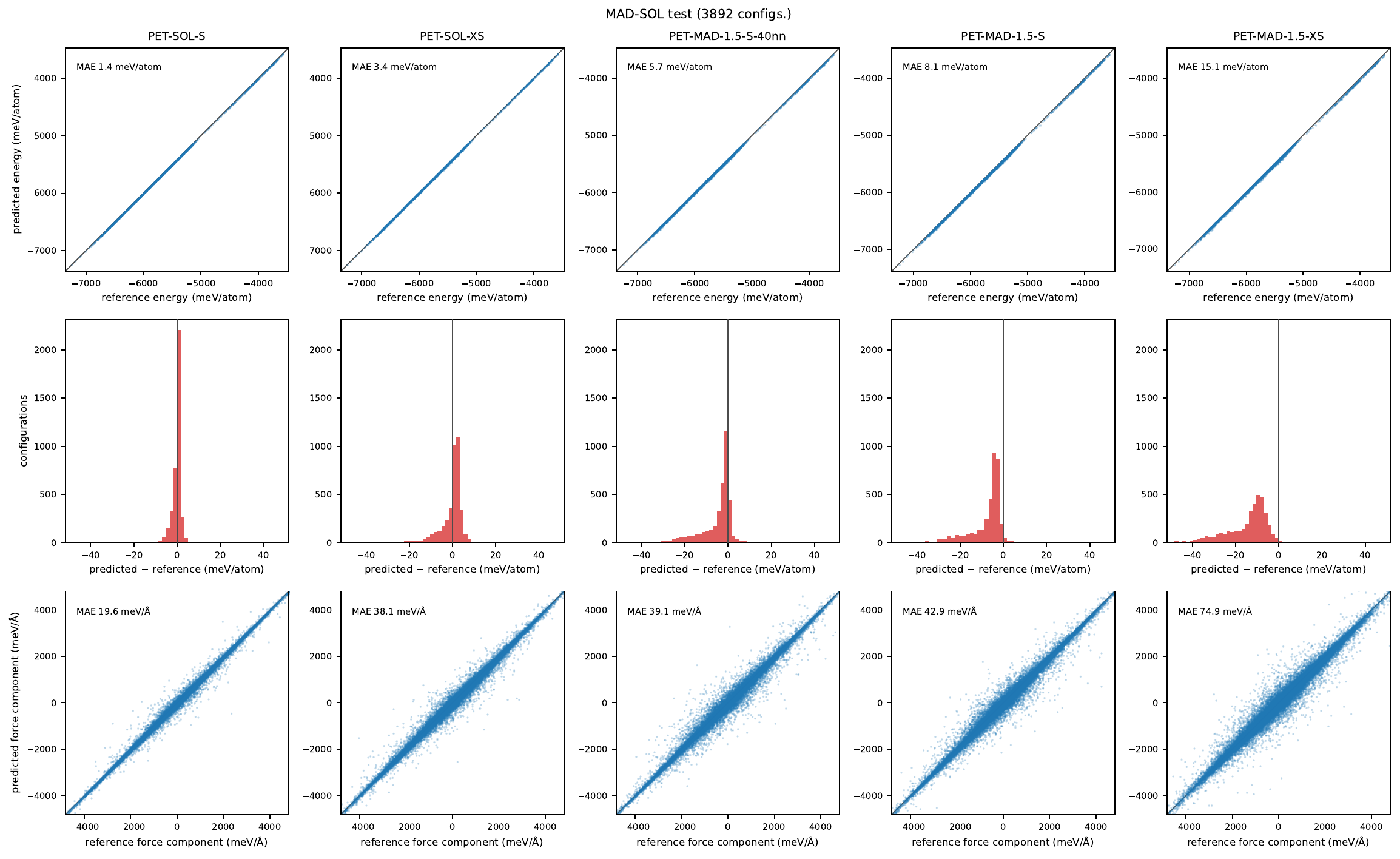}
  \caption{Parity plots on the MAD-SOL test set ({3\,892} configurations). Top row: atomization energy per atom. Middle row: histogram of the residual, predicted minus reference.
  Bottom row: Cartesian force components. Columns, from left to right: PET-SOL-S, PET-SOL-XS, PET-MAD-1.5-S-40nn, PET-MAD-1.5-S and PET-MAD-1.5-XS. 
  }
  \label{fig:si-parity-sol}
\end{figure*}

\begin{figure*}[htbp]
  \includegraphics[width=\textwidth]{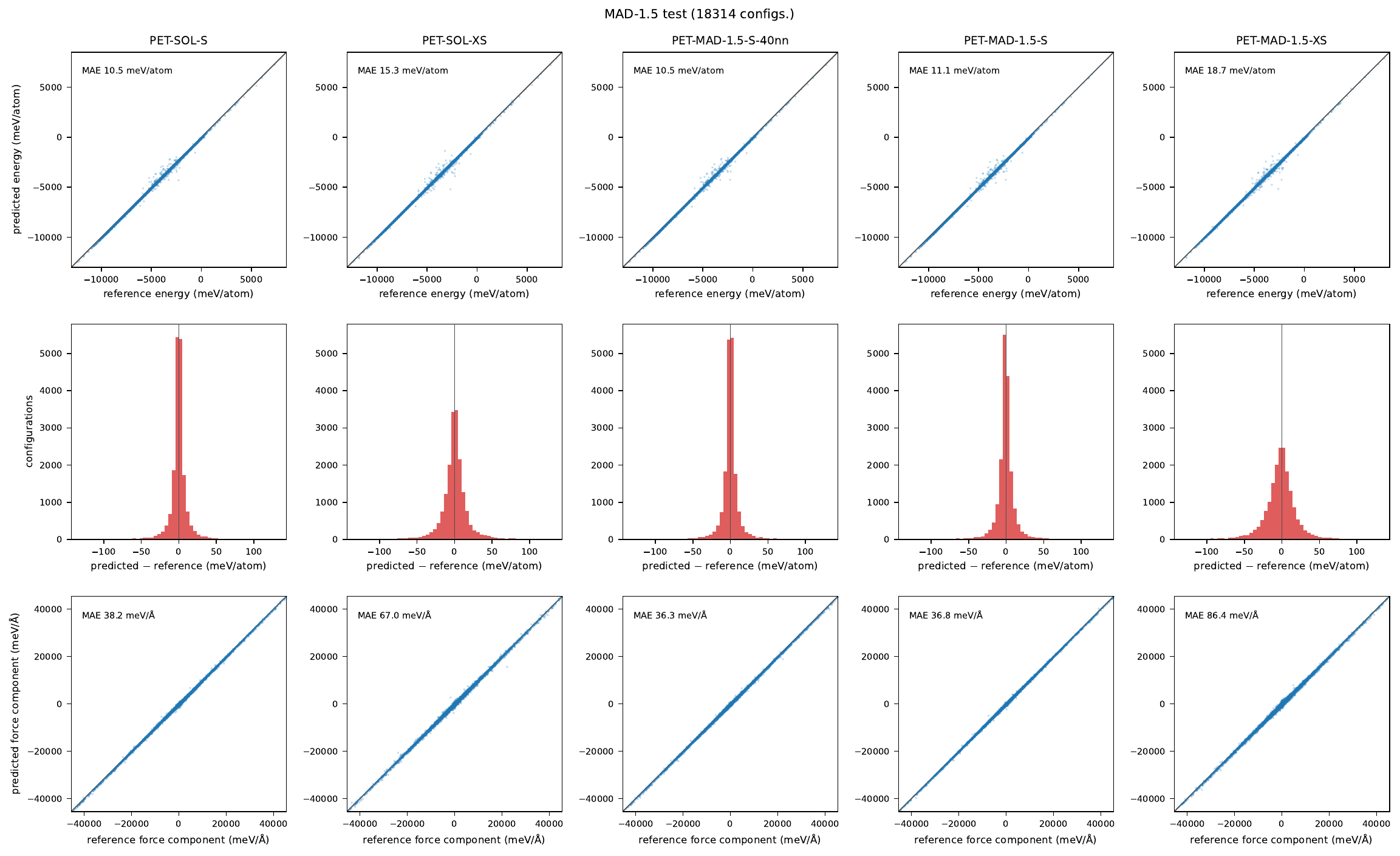}
  \caption{As Fig.~\ref{fig:si-parity-sol}, for the MAD-1.5 test set
  (18\,314 configurations).}
  \label{fig:si-parity-mad}
\end{figure*}

This section collects the correlation between predicted and reference quantities
underlying the error metrics quoted in the main text. Five models are shown, in the same
order throughout: the two released models, PET-SOL-S and PET-SOL-XS; PET-MAD-1.5-S-40nn,
the control obtained by applying the identical recipe to MAD-1.5 alone; and the two
unmodified foundation models, PET-MAD-1.5-S and PET-MAD-1.5-XS. Each is evaluated on the
two held-out test sets, {3\,892} MAD-SOL configurations (Fig.~\ref{fig:si-parity-sol}) and
18\,314 MAD-1.5 configurations (Fig.~\ref{fig:si-parity-mad}), neither of which {is} seen
during training or model selection.

Energies are atomization energies reported per atom throughout; forces are given per
Cartesian component, pooled over every atom of every configuration in the set. Each figure
has three rows. The first is the energy parity plot proper. On its own it is close to
uninformative here, because the per-atom energies span several eV across the compositions
present while the errors are of order meV: every model lies on the diagonal. The second row
therefore shows the distribution of the residual, predicted minus reference, as a
histogram; every model shares the same bin edges and the same axis ranges, so the
distributions can be compared bin by bin, and this is the panel that actually
discriminates the models. Its range spans the 99th percentile of the residual taken over
all five models, so about one configuration in a hundred falls outside the frame. The third row is the force parity plot; its axes are clipped to
the 99.9th percentile of the force magnitude over all five models, since a handful of
components reach tens of eV\,\AA$^{-1}$ and would otherwise compress the whole
distribution onto the diagonal. Quoted MAEs are computed over all points, including any
omitted from the scatter for legibility: the force panels are drawn from a random
subsample of at most $1.5\times10^{5}$ components, while the energy panels show every
configuration.

On MAD-SOL (Fig.~\ref{fig:si-parity-sol}) the residuals show that a large part of the
foundation models' error is a systematic offset rather than scatter: they {overbind} by
$-8.0$\,meV\,atom$^{-1}$ on average in the S size and by $-15.0$\,meV\,atom$^{-1}$ in the
XS size, whereas the released models are essentially unbiased ($-0.08$ and
$-0.25$\,meV\,atom$^{-1}$). The offset is not the whole story: removing it leaves the
foundation models at 6.0 and 8.2\,meV\,atom$^{-1}$ MAE, still {two to four} times the 1.4 and
3.5\,meV\,atom$^{-1}$ of the released models, so fine-tuning on MAD-SOL corrects both a
shift of the energy scale and a genuine loss of accuracy. PET-MAD-1.5-S-40nn sits between
the two, with a residual offset of $-5.1$\,meV\,atom$^{-1}$, which shows that neither the
change in {neighbor} count nor the extra {optimization} accounts for the improvement on its
own.

The configurations separate into two groups along the abscissa. The sparse group above
$-5000$\,meV\,atom$^{-1}$ is made up almost entirely of the two chlorinated solvents,
chloroform and tetrachloromethane (363 of its 369 configurations); their smaller cohesive
energy per atom reflects the heavy halogen content. The dense group below that value
contains the remaining fifteen solvents. Both groups behave the same way from model to
model, so the offset discussed above is a property of the model rather than of a particular
solvent class.

On MAD-1.5 (Fig.~\ref{fig:si-parity-mad}) every model is essentially unbiased (mean signed
errors of at most $2$\,meV\,atom$^{-1}$) and the residuals are symmetric with heavy tails, a
few hundred configurations lying several hundred meV\,atom$^{-1}$ from the diagonal. Those
tails are what makes the RMSE quoted in the main text exceed the MAE by a factor of {three to four} on
this set while the two are comparable on MAD-SOL. Comparing the first column with the third
and fourth confirms the point made in the main text: adding MAD-SOL to the training pool
leaves performance on the parent chemical space unchanged. Note that the force axes span a
far wider range here than on MAD-SOL, since MAD-1.5 contains strongly compressed and
rattled configurations with force components an order of magnitude larger than anything in
a liquid.

\section{Inference speed}
\label{sec:si-inference-speed}
Models are released in four variants: S, S+D3, XS, and XS+D3, with
inference speeds reported in Table~\ref{tab:inference_speed} for water systems ranging from 300 to 30\,000 atoms. To benchmark model performance, simulations {are} run in \textsc{LAMMPS} \cite{thompson_lammps_2022} in the NVT ensemble at {the} experimental density of water. 
For 3\,000 atoms the XS model reaches 0.801~ns/day, roughly 2.6$\times$ faster than S (0.307~ns/day), with the performance gap widening at larger system sizes.
Only XS scales to 30\,000-atom systems at practical speeds
(0.087~ns/day), making it the model of choice for large-scale or
exploratory simulations. The D3 correction adds an overhead of $\sim$32\% for both S and XS at 3\,000 atoms (29\% for XS and 41\% for S at 300 atoms). For production simulations at moderate system sizes, PET-SOL-S + D3 provides
the best accuracy, while PET-SOL-XS + D3 is recommended for
large-scale sampling where throughput is the priority.

\begin{table}[ht]
  \caption{Inference speeds (ns/day) of the released models for water systems of varying size: NVT MD with \textsc{LAMMPS} and the \texttt{metatomic} pair style (\textsc{Kokkos}) on a single NVIDIA H100 GPU, timed over 1\,000 steps after 1\,000 warm-up steps. D3 cutoffs: 20\,\AA{} (S) and 15\,\AA{} (XS). --: exceeds the GPU memory.}
  \label{tab:inference_speed}
  \centering
  \begin{tabular*}{\linewidth}{@{\extracolsep{\fill}}l c c c@{}}
    \toprule
    \multirow{2}{*}{Model} & \multicolumn{3}{c}{System size (atoms)} \\
    \cmidrule(lr){2-4}
             & 300 & 3000 & 30\,000 \\
    \midrule
    XS       & 3.329 & 0.801 & 0.087 \\
    XS + D3  & 2.572 & 0.607 & 0.066 \\
    S        & 1.599 & 0.307 & -- \\
    S + D3   & 1.135 & 0.232 & -- \\
    \bottomrule
  \end{tabular*}
\end{table}

\section{Validation of the DFT-D3 wrapper}
\label{sec:si-d3}

{Figures~\ref{fig:d3-parity} and~\ref{fig:d3-convergence} validate the DFT-D3 wrapper of Appendix~\ref{main-sec:d3-wrapper} against \texttt{simple-dftd3} and show the convergence of the correction with the cutoff radius.}

\begin{figure*}[htbp]
    \centering
    \includegraphics[width=\linewidth]{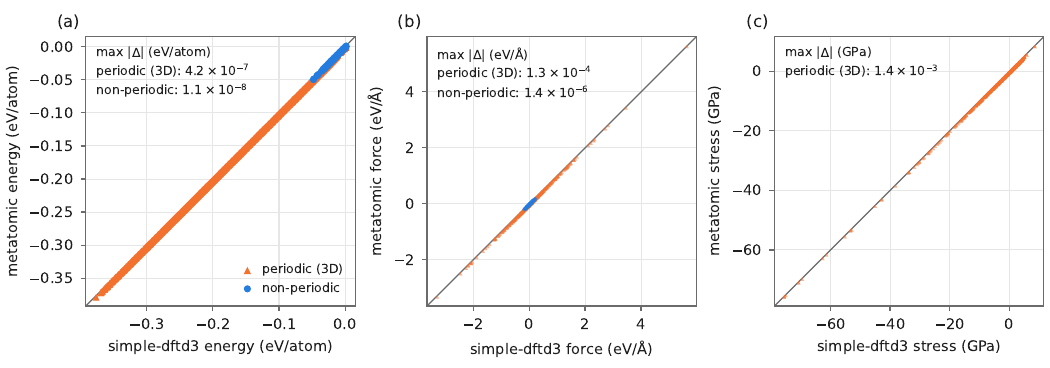}
    \caption{Parity plot of the DFT-D3 correction energy, force and stress calculated by the \texttt{metatomic} package and the \texttt{simple-dftd3} package, benchmarked on the periodic and non-periodic configurations of MAD dataset~\cite{mazi+25sd}. The configurations of mixed PBC are not included in the benchmark due to a bug in the \texttt{simple-dftd3} package.
    }
    \label{fig:d3-parity}
\end{figure*}

\begin{figure}[htbp]
    \centering
    \includegraphics[width=0.6\linewidth]{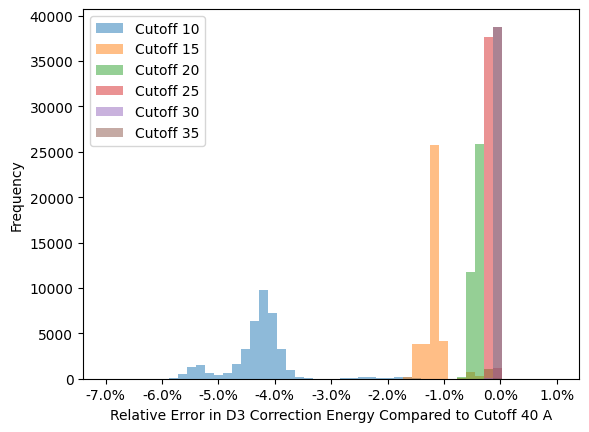}
    \caption{{Convergence} of {the DFT-D3 correction with respect to} the cutoff radius {(in \AA).} }
    \label{fig:d3-convergence}
\end{figure}

\clearpage
\section{Mean residence time vs. RDF structure across the ion scan}
\label{sec:si-mrt-scan}

\begin{figure*}[htbp]
  \centering
  \includegraphics[width=0.9\textwidth]{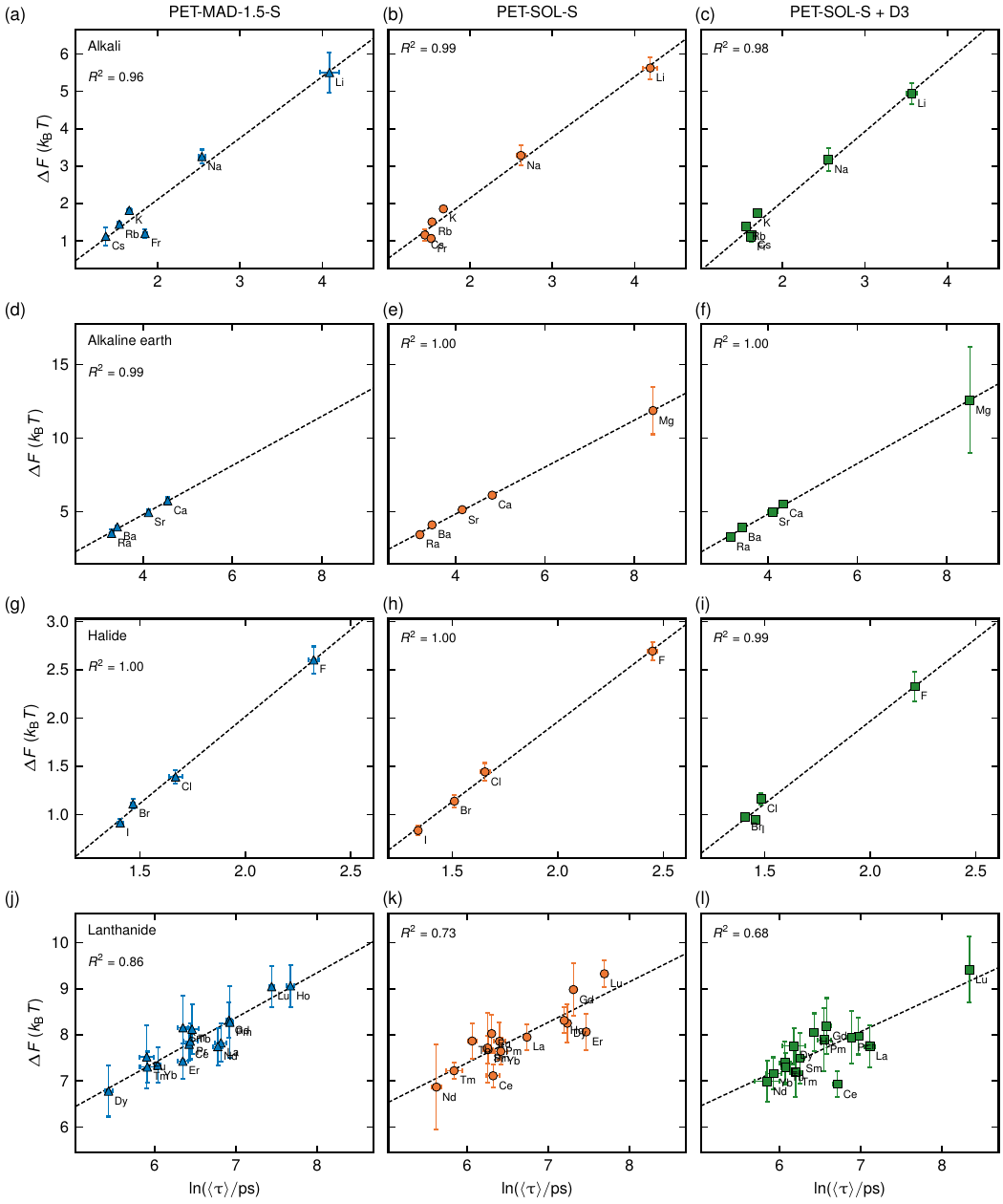}
  \caption{First-shell free-energy barrier $\Delta F$ against $\ln(\langle\tau\rangle/\mathrm{ps})$ for
  the alkali metals (a--c), alkaline-earth metals (d--f), halides (g--i) and lanthanides (j--l), computed
  with PET-MAD-1.5-S (left column), PET-SOL-S (middle) and PET-SOL-S + D3 (right). Axes are shared within
  each row. Dashed lines are linear least-squares fits with the given $R^2$. Vertical error bars are the
  LLPR committee uncertainty of $\Delta F$; horizontal error bars are the standard error of $\ln\langle\tau\rangle$ over five 1\,ns blocks,
  which is smaller than the symbols for most ions. Be$^{2+}$ is omitted for all models, as no water is
  found at its first RDF minimum within 5\,ns and $\Delta F$ is not finite; the same holds for Mg$^{2+}$
  with PET-MAD-1.5-S. The residence time of Mg$^{2+}$ approaches the length of a single block, so its
  error bar is indicative only.}
  \label{fig:si-mrt-dF}
\end{figure*}

Figure~\ref{fig:si-mrt-dF} gives the per-category counterpart of Fig.~\ref{main-fig:ion-scan}(c): the
first-shell free-energy barrier $\Delta F$ (Sec.~\ref{main-sec:rdf-methods}) against the logarithm of the
ion--water mean residence time $\langle\tau\rangle$ (Sec.~\ref{main-sec:mrt-methods}), one row per ion category
(alkali, alkaline-earth, halide, lanthanide) and one column per {model:}
PET-MAD-1.5-S, PET-SOL-S, and PET-SOL-S with the D3 dispersion correction
(Sec.~\ref{main-sec:d3-wrapper}). Ions are individually labeled here, since each panel covers only the handful
of ions in one category rather than the full scan.

\clearpage
\section{First-shell properties across ion series}
\begin{longtable}{@{}l r r r@{}}
\caption{First-shell ion--O properties across the three MLIP variants: position $r_\mathrm{min}$ and height $g_\mathrm{max}$ of the first RDF peak (the minimum of the PMF, $\arg\min W$), position $r_\mathrm{max}$ and height $g_\mathrm{min}$ of the following first minimum (the barrier top), $\Delta F = k_\mathrm{B}T\ln(g_\mathrm{max}/g_\mathrm{min})$, the coordination number integrated to $r_\mathrm{max}$, the shell boundary $r_\mathrm{c}$ used for the residence time (inflection point of the running coordination number $n(r)$, i.e.\ the first minimum of $r^2 g(r)$), and the mean residence time $\langle\tau\rangle$ with its standard error over five 1\,ns blocks. $\langle\tau\rangle > 2.5$\,ns marks residence times beyond half of the 5\,ns trajectory, which are lower bounds. $\Delta F$ is not finite (--) where $g_\mathrm{min}=0$.} \label{tab:shell_summary} \\
\toprule
Quantity & PET-MAD-1.5-S & PET-SOL-S & PET-SOL-S + D3 \\
\midrule
\endfirsthead
\multicolumn{4}{l}{\textit{(continued)}} \\
\toprule
Quantity & PET-MAD-1.5-S & PET-SOL-S & PET-SOL-S + D3 \\
\midrule
\endhead
\midrule
\multicolumn{4}{r}{\textit{continued on next page}} \\
\endfoot
\bottomrule
\endlastfoot
\midrule
\multicolumn{4}{l}{\textbf{Alkali}} \\
\addlinespace
\multicolumn{4}{l}{Li} \\
$r_\mathrm{min}=\arg\min W$ (\AA) & $1.95 \pm 0.01$ & $1.94 \pm 0.01$ & $1.94 \pm 0.01$ \\
$g_\mathrm{max}=g(r_\mathrm{min})$ & 9.15 & 9.16 & 8.21 \\
$r_\mathrm{max}=\arg\max W$ (\AA) & $2.69 \pm 0.06$ & $2.74 \pm 0.05$ & $2.74 \pm 0.06$ \\
$g_\mathrm{min}=g(r_\mathrm{max})$ & 0.0373 & 0.0331 & 0.0586 \\
$\Delta F$ ($k_\mathrm{B}T$) & $5.50 \pm 0.54$ & $5.62 \pm 0.29$ & $4.94 \pm 0.29$ \\
CN (to $r_\mathrm{max}$) & 4.1 & 4.1 & 4.1 \\
$r_\mathrm{c}$, inflection of $n(r)$ (\AA) & 2.69 & 2.69 & 2.69 \\
$\langle\tau\rangle$ (ps) & $59.5 \pm 6.7$ & $65.8 \pm 5.7$ & $35.4 \pm 2.1$ \\
\cmidrule(lr){1-4}
\multicolumn{4}{l}{Na} \\
$r_\mathrm{min}=\arg\min W$ (\AA) & $2.35 \pm 0.02$ & $2.35 \pm 0.01$ & $2.36 \pm 0.01$ \\
$g_\mathrm{max}=g(r_\mathrm{min})$ & 5.60 & 5.67 & 5.30 \\
$r_\mathrm{max}=\arg\max W$ (\AA) & $3.18 \pm 0.06$ & $3.19 \pm 0.05$ & $3.17 \pm 0.05$ \\
$g_\mathrm{min}=g(r_\mathrm{max})$ & 0.216 & 0.212 & 0.222 \\
$\Delta F$ ($k_\mathrm{B}T$) & $3.26 \pm 0.18$ & $3.29 \pm 0.27$ & $3.17 \pm 0.31$ \\
CN (to $r_\mathrm{max}$) & 5.5 & 5.5 & 5.7 \\
$r_\mathrm{c}$, inflection of $n(r)$ (\AA) & 3.18 & 3.19 & 3.08 \\
$\langle\tau\rangle$ (ps) & $12.7 \pm 0.5$ & $13.7 \pm 0.7$ & $12.9 \pm 0.2$ \\
\cmidrule(lr){1-4}
\multicolumn{4}{l}{K} \\
$r_\mathrm{min}=\arg\min W$ (\AA) & $2.78 \pm 0.01$ & $2.77 \pm 0.02$ & $2.76 \pm 0.02$ \\
$g_\mathrm{max}=g(r_\mathrm{min})$ & 3.49 & 3.58 & 3.41 \\
$r_\mathrm{max}=\arg\max W$ (\AA) & $3.63 \pm 0.06$ & $3.64 \pm 0.08$ & $3.55 \pm 0.06$ \\
$g_\mathrm{min}=g(r_\mathrm{max})$ & 0.567 & 0.56 & 0.594 \\
$\Delta F$ ($k_\mathrm{B}T$) & $1.82 \pm 0.06$ & $1.86 \pm 0.06$ & $1.75 \pm 0.08$ \\
CN (to $r_\mathrm{max}$) & 7.0 & 6.9 & 7.2 \\
$r_\mathrm{c}$, inflection of $n(r)$ (\AA) & 3.53 & 3.49 & 3.55 \\
$\langle\tau\rangle$ (ps) & $5.25 \pm 0.14$ & $5.35 \pm 0.05$ & $5.45 \pm 0.04$ \\
\cmidrule(lr){1-4}
\multicolumn{4}{l}{Rb} \\
$r_\mathrm{min}=\arg\min W$ (\AA) & $2.96 \pm 0.02$ & $2.95 \pm 0.01$ & $2.95 \pm 0.01$ \\
$g_\mathrm{max}=g(r_\mathrm{min})$ & 2.98 & 3.09 & 2.94 \\
$r_\mathrm{max}=\arg\max W$ (\AA) & $3.93 \pm 0.07$ & $3.84 \pm 0.05$ & $3.94 \pm 0.08$ \\
$g_\mathrm{min}=g(r_\mathrm{max})$ & 0.702 & 0.685 & 0.738 \\
$\Delta F$ ($k_\mathrm{B}T$) & $1.45 \pm 0.06$ & $1.51 \pm 0.06$ & $1.38 \pm 0.04$ \\
CN (to $r_\mathrm{max}$) & 8.2 & 7.8 & 9.2 \\
$r_\mathrm{c}$, inflection of $n(r)$ (\AA) & 3.73 & 3.69 & 3.75 \\
$\langle\tau\rangle$ (ps) & $4.65 \pm 0.09$ & $4.66 \pm 0.09$ & $4.75 \pm 0.10$ \\
\cmidrule(lr){1-4}
\multicolumn{4}{l}{Cs} \\
$r_\mathrm{min}=\arg\min W$ (\AA) & $3.19 \pm 0.08$ & $3.18 \pm 0.03$ & $3.19 \pm 0.03$ \\
$g_\mathrm{max}=g(r_\mathrm{min})$ & 2.52 & 2.58 & 2.51 \\
$r_\mathrm{max}=\arg\max W$ (\AA) & $4.17 \pm 0.11$ & $4.29 \pm 0.09$ & $4.37 \pm 0.08$ \\
$g_\mathrm{min}=g(r_\mathrm{max})$ & 0.82 & 0.81 & 0.793 \\
$\Delta F$ ($k_\mathrm{B}T$) & $1.12 \pm 0.25$ & $1.16 \pm 0.15$ & $1.15 \pm 0.10$ \\
CN (to $r_\mathrm{max}$) & 9.6 & 10.4 & 12.2 \\
$r_\mathrm{c}$, inflection of $n(r)$ (\AA) & 3.92 & 3.99 & 4.13 \\
$\langle\tau\rangle$ (ps) & $3.95 \pm 0.06$ & $4.28 \pm 0.06$ & $5.10 \pm 0.08$ \\
\cmidrule(lr){1-4}
\multicolumn{4}{l}{Fr} \\
$r_\mathrm{min}=\arg\min W$ (\AA) & $3.49 \pm 0.07$ & $3.29 \pm 0.04$ & $3.30 \pm 0.04$ \\
$g_\mathrm{max}=g(r_\mathrm{min})$ & 2.35 & 2.35 & 2.37 \\
$r_\mathrm{max}=\arg\max W$ (\AA) & $4.63 \pm 0.08$ & $4.45 \pm 0.08$ & $4.38 \pm 0.07$ \\
$g_\mathrm{min}=g(r_\mathrm{max})$ & 0.711 & 0.812 & 0.783 \\
$\Delta F$ ($k_\mathrm{B}T$) & $1.20 \pm 0.11$ & $1.06 \pm 0.10$ & $1.11 \pm 0.12$ \\
CN (to $r_\mathrm{max}$) & 14.1 & 11.4 & 12.3 \\
$r_\mathrm{c}$, inflection of $n(r)$ (\AA) & 4.53 & 4.20 & 4.19 \\
$\langle\tau\rangle$ (ps) & $6.35 \pm 0.14$ & $4.61 \pm 0.08$ & $5.04 \pm 0.07$ \\
\midrule
\multicolumn{4}{l}{\textbf{Alkaline earth}} \\
\addlinespace
\multicolumn{4}{l}{Be} \\
$r_\mathrm{min}=\arg\min W$ (\AA) & $1.62 \pm 0.01$ & $1.62 \pm 0.02$ & $1.62 \pm 0.02$ \\
$g_\mathrm{max}=g(r_\mathrm{min})$ & 25.09 & 24.89 & 21.67 \\
$r_\mathrm{max}=\arg\max W$ (\AA) & $2.00$ & $2.34$ & $2.31$ \\
$g_\mathrm{min}=g(r_\mathrm{max})$ & 0 & 0 & 0 \\
$\Delta F$ ($k_\mathrm{B}T$) & -- & -- & -- \\
CN (to $r_\mathrm{max}$) & 4.0 & 4.0 & 4.0 \\
$r_\mathrm{c}$, inflection of $n(r)$ (\AA) & 2.00 & 2.35 & 2.31 \\
$\langle\tau\rangle$ (ps) & $>2.5$\,ns & $>2.5$\,ns & $>2.5$\,ns \\
\cmidrule(lr){1-4}
\multicolumn{4}{l}{Mg} \\
$r_\mathrm{min}=\arg\min W$ (\AA) & $2.07 \pm 0.01$ & $2.07 \pm 0.02$ & $2.07 \pm 0.02$ \\
$g_\mathrm{max}=g(r_\mathrm{min})$ & 14.95 & 14.95 & 14.13 \\
$r_\mathrm{max}=\arg\max W$ (\AA) & $2.93$ & $3.04 \pm 0.07$ & $3.02 \pm 0.06$ \\
$g_\mathrm{min}=g(r_\mathrm{max})$ & 0 & 1.1e-04 & 4.9e-05 \\
$\Delta F$ ($k_\mathrm{B}T$) & -- & $11.86 \pm 1.62$ & $12.57 \pm 3.61$ \\
CN (to $r_\mathrm{max}$) & 6.0 & 6.0 & 6.0 \\
$r_\mathrm{c}$, inflection of $n(r)$ (\AA) & 2.93 & 3.04 & 3.02 \\
$\langle\tau\rangle$ (ps) & $>2.5$\,ns & $>2.5$\,ns & $>2.5$\,ns \\
\cmidrule(lr){1-4}
\multicolumn{4}{l}{Ca} \\
$r_\mathrm{min}=\arg\min W$ (\AA) & $2.40 \pm 0.01$ & $2.39 \pm 0.01$ & $2.40 \pm 0.01$ \\
$g_\mathrm{max}=g(r_\mathrm{min})$ & 10.02 & 10.17 & 9.05 \\
$r_\mathrm{max}=\arg\max W$ (\AA) & $3.28 \pm 0.05$ & $3.28 \pm 0.05$ & $3.21 \pm 0.05$ \\
$g_\mathrm{min}=g(r_\mathrm{max})$ & 0.0323 & 0.0225 & 0.0363 \\
$\Delta F$ ($k_\mathrm{B}T$) & $5.74 \pm 0.24$ & $6.11 \pm 0.12$ & $5.52 \pm 0.18$ \\
CN (to $r_\mathrm{max}$) & 7.1 & 7.0 & 7.2 \\
$r_\mathrm{c}$, inflection of $n(r)$ (\AA) & 3.28 & 3.23 & 3.21 \\
$\langle\tau\rangle$ (ps) & $94.6 \pm 3.2$ & $124 \pm 9$ & $76.9 \pm 4.7$ \\
\cmidrule(lr){1-4}
\multicolumn{4}{l}{Sr} \\
$r_\mathrm{min}=\arg\min W$ (\AA) & $2.59 \pm 0.02$ & $2.58 \pm 0.01$ & $2.59 \pm 0.01$ \\
$g_\mathrm{max}=g(r_\mathrm{min})$ & 8.31 & 8.46 & 7.74 \\
$r_\mathrm{max}=\arg\max W$ (\AA) & $3.43 \pm 0.05$ & $3.44 \pm 0.05$ & $3.45 \pm 0.04$ \\
$g_\mathrm{min}=g(r_\mathrm{max})$ & 0.0595 & 0.0503 & 0.0528 \\
$\Delta F$ ($k_\mathrm{B}T$) & $4.94 \pm 0.19$ & $5.12 \pm 0.10$ & $4.99 \pm 0.15$ \\
CN (to $r_\mathrm{max}$) & 7.9 & 7.8 & 8.1 \\
$r_\mathrm{c}$, inflection of $n(r)$ (\AA) & 3.43 & 3.44 & 3.45 \\
$\langle\tau\rangle$ (ps) & $61.7 \pm 2.2$ & $63.3 \pm 4.0$ & $61.0 \pm 6.1$ \\
\cmidrule(lr){1-4}
\multicolumn{4}{l}{Ba} \\
$r_\mathrm{min}=\arg\min W$ (\AA) & $2.80 \pm 0.01$ & $2.79 \pm 0.01$ & $2.80 \pm 0.01$ \\
$g_\mathrm{max}=g(r_\mathrm{min})$ & 6.64 & 6.79 & 6.21 \\
$r_\mathrm{max}=\arg\max W$ (\AA) & $3.62 \pm 0.06$ & $3.63 \pm 0.04$ & $3.59 \pm 0.05$ \\
$g_\mathrm{min}=g(r_\mathrm{max})$ & 0.127 & 0.113 & 0.126 \\
$\Delta F$ ($k_\mathrm{B}T$) & $3.96 \pm 0.08$ & $4.09 \pm 0.09$ & $3.90 \pm 0.11$ \\
CN (to $r_\mathrm{max}$) & 8.7 & 8.6 & 8.9 \\
$r_\mathrm{c}$, inflection of $n(r)$ (\AA) & 3.62 & 3.63 & 3.60 \\
$\langle\tau\rangle$ (ps) & $30.7 \pm 0.5$ & $32.3 \pm 0.9$ & $30.6 \pm 0.7$ \\
\cmidrule(lr){1-4}
\multicolumn{4}{l}{Ra} \\
$r_\mathrm{min}=\arg\min W$ (\AA) & $2.89 \pm 0.02$ & $2.91 \pm 0.02$ & $2.92 \pm 0.02$ \\
$g_\mathrm{max}=g(r_\mathrm{min})$ & 6.04 & 5.93 & 5.49 \\
$r_\mathrm{max}=\arg\max W$ (\AA) & $3.78 \pm 0.07$ & $3.83 \pm 0.05$ & $3.79 \pm 0.06$ \\
$g_\mathrm{min}=g(r_\mathrm{max})$ & 0.178 & 0.192 & 0.209 \\
$\Delta F$ ($k_\mathrm{B}T$) & $3.53 \pm 0.26$ & $3.43 \pm 0.21$ & $3.27 \pm 0.22$ \\
CN (to $r_\mathrm{max}$) & 9.4 & 9.4 & 9.8 \\
$r_\mathrm{c}$, inflection of $n(r)$ (\AA) & 3.73 & 3.78 & 3.74 \\
$\langle\tau\rangle$ (ps) & $27.0 \pm 1.0$ & $24.6 \pm 0.5$ & $23.6 \pm 0.5$ \\
\midrule
\multicolumn{4}{l}{\textbf{Halide}} \\
\addlinespace
\multicolumn{4}{l}{F} \\
$r_\mathrm{min}=\arg\min W$ (\AA) & $2.62 \pm 0.01$ & $2.61 \pm 0.01$ & $2.61 \pm 0.01$ \\
$g_\mathrm{max}=g(r_\mathrm{min})$ & 4.41 & 4.50 & 4.18 \\
$r_\mathrm{max}=\arg\max W$ (\AA) & $3.32 \pm 0.05$ & $3.29 \pm 0.05$ & $3.22 \pm 0.05$ \\
$g_\mathrm{min}=g(r_\mathrm{max})$ & 0.326 & 0.304 & 0.408 \\
$\Delta F$ ($k_\mathrm{B}T$) & $2.60 \pm 0.14$ & $2.69 \pm 0.10$ & $2.33 \pm 0.15$ \\
CN (to $r_\mathrm{max}$) & 5.1 & 5.1 & 5.3 \\
$r_\mathrm{c}$, inflection of $n(r)$ (\AA) & 3.22 & 3.29 & 3.22 \\
$\langle\tau\rangle$ (ps) & $10.2 \pm 0.2$ & $11.6 \pm 0.3$ & $9.13 \pm 0.13$ \\
\cmidrule(lr){1-4}
\multicolumn{4}{l}{Cl} \\
$r_\mathrm{min}=\arg\min W$ (\AA) & $3.15 \pm 0.02$ & $3.15 \pm 0.01$ & $3.14 \pm 0.02$ \\
$g_\mathrm{max}=g(r_\mathrm{min})$ & 2.83 & 2.90 & 2.75 \\
$r_\mathrm{max}=\arg\max W$ (\AA) & $3.87 \pm 0.05$ & $3.79 \pm 0.07$ & $3.89 \pm 0.08$ \\
$g_\mathrm{min}=g(r_\mathrm{max})$ & 0.704 & 0.684 & 0.859 \\
$\Delta F$ ($k_\mathrm{B}T$) & $1.39 \pm 0.07$ & $1.44 \pm 0.09$ & $1.16 \pm 0.06$ \\
CN (to $r_\mathrm{max}$) & 6.9 & 6.5 & 8.0 \\
$r_\mathrm{c}$, inflection of $n(r)$ (\AA) & 3.77 & 3.79 & 3.70 \\
$\langle\tau\rangle$ (ps) & $5.31 \pm 0.16$ & $5.23 \pm 0.12$ & $4.41 \pm 0.06$ \\
\cmidrule(lr){1-4}
\multicolumn{4}{l}{Br} \\
$r_\mathrm{min}=\arg\min W$ (\AA) & $3.33 \pm 0.02$ & $3.32 \pm 0.02$ & $3.31 \pm 0.02$ \\
$g_\mathrm{max}=g(r_\mathrm{min})$ & 2.54 & 2.53 & 2.49 \\
$r_\mathrm{max}=\arg\max W$ (\AA) & $4.07 \pm 0.07$ & $4.09 \pm 0.05$ & $4.56 \pm 0.10$ \\
$g_\mathrm{min}=g(r_\mathrm{max})$ & 0.833 & 0.81 & 0.936 \\
$\Delta F$ ($k_\mathrm{B}T$) & $1.11 \pm 0.05$ & $1.14 \pm 0.06$ & $0.98 \pm 0.04$ \\
CN (to $r_\mathrm{max}$) & 7.8 & 7.8 & 13.1 \\
$r_\mathrm{c}$, inflection of $n(r)$ (\AA) & 3.92 & 3.99 & 3.89 \\
$\langle\tau\rangle$ (ps) & $4.34 \pm 0.04$ & $4.53 \pm 0.05$ & $4.09 \pm 0.05$ \\
\cmidrule(lr){1-4}
\multicolumn{4}{l}{I} \\
$r_\mathrm{min}=\arg\min W$ (\AA) & $3.57 \pm 0.02$ & $3.58 \pm 0.03$ & $3.59 \pm 0.03$ \\
$g_\mathrm{max}=g(r_\mathrm{min})$ & 2.33 & 2.18 & 2.23 \\
$r_\mathrm{max}=\arg\max W$ (\AA) & $4.33 \pm 0.07$ & $4.34 \pm 0.06$ & $5.23 \pm 0.09$ \\
$g_\mathrm{min}=g(r_\mathrm{max})$ & 0.933 & 0.943 & 0.863 \\
$\Delta F$ ($k_\mathrm{B}T$) & $0.92 \pm 0.04$ & $0.84 \pm 0.05$ & $0.95 \pm 0.03$ \\
CN (to $r_\mathrm{max}$) & 9.3 & 9.0 & 19.9 \\
$r_\mathrm{c}$, inflection of $n(r)$ (\AA) & 4.18 & 4.14 & 4.28 \\
$\langle\tau\rangle$ (ps) & $4.08 \pm 0.06$ & $3.81 \pm 0.02$ & $4.29 \pm 0.05$ \\
\midrule
\multicolumn{4}{l}{\textbf{Lanthanide}} \\
\addlinespace
\multicolumn{4}{l}{La} \\
$r_\mathrm{min}=\arg\min W$ (\AA) & $2.56 \pm {<}0.01$ & $2.56 \pm {<}0.01$ & $2.56 \pm {<}0.01$ \\
$g_\mathrm{max}=g(r_\mathrm{min})$ & 11.75 & 12.01 & 10.96 \\
$r_\mathrm{max}=\arg\max W$ (\AA) & $3.48 \pm 0.08$ & $3.53 \pm 0.06$ & $3.45 \pm 0.06$ \\
$g_\mathrm{min}=g(r_\mathrm{max})$ & 0.00468 & 0.00424 & 0.00473 \\
$\Delta F$ ($k_\mathrm{B}T$) & $7.83 \pm 0.41$ & $7.95 \pm 0.28$ & $7.75 \pm 0.45$ \\
CN (to $r_\mathrm{max}$) & 9.0 & 8.9 & 9.0 \\
$r_\mathrm{c}$, inflection of $n(r)$ (\AA) & 3.43 & 3.43 & 3.45 \\
$\langle\tau\rangle$ (ps) & $913 \pm 65$ & $843 \pm 25$ & $1225 \pm 79$ \\
\cmidrule(lr){1-4}
\multicolumn{4}{l}{Ce} \\
$r_\mathrm{min}=\arg\min W$ (\AA) & $2.50 \pm 0.01$ & $2.56 \pm 0.01$ & $2.56 \pm 0.01$ \\
$g_\mathrm{max}=g(r_\mathrm{min})$ & 11.93 & 10.94 & 9.87 \\
$r_\mathrm{max}=\arg\max W$ (\AA) & $3.42 \pm 0.06$ & $3.48 \pm 0.05$ & $3.49 \pm 0.05$ \\
$g_\mathrm{min}=g(r_\mathrm{max})$ & 0.0049 & 0.00893 & 0.00965 \\
$\Delta F$ ($k_\mathrm{B}T$) & $7.80 \pm 0.36$ & $7.11 \pm 0.25$ & $6.93 \pm 0.28$ \\
CN (to $r_\mathrm{max}$) & 8.7 & 8.9 & 9.0 \\
$r_\mathrm{c}$, inflection of $n(r)$ (\AA) & 3.42 & 3.48 & 3.45 \\
$\langle\tau\rangle$ (ps) & $617 \pm 18$ & $555 \pm 46$ & $822 \pm 46$ \\
\cmidrule(lr){1-4}
\multicolumn{4}{l}{Pr} \\
$r_\mathrm{min}=\arg\min W$ (\AA) & $2.49 \pm 0.01$ & $2.50 \pm 0.01$ & $2.51 \pm 0.01$ \\
$g_\mathrm{max}=g(r_\mathrm{min})$ & 12.10 & 12.29 & 11.17 \\
$r_\mathrm{max}=\arg\max W$ (\AA) & $3.38 \pm 0.07$ & $3.48 \pm 0.05$ & $3.40 \pm 0.06$ \\
$g_\mathrm{min}=g(r_\mathrm{max})$ & 0.00466 & 0.00568 & 0.00397 \\
$\Delta F$ ($k_\mathrm{B}T$) & $7.86 \pm 0.39$ & $7.68 \pm 0.30$ & $7.94 \pm 0.57$ \\
CN (to $r_\mathrm{max}$) & 8.7 & 8.7 & 8.9 \\
$r_\mathrm{c}$, inflection of $n(r)$ (\AA) & 3.38 & 3.48 & 3.40 \\
$\langle\tau\rangle$ (ps) & $626 \pm 55$ & $522 \pm 31$ & $977 \pm 52$ \\
\cmidrule(lr){1-4}
\multicolumn{4}{l}{Nd} \\
$r_\mathrm{min}=\arg\min W$ (\AA) & $2.48 \pm 0.01$ & $2.48 \pm 0.02$ & $2.49 \pm 0.02$ \\
$g_\mathrm{max}=g(r_\mathrm{min})$ & 11.72 & 11.98 & 10.83 \\
$r_\mathrm{max}=\arg\max W$ (\AA) & $3.42 \pm 0.05$ & $3.33 \pm 0.08$ & $3.44 \pm 0.06$ \\
$g_\mathrm{min}=g(r_\mathrm{max})$ & 0.00507 & 0.0125 & 0.00999 \\
$\Delta F$ ($k_\mathrm{B}T$) & $7.75 \pm 0.40$ & $6.87 \pm 0.92$ & $6.99 \pm 0.45$ \\
CN (to $r_\mathrm{max}$) & 8.9 & 8.4 & 8.7 \\
$r_\mathrm{c}$, inflection of $n(r)$ (\AA) & 3.42 & 3.38 & 3.44 \\
$\langle\tau\rangle$ (ps) & $878 \pm 56$ & $277 \pm 16$ & $346 \pm 53$ \\
\cmidrule(lr){1-4}
\multicolumn{4}{l}{Pm} \\
$r_\mathrm{min}=\arg\min W$ (\AA) & $2.45 \pm 0.02$ & $2.47 \pm 0.03$ & $2.48 \pm 0.02$ \\
$g_\mathrm{max}=g(r_\mathrm{min})$ & 12.47 & 12.36 & 11.35 \\
$r_\mathrm{max}=\arg\max W$ (\AA) & $3.37 \pm 0.07$ & $3.42 \pm 0.09$ & $3.40 \pm 0.08$ \\
$g_\mathrm{min}=g(r_\mathrm{max})$ & 0.00318 & 0.00478 & 0.00424 \\
$\Delta F$ ($k_\mathrm{B}T$) & $8.27 \pm 0.78$ & $7.86 \pm 0.40$ & $7.89 \pm 0.68$ \\
CN (to $r_\mathrm{max}$) & 8.9 & 8.6 & 8.9 \\
$r_\mathrm{c}$, inflection of $n(r)$ (\AA) & 3.37 & 3.42 & 3.40 \\
$\langle\tau\rangle$ (ps) & $1019 \pm 41$ & $601 \pm 41$ & $697 \pm 57$ \\
\cmidrule(lr){1-4}
\multicolumn{4}{l}{Sm} \\
$r_\mathrm{min}=\arg\min W$ (\AA) & $2.43 \pm 0.02$ & $2.44 \pm 0.04$ & $2.45 \pm 0.04$ \\
$g_\mathrm{max}=g(r_\mathrm{min})$ & 13.14 & 12.90 & 11.51 \\
$r_\mathrm{max}=\arg\max W$ (\AA) & $3.38 \pm 0.09$ & $3.33 \pm 0.09$ & $3.40 \pm 0.08$ \\
$g_\mathrm{min}=g(r_\mathrm{max})$ & 0.00377 & 0.00576 & 0.00642 \\
$\Delta F$ ($k_\mathrm{B}T$) & $8.16 \pm 0.70$ & $7.71 \pm 0.76$ & $7.49 \pm 0.55$ \\
CN (to $r_\mathrm{max}$) & 8.6 & 8.3 & 8.6 \\
$r_\mathrm{c}$, inflection of $n(r)$ (\AA) & 3.38 & 3.33 & 3.35 \\
$\langle\tau\rangle$ (ps) & $572 \pm 36$ & $519 \pm 15$ & $518 \pm 27$ \\
\cmidrule(lr){1-4}
\multicolumn{4}{l}{Eu} \\
$r_\mathrm{min}=\arg\min W$ (\AA) & $2.41 \pm 0.01$ & $2.42 \pm 0.01$ & $2.43 \pm 0.02$ \\
$g_\mathrm{max}=g(r_\mathrm{min})$ & 13.04 & 13.47 & 12.03 \\
$r_\mathrm{max}=\arg\max W$ (\AA) & $3.28 \pm 0.09$ & $3.38 \pm 0.07$ & $3.26 \pm 0.06$ \\
$g_\mathrm{min}=g(r_\mathrm{max})$ & 0.00706 & 0.00441 & 0.00742 \\
$\Delta F$ ($k_\mathrm{B}T$) & $7.52 \pm 0.68$ & $8.02 \pm 0.41$ & $7.39 \pm 0.46$ \\
CN (to $r_\mathrm{max}$) & 8.2 & 8.2 & 8.6 \\
$r_\mathrm{c}$, inflection of $n(r)$ (\AA) & 3.28 & 3.38 & 3.25 \\
$\langle\tau\rangle$ (ps) & $366 \pm 31$ & $546 \pm 19$ & $432 \pm 29$ \\
\cmidrule(lr){1-4}
\multicolumn{4}{l}{Gd} \\
$r_\mathrm{min}=\arg\min W$ (\AA) & $2.41 \pm 0.02$ & $2.41 \pm 0.01$ & $2.41 \pm 0.02$ \\
$g_\mathrm{max}=g(r_\mathrm{min})$ & 12.69 & 13.70 & 12.58 \\
$r_\mathrm{max}=\arg\max W$ (\AA) & $3.32 \pm 0.07$ & $3.18 \pm 0.05$ & $3.21 \pm 0.07$ \\
$g_\mathrm{min}=g(r_\mathrm{max})$ & 0.0031 & 0.00172 & 0.00349 \\
$\Delta F$ ($k_\mathrm{B}T$) & $8.32 \pm 0.38$ & $8.98 \pm 0.57$ & $8.19 \pm 0.61$ \\
CN (to $r_\mathrm{max}$) & 8.2 & 8.0 & 8.1 \\
$r_\mathrm{c}$, inflection of $n(r)$ (\AA) & 3.23 & 3.18 & 3.21 \\
$\langle\tau\rangle$ (ps) & $1007 \pm 27$ & $1493 \pm 63$ & $719 \pm 38$ \\
\cmidrule(lr){1-4}
\multicolumn{4}{l}{Tb} \\
$r_\mathrm{min}=\arg\min W$ (\AA) & $2.39 \pm 0.02$ & $2.39 \pm 0.01$ & $2.40 \pm 0.02$ \\
$g_\mathrm{max}=g(r_\mathrm{min})$ & 12.89 & 13.88 & 12.10 \\
$r_\mathrm{max}=\arg\max W$ (\AA) & $3.27 \pm 0.07$ & $3.33 \pm 0.07$ & $3.25 \pm 0.08$ \\
$g_\mathrm{min}=g(r_\mathrm{max})$ & 0.00382 & 0.00533 & 0.00827 \\
$\Delta F$ ($k_\mathrm{B}T$) & $8.12 \pm 0.55$ & $7.87 \pm 0.39$ & $7.29 \pm 0.32$ \\
CN (to $r_\mathrm{max}$) & 8.2 & 8.2 & 8.6 \\
$r_\mathrm{c}$, inflection of $n(r)$ (\AA) & 3.27 & 3.33 & 3.25 \\
$\langle\tau\rangle$ (ps) & $640 \pm 52$ & $429 \pm 21$ & $434 \pm 22$ \\
\cmidrule(lr){1-4}
\multicolumn{4}{l}{Dy} \\
$r_\mathrm{min}=\arg\min W$ (\AA) & $2.40 \pm 0.01$ & $2.41 \pm 0.01$ & $2.41 \pm 0.01$ \\
$g_\mathrm{max}=g(r_\mathrm{min})$ & 12.49 & 14.15 & 12.78 \\
$r_\mathrm{max}=\arg\max W$ (\AA) & $3.33 \pm 0.06$ & $3.28 \pm 0.08$ & $3.21 \pm 0.07$ \\
$g_\mathrm{min}=g(r_\mathrm{max})$ & 0.0142 & 0.00369 & 0.00546 \\
$\Delta F$ ($k_\mathrm{B}T$) & $6.78 \pm 0.55$ & $8.25 \pm 0.41$ & $7.76 \pm 0.39$ \\
CN (to $r_\mathrm{max}$) & 7.8 & 8.0 & 8.2 \\
$r_\mathrm{c}$, inflection of $n(r)$ (\AA) & 3.23 & 3.23 & 3.21 \\
$\langle\tau\rangle$ (ps) & $229 \pm 11$ & $1386 \pm 25$ & $481 \pm 70$ \\
\cmidrule(lr){1-4}
\multicolumn{4}{l}{Ho} \\
$r_\mathrm{min}=\arg\min W$ (\AA) & $2.39 \pm 0.01$ & $2.38 \pm 0.01$ & $2.38 \pm 0.01$ \\
$g_\mathrm{max}=g(r_\mathrm{min})$ & 13.21 & 13.30 & 11.80 \\
$r_\mathrm{max}=\arg\max W$ (\AA) & $3.28 \pm 0.07$ & $3.38 \pm 0.07$ & $3.21 \pm 0.05$ \\
$g_\mathrm{min}=g(r_\mathrm{max})$ & 0.00153 & 0.00326 & 0.00376 \\
$\Delta F$ ($k_\mathrm{B}T$) & $9.06 \pm 0.46$ & $8.31 \pm 0.28$ & $8.05 \pm 0.41$ \\
CN (to $r_\mathrm{max}$) & 8.0 & 8.0 & 8.0 \\
$r_\mathrm{c}$, inflection of $n(r)$ (\AA) & 3.28 & 3.18 & 3.21 \\
$\langle\tau\rangle$ (ps) & $2146 \pm 96$ & $1332 \pm 11$ & $616 \pm 29$ \\
\cmidrule(lr){1-4}
\multicolumn{4}{l}{Er} \\
$r_\mathrm{min}=\arg\min W$ (\AA) & $2.37 \pm 0.01$ & $2.37 \pm 0.01$ & $2.37 \pm 0.01$ \\
$g_\mathrm{max}=g(r_\mathrm{min})$ & 12.12 & 13.15 & 12.25 \\
$r_\mathrm{max}=\arg\max W$ (\AA) & $3.28 \pm 0.08$ & $3.28 \pm 0.09$ & $3.26 \pm 0.06$ \\
$g_\mathrm{min}=g(r_\mathrm{max})$ & 0.0072 & 0.00414 & 0.00424 \\
$\Delta F$ ($k_\mathrm{B}T$) & $7.43 \pm 0.39$ & $8.06 \pm 0.40$ & $7.97 \pm 0.39$ \\
CN (to $r_\mathrm{max}$) & 8.0 & 8.0 & 8.0 \\
$r_\mathrm{c}$, inflection of $n(r)$ (\AA) & 3.28 & 3.18 & 3.26 \\
$\langle\tau\rangle$ (ps) & $571 \pm 35$ & $1747 \pm 47$ & $1065 \pm 29$ \\
\cmidrule(lr){1-4}
\multicolumn{4}{l}{Tm} \\
$r_\mathrm{min}=\arg\min W$ (\AA) & $2.36 \pm 0.01$ & $2.36 \pm 0.01$ & $2.37 \pm 0.01$ \\
$g_\mathrm{max}=g(r_\mathrm{min})$ & 12.21 & 12.48 & 11.28 \\
$r_\mathrm{max}=\arg\max W$ (\AA) & $3.28 \pm 0.08$ & $3.34 \pm 0.07$ & $3.21 \pm 0.05$ \\
$g_\mathrm{min}=g(r_\mathrm{max})$ & 0.00823 & 0.00913 & 0.00851 \\
$\Delta F$ ($k_\mathrm{B}T$) & $7.30 \pm 0.33$ & $7.22 \pm 0.17$ & $7.19 \pm 0.53$ \\
CN (to $r_\mathrm{max}$) & 7.8 & 7.6 & 7.8 \\
$r_\mathrm{c}$, inflection of $n(r)$ (\AA) & 3.28 & 3.19 & 3.21 \\
$\langle\tau\rangle$ (ps) & $369 \pm 34$ & $344 \pm 35$ & $492 \pm 33$ \\
\cmidrule(lr){1-4}
\multicolumn{4}{l}{Yb} \\
$r_\mathrm{min}=\arg\min W$ (\AA) & $2.44 \pm 0.01$ & $2.45 \pm 0.01$ & $2.45 \pm 0.01$ \\
$g_\mathrm{max}=g(r_\mathrm{min})$ & 12.61 & 12.72 & 11.57 \\
$r_\mathrm{max}=\arg\max W$ (\AA) & $3.33 \pm 0.06$ & $3.33 \pm 0.05$ & $3.26 \pm 0.07$ \\
$g_\mathrm{min}=g(r_\mathrm{max})$ & 0.00817 & 0.00611 & 0.00899 \\
$\Delta F$ ($k_\mathrm{B}T$) & $7.34 \pm 0.38$ & $7.64 \pm 0.29$ & $7.16 \pm 0.35$ \\
CN (to $r_\mathrm{max}$) & 8.0 & 8.0 & 8.1 \\
$r_\mathrm{c}$, inflection of $n(r)$ (\AA) & 3.23 & 3.23 & 3.21 \\
$\langle\tau\rangle$ (ps) & $419 \pm 15$ & $612 \pm 48$ & $374 \pm 35$ \\
\cmidrule(lr){1-4}
\multicolumn{4}{l}{Lu} \\
$r_\mathrm{min}=\arg\min W$ (\AA) & $2.30 \pm 0.01$ & $2.31 \pm {<}0.01$ & $2.31 \pm {<}0.01$ \\
$g_\mathrm{max}=g(r_\mathrm{min})$ & 15.43 & 15.69 & 14.48 \\
$r_\mathrm{max}=\arg\max W$ (\AA) & $3.18 \pm 0.09$ & $3.38 \pm 0.06$ & $3.21 \pm 0.10$ \\
$g_\mathrm{min}=g(r_\mathrm{max})$ & 0.00182 & 0.0014 & 0.00118 \\
$\Delta F$ ($k_\mathrm{B}T$) & $9.05 \pm 0.45$ & $9.32 \pm 0.28$ & $9.42 \pm 0.72$ \\
CN (to $r_\mathrm{max}$) & 7.9 & 7.9 & 8.0 \\
$r_\mathrm{c}$, inflection of $n(r)$ (\AA) & 3.18 & 3.38 & 3.21 \\
$\langle\tau\rangle$ (ps) & $1702 \pm 48$ & $2186 \pm 26$ & $>2.5$\,ns \\
\end{longtable}

\clearpage
\section{Composition of the finite-concentration electrolyte boxes}
\begin{table}[htbp]
  \caption{Ion and water counts of the $\approx1$\,M finite-concentration boxes
  (Sec.~\ref{main-sec:finite-conc-methods}).}
  \label{tab:high-conc-1M-composition}
  \centering
  \begin{tabular*}{\linewidth}{@{\extracolsep{\fill}}l l c c c@{}}
    \toprule
    Salt & Model & $n_\mathrm{cation}$ & $n_\mathrm{anion}$ & $n_\mathrm{water}$ \\
    \midrule
    \multirow{3}{*}{CaCl$_2$}
      & PET-MAD-1.5-S  & 10 & 20 & 506 \\
      & PET-SOL-S      & 10 & 20 & 506 \\
      & PET-SOL-S + D3 &  9 & 18 & 509 \\
    \midrule
    \multirow{3}{*}{NaCl}
      & PET-MAD-1.5-S  & 10 & 10 & 539 \\
      & PET-SOL-S      & 10 & 10 & 509 \\
      & PET-SOL-S + D3 &  9 &  9 & 511 \\
    \midrule
    \multirow{3}{*}{CsCl}
      & PET-MAD-1.5-S  & 10 & 10 & 496 \\
      & PET-SOL-S      & 10 & 10 & 496 \\
      & PET-SOL-S + D3 &  9 &  9 & 500 \\
    \midrule
    \multirow{3}{*}{{MgCl$_2$}}
      & {PET-MAD-1.5-S}  & {9} & {18} & {513} \\
      & {PET-SOL-S}      & {9} & {18} & {513} \\
      & {PET-SOL-S + D3} & {9} & {18} & {513} \\
    \bottomrule
  \end{tabular*}
\end{table}
\clearpage
\section{Water--water hydrogen-bond dynamics}
\label{sec:hbond-methods}

The persistence of the water--water hydrogen-bond network {is} quantified with the
intermittent hydrogen-bond correlation function of Luzar and Chandler~\cite{luzar_hydrogen-bond_1996}.
Two water molecules are taken as hydrogen bonded if their oxygen--oxygen distance is at most
$3.5$\,\AA{} and the angle between the donor O--H bond and the O$\cdots$O vector is at most
$30^\circ$~\cite{luzar_hydrogen-bond_1996}; hydrogens are assigned to their donor oxygen within
$1.2$\,\AA. Candidate bonds {are} detected with \texttt{MDAnalysis}'s
\texttt{HydrogenBondAnalysis}~\cite{michaudagrawal_mdanalysis_2011,gowers_mdanalysis_2016} and the
angular criterion {is} applied to the minimum-image positions of every {analyzed} frame. For each
donor--acceptor pair a Boolean indicator $h(t)$ {is} sampled every $0.1$\,ps along the production
trajectories. Each bond present at a time origin $t_0$ is assigned to a population: the cation
(anion) shell if the oxygen of either water lies within the first minimum of the cation--O
(anion--O) radial distribution function of the same system, and bulk if neither does. The
assignment is made only at $t_0$, so that later exchange of a water out of the shell does not
terminate $h(t)$. The correlation function of each population,
\begin{equation}
C_\mathrm{HB}(t) = \frac{\sum h(t_0)\,m(t_0)\,h(t_0+t)}{\sum h(t_0)\,m(t_0)},
\end{equation}
with $m(t_0)=1$ for bonds in that population, is accumulated over all pairs, time origins and the
four replicas before dividing. We report the relaxation time
$\tau_\mathrm{HB}=\int_0^{100\,\mathrm{ps}} C_\mathrm{HB}(t)\,\mathrm{d}t$, which does not depend on the
choice of a fitting function, with the standard error of the per-replica integrals, and quantify
ion effects by the ratio $\tau_\mathrm{HB}^\mathrm{shell}/\tau_\mathrm{HB}^\mathrm{bulk}$.

\begin{table}[htbp]
  \caption{Hydration-shell dynamics of the $\approx1$\,M solutions: hydrogen-bond relaxation time in the first
  hydration shell of the cation and of Cl$^-$ relative to bulk water,
  $\tau_\mathrm{HB}^\mathrm{shell}/\tau_\mathrm{HB}^\mathrm{bulk}$ (Sec.~\ref{sec:hbond-methods}), and the mean
  residence time $\langle\tau\rangle$ of water in the first shell of the cation and of Cl$^-$, computed as in the
  dilute limit (Sec.~\ref{main-sec:mrt-methods}) with the shell cutoff taken from the RDFs of each solution.
  Uncertainties are standard errors of the per-replica ratios ($\tau_\mathrm{HB}$) and over the ion instances
  ($\langle\tau\rangle$). As for the reorientation (Sec.~\ref{main-sec:reorientation-methods}), the PET-MAD-1.5-S NaCl
  replica containing an {autoionized} H$_3$O$^+$/OH$^-$ pair is excluded from $\langle\tau\rangle$.}
  \label{tab:si-hbond-ratios}
  \centering
  \begin{tabular*}{\linewidth}{@{\extracolsep{\fill}}l l c c c c@{}}
    \toprule
    & & \multicolumn{2}{c}{$\tau_\mathrm{HB}^\mathrm{shell}/\tau_\mathrm{HB}^\mathrm{bulk}$} & \multicolumn{2}{c}{$\langle\tau\rangle$ (ps)} \\
    Salt & Model & Cation shell & Cl$^-$ shell & Cation shell & Cl$^-$ shell \\
    \midrule
        \multirow{3}{*}{CsCl (Cs$^+$)}
      & PET-MAD-1.5-S & $0.97 \pm {<}0.01$ & $0.96 \pm {<}0.01$ & $4.2 \pm {<}0.1$ & $5.0 \pm {<}0.1$ \\
      & PET-SOL-S & $0.96 \pm {<}0.01$ & $0.95 \pm {<}0.01$ & $4.3 \pm {<}0.1$ & $5.0 \pm {<}0.1$ \\
      & PET-SOL-S + D3 & $1.00 \pm {<}0.01$ & $0.97 \pm {<}0.01$ & $5.0 \pm {<}0.1$ & $4.5 \pm {<}0.1$ \\
    \midrule
    \multirow{3}{*}{NaCl (Na$^+$)}
      & PET-MAD-1.5-S & $0.94 \pm {<}0.01$ & $0.97 \pm 0.01$ & $13.5 \pm 0.1$ & $5.1 \pm {<}0.1$ \\
      & PET-SOL-S & $0.94 \pm {<}0.01$ & $0.95 \pm {<}0.01$ & $13.3 \pm 0.1$ & $5.2 \pm {<}0.1$ \\
      & PET-SOL-S + D3 & $1.02 \pm {<}0.01$ & $0.98 \pm {<}0.01$ & $13.9 \pm 0.1$ & $4.6 \pm {<}0.1$ \\
    \midrule
    \multirow{3}{*}{CaCl$_2$ (Ca$^{2+}$)}
      & PET-MAD-1.5-S & $1.15 \pm {<}0.01$ & $1.00 \pm {<}0.01$ & $93.9 \pm 1.8$ & $5.6 \pm {<}0.1$ \\
      & PET-SOL-S & $1.17 \pm {<}0.01$ & $1.01 \pm {<}0.01$ & $97.7 \pm 1.4$ & $5.6 \pm {<}0.1$ \\
      & PET-SOL-S + D3 & $1.26 \pm 0.01$ & $1.02 \pm {<}0.01$ & $79.2 \pm 1.2$ & $5.2 \pm {<}0.1$ \\
    \midrule
    \multirow{3}{*}{MgCl$_2$ (Mg$^{2+}$)}
      & PET-MAD-1.5-S & $1.89 \pm {<}0.01$ & $1.10 \pm {<}0.01$ & -- & $5.8 \pm {<}0.1$ \\
      & PET-SOL-S & $1.89 \pm 0.01$ & $1.10 \pm {<}0.01$ & -- & $5.9 \pm {<}0.1$ \\
      & PET-SOL-S + D3 & $2.03 \pm {<}0.01$ & $1.12 \pm {<}0.01$ & -- & $5.4 \pm {<}0.1$ \\
    \bottomrule

  \end{tabular*}
\end{table}
Water--water hydrogen-bond dynamics {(Sec.~\ref{sec:hbond-methods})} are slowed in the first shells of the divalent cations relative to bulk water, by 15--26\,\% for Ca$^{2+}$ and by a factor of 1.9--2.0 for Mg$^{2+}$, whereas the shells of Na$^+$ and Cs$^+$ and the Cl$^-$ shells in CsCl, NaCl and CaCl$_2$ stay within 7\,\% of bulk in all three models; in MgCl$_2$ the Cl$^-$ shell is slowed by 10--12\,\% (Table~\ref{tab:si-hbond-ratios}).

\clearpage
\section{FeCl$_x$ series}
\label{sec:multivalent}

A machine-learning potential trained without an explicit notion of formal oxidation
state could, in principle, learn a spuriously stoichiometry-dependent description of a
multivalent cation: for example, representing Fe differently depending on how many
chloride counter-ions happen to be nearby, rather than on a single, continuous
potential-energy surface. In order to investigate this, we {simulate} a small Fe--Cl series --- one
Fe cation together with $n = 0$ to $4$ Cl$^-$ counter-ions packed with 256
water molecules into the same box (Sec.~\ref{main-sec:single-ion-methods}) --- and {compute} the
Fe--O RDF for each $n$ with the protocol of Sec.~\ref{main-sec:rdf-methods}.

\begin{figure}[htbp]
  \centering
  \includegraphics[width=0.6\linewidth]{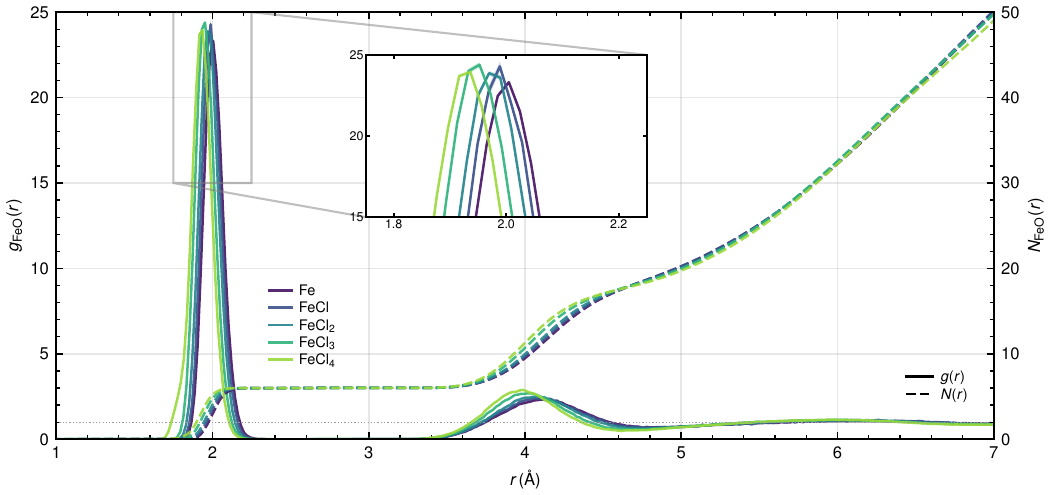}
  \caption{Fe--O radial distribution function $g(r)$ (solid) and cumulative
  coordination number $N(r)$ (dashed) for a single Fe cation with $n=0,1,2,3,4$ Cl$^-$ counter-ions in water, computed with PET-SOL-S.}
  \label{fig:fecl-rdf}
\end{figure}

Figure~\ref{fig:fecl-rdf} shows the result. For every $n$, Fe is octahedrally coordinated by six
water molecules ($N(r)=6.0$ beyond the first peak) and no Cl$^-$ enters its first shell. The Fe--O peak
lies between ${r_\mathrm{min}}=2.01$\,\AA{} ($n=0$) and $1.94$\,\AA{} ($n=4$), close to the experimental
Fe--O distance of hydrated Fe$^{3+}$ ($\approx2.0$\,\AA) and clearly below that of Fe$^{2+}$
($\approx2.1$\,\AA)~\cite{ohtaki_structure_1993}. Fe is therefore described as Fe$^{3+}$ for every $n$,
including $n=0$, where the box contains no counter-ion at all: the model, which carries no charge
information, does not infer the oxidation state from the counter-ions but retains the Fe$^{3+}$
description learned from the {solvated configurations of MAD-SOL}, in which Fe appears {only} with formal charge $+3$. Adding
Cl$^-$ shortens the Fe--O distance only gradually, by $\approx0.017$\,\AA{} per counter-ion and without
any discontinuity, as expected for a single, consistent potential-energy surface with a small
electrostatic effect of the surrounding anions. Conversely, the model cannot describe Fe$^{2+}$ without
additional training data.

\clearpage
\section{Uncertainty quantification}
\label{subsec:uq}
Throughout this work, model uncertainties {are} computed from the {last-layer prediction rigidity (LLPR)} formalism \cite{bigi+24mlst}. This approach treats the last layer as Bayesian {linear regression}, sampling weights from a normal distribution around the optimized weights with covariance $\alpha^2 \left(\mathbf{F}^\top \mathbf{F} + \varsigma^2 \mathbf{I}\right)^{-1}$, where $\mathbf{F}$ is the matrix of last-layer features of the training structures, $\varsigma$ is a regularization parameter, and $\alpha$ is a scalar calibration factor fitted on a held-out validation set by minimizing the negative log-likelihood. Drawing $M{=64}$ weight sets yields, for every frame, an ensemble of energy predictions $\{V_m\}_{m=1}^{M}$, whose spread reflects the uncertainty of the model at that configuration. To propagate this uncertainty to ensemble averages, the trajectory generated with the {committee-mean} potential $\bar{V}$ {is} reweighted to each ensemble member following Ref.~\cite{imba+21jcp}{. The probability density of a collective variable $s(q)$ for committee member $i$ is}
\begin{align}
    {p_i(s)} = \frac{\langle \delta w_i \rangle _{\bar{V}}}{\langle w_i \rangle _{\bar{V}}}{,}
\end{align}
where the weights for each committee member $i$ of configuration $q$ are defined as $w_i(q)=e^{-\beta {\Delta V_i(q)}}${, with $\Delta V_i(q)=V_i(q)-\bar{V}(q)$,} and $\delta$ is short for the Dirac delta $\delta(s(q)-s)$.
The authors {of Ref.~\cite{imba+21jcp} proposed} a {first-order} cumulant expansion in order to facilitate sampling of the exponentiated potential difference. When dealing with distributions (such as the RDF) that approach is not applicable, given the Gaussian error assumption. We thus perform the cumulant expansion in log space and operate on the {potential} of {mean force} (PMF). {Writing $\langle\delta w_i\rangle_{\bar{V}}$ as the average of $w_i$ restricted to configurations with $s(q)=s$, $\langle w_i\rangle_{\bar{V}|s}$, times the unweighted density $p(s)=\langle\delta\rangle_{\bar{V}}$,} we find
\begin{align}
    p_i(s) &= \frac{\langle w_i \rangle _{\bar{V}|s}\langle \delta \rangle_{\bar{V}}}{\langle w_i \rangle _{\bar{V}}}.
\end{align}
In log space this becomes
\begin{align}
    {\ln}\,p_i(s)= {\ln}\,p(s) + {\ln} \langle w_i \rangle _{\bar{V}|s} - {\ln}{\langle w_i \rangle _{\bar{V}}}{,}
\end{align}
where we identify $\beta F_i(s)=-{\ln}\,p_i(s)${. Expanding} to first order {in $\Delta V_i$ gives}
\begin{align}
    {\ln}\,p_i(s) \approx {\ln}\,p(s) - \beta\langle  \Delta V_i\rangle _{\bar{V}|s} + \beta \langle \Delta V_i \rangle _{\bar{V}}.
\end{align}
Dropping terms that {do not} depend on $s$, the PMF of committee member $i$ can be estimated as
\begin{align}
    F_i(s) \approx F(s) + \langle  \Delta V_i\rangle _{\bar{V}|s}\,.
\end{align}

\section{Bulk solvents: densities compared with experiment and other models}
\label{sec:si-solvent-density-models}

\begin{figure*}[htbp]
  \centering
  \includegraphics[width=\textwidth]{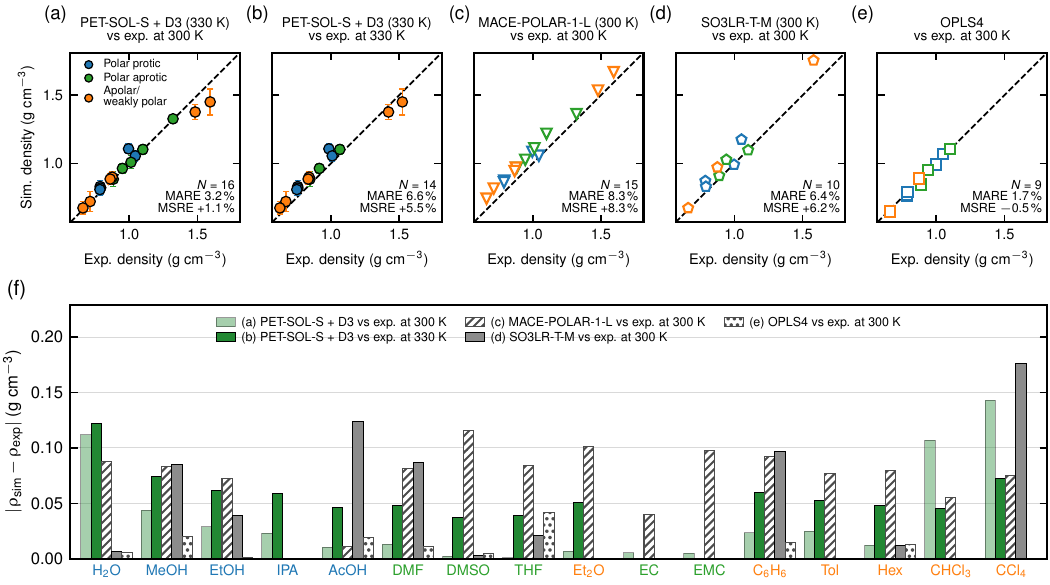}
  \caption{Liquid densities compared with experiment. PET-SOL-S + D3 at 330\,K against experiment at room temperature (a; Table~\ref{tab:si-solvent-properties-rt}) and at 330\,K (b; Table~\ref{main-tab:simulated_solvent_properties_330K}; no 330\,K reference for ethylene carbonate and ethyl methyl carbonate). (c) MACE-POLAR-1-L (298--317\,K)~\cite{batatia_mace-polar-1_2026}, (d) SO3LR-T-M (300\,K)~\cite{kabylda2026tauri} and (e) the classical force field OPLS4, as reference simulation data quoted in Ref.~{\cite{kabylda2026tauri}}, each against the experimental densities quoted in Refs.~{\cite{batatia_mace-polar-1_2026,kabylda2026tauri}}. Each panel gives the number of liquids $N$ and the mean absolute (MARE) and mean signed (MSRE) relative errors; the models {are} tested on different sets of liquids, so these are not directly comparable. Error bars are the LLPR uncertainty of PET-SOL-S + D3; the statistical uncertainties of SO3LR-T-M are at most 0.003\,g\,cm$^{-3}$ and are not shown. (f) Absolute deviation $|\rho_\mathrm{sim}-\rho_\mathrm{exp}|$ per liquid for (a)--(e); a missing bar means no data.}
  \label{fig:si-solvent-density-models}
\end{figure*}

\begin{table*}[htbp]
  \caption{As Table~\ref{main-tab:simulated_solvent_properties_330K} of the main text, with the experimental densities, viscosities and self-diffusion coefficients at room temperature.}
  \label{tab:si-solvent-properties-rt}
  \centering
  \begin{tabular*}{\linewidth}{@{\extracolsep{\fill}}l c c c c c c@{}}
    \toprule
    Solvent (model) & $\rho$ & Expt. $\rho$ & $\eta$ & Expt. $\eta$ & $D$ & Expt. $D$ \\
     & (g cm$^{-3}$) & (g cm$^{-3}$) & (mPa $\cdot$ s) & (mPa $\cdot$ s) & ($10^{-9}$\,m$^2$\,s$^{-1}$) & ($10^{-9}$\,m$^2$\,s$^{-1}$) \\
    \midrule
        Water & $1.11 \pm 0.04$ & $0.995$ & $0.68 \pm 0.03$ & $0.89$ & $3.22 \pm 0.03$ & $2.3$ \\
    Water (PET-SOL-S) & $0.99 \pm 0.04$ & $0.995$ & $0.67 \pm 0.04$ & $0.89$ & $3.35 \pm 0.04$ & $2.3$ \\
    Water (PET-MAD-1.5-S) & $0.9982 \pm 0.0003$\footnote{No LLPR evaluation; block standard error of the density.} & $0.995$ & $0.70 \pm 0.03$ & $0.89$ & $3.21 \pm 0.04$ & $2.3$ \\
    Water (PET-MAD-1.5-S + D3) & $1.11 \pm 0.05$ & $0.995$ & $0.71 \pm 0.04$ & $0.89$ & $3.09 \pm 0.03$ & $2.3$ \\
    Methanol & $0.83 \pm 0.05$ & $0.7866$ & $0.49 \pm 0.04$ & $0.55$ & $2.98 \pm 0.08$ & $2.4$ \\
    Ethanol & $0.82 \pm 0.04$ & $0.7893$ & $0.63 \pm 0.08$ & $1.105$ & $1.47 \pm 0.08$ & $1.08$ \\
    Propan-2-ol & $0.81 \pm 0.04$ & $0.78509$ & $1.2 \pm 0.2$ & $2.045$ & $0.86 \pm 0.05$ & $0.589$ \\
    Acetic acid & $1.06 \pm 0.04$ & $1.0446$ & $0.66 \pm 0.04$ & $1.06$ & $1.47 \pm 0.04$ & $1.2$ \\
    Acetic acid (PET-MAD-1.5-S + D3) & $1.06 \pm 0.07$ & $1.0446$ & $1.0 \pm 0.2$ & $1.06$ & $1.35 \pm 0.05$ & $1.2$ \\
    N,N-dimethylformamide & $0.96 \pm 0.03$ & $0.95$ & $0.90 \pm 0.08$ & $0.8586$ & $1.80 \pm 0.03$ & $1.62$ \\
    Dimethyl sulfoxide & $1.10 \pm 0.04$ & $1.1000$ & $1.6 \pm 0.2$ & $1.968$ & $1.00 \pm 0.03$ & $0.73$ \\
    Tetrahydrofuran & $0.88 \pm 0.06$ & $0.8833$ & $0.46 \pm 0.02$ & $0.4631$ & $3.39 \pm 0.07$ & $2.75$ \\
    Diethyl ether & $0.72 \pm 0.07$ & $0.7134$ & $0.23 \pm 0.01$ & $0.222$ & $5.7 \pm 0.1$ & $5.5$ \\
    Ethylene carbonate & $1.33 \pm 0.03$ & $1.3214$\textsuperscript{b} & $2.3 \pm 0.2$ & $1.8653$\footnote{Expt. at 313\,K.} & $0.75 \pm 0.03$ & -- \\
    Ethyl methyl carbonate & $1.01 \pm 0.05$ & $1.013$ & $0.60 \pm 0.07$ & $0.65$ & $2.3 \pm 0.1$ & $2.20$ \\
    Benzene & $0.90 \pm 0.04$ & $0.8756$ & $0.86 \pm 0.06$ & $0.604$ & $1.93 \pm 0.05$ & $2.14$ \\
    Benzene (PET-MAD-1.5-S + D3) & $0.89 \pm 0.05$ & $0.8756$ & $0.63 \pm 0.08$ & $0.604$ & $2.35 \pm 0.07$ & $2.14$ \\
    Toluene & $0.89 \pm 0.04$ & $0.86$ & $0.55 \pm 0.03$ & $0.5542$ & $2.28 \pm 0.05$ & $2.30$ \\
    Hexane & $0.67 \pm 0.05$ & $0.6606$ & $0.30 \pm 0.04$ & $0.2952$ & $4.4 \pm 0.2$ & $4.2$ \\
    Chloroform & $1.38 \pm 0.05$ & $1.484$ & $0.37 \pm 0.02$ & $0.539$ & $3.66 \pm 0.07$ & $2.34$ \\
    Chloroform (PET-MAD-1.5-S + D3) & $1.4 \pm 0.1$ & $1.484$ & $0.32 \pm 0.02$ & $0.539$ & $4.23 \pm 0.08$ & $2.34$ \\
    Tetrachloromethane & $1.45 \pm 0.10$ & $1.594$ & $0.47 \pm 0.02$ & $0.91284$ & $2.49 \pm 0.04$ & $1.29$ \\
    \bottomrule

  \end{tabular*}
\end{table*}

Figure~\ref{fig:si-solvent-density-models} compares the densities of PET-SOL-S + D3 with experiment at room temperature (Table~\ref{tab:si-solvent-properties-rt}) and at 330\,K, and with those reported for MACE-POLAR-1-L, SO3LR-T-M and OPLS4. Against experiment at 330\,K, PET-SOL-S + D3 overestimates the density of 12 of the 14 liquids, by 3.5 to 12\,\%, and underestimates those of chloroform ($-3.2$\,\%) and tetrachloromethane ($-4.8$\,\%). Against room-temperature experiment, 11 of the 16 liquids are within 3\,\%; the exceptions are water ($+11$\,\%), methanol ($+5.6$\,\%), ethanol ($+3.7$\,\%), chloroform ($-7.2$\,\%) and tetrachloromethane ($-9.0$\,\%). MACE-POLAR-1-L overestimates all 15 of its liquids, by 1 to 14\,\%. SO3LR-T-M deviates by less than 1\,\% for water and DMSO and by up to 12\,\% for the other liquids, all but one of them overestimated. OPLS4 reproduces its nine liquids within 5\,\% (MARE 1.7\,\%).

\section{Bulk solvents: self-diffusion coefficients}
\label{sec:si-solvent-diffusion}

\begin{figure}[htbp]
  \centering
  \includegraphics{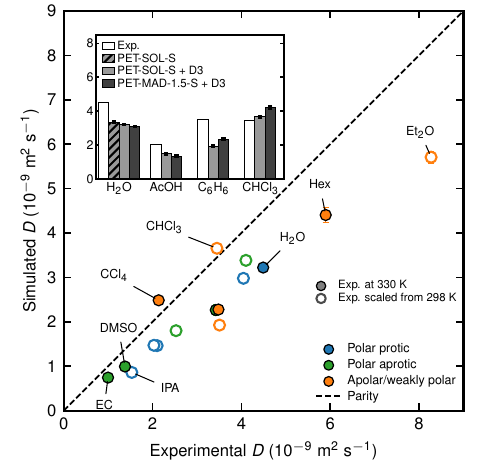}
  \caption{Self-diffusion coefficients of the bulk solvents simulated with PET-SOL-S + D3 at 330\,K against experiment at 330\,K. Filled symbols: experimental values measured near 330\,K, from published fits covering 330\,K, or extrapolated by 7\,K (ethyl methyl carbonate); open symbols: estimated from the 298\,K value by scaling with $T/\eta$. Simulated values are Yeh--Hummer corrected with the model's own viscosity; error bars combine the block standard error with the propagated viscosity uncertainty. Inset: water, acetic acid, benzene and chloroform with the other models.}
  \label{fig:si-solvent-diffusion}
\end{figure}

\begin{figure}[htbp]
  \centering
  \includegraphics{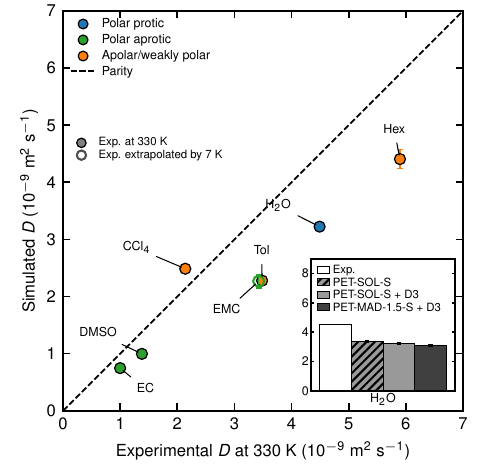}
  \caption{As Fig.~\ref{fig:si-solvent-diffusion}, restricted to the seven liquids with experimental data at 330\,K: measured near 330\,K (DMSO, toluene, ethylene carbonate), published fits covering 330\,K (water, hexane, tetrachloromethane), or extrapolated by 7\,K (ethyl methyl carbonate, open symbol). Inset: water with all models.}
  \label{fig:si-solvent-diffusion-measured}
\end{figure}

Molecular self-diffusion coefficients {are} obtained from the NVT production trajectories used for the viscosities (330\,K, 5\,ns, frames every 0.05\,ps). Molecules {are} identified from the bonded topology of the first frame, and their {center-of-mass} positions {are} unwrapped by accumulating minimum-image displacements between frames. The mean-squared displacement, taken relative to the {center} of mass of the whole system and averaged over molecules and time origins, {is} fitted linearly between 50 and 500\,ps, $D(L)=\mathrm{slope}/6$. The statistical uncertainty is the standard error over five consecutive blocks, each fitted between 20 and 200\,ps. $D(L)$ {is} corrected for finite size as described in Sec.~\ref{main-sec:diffusion-methods}~\cite{yeh_system-size_2004}, with the box length and the model's own viscosity of the same liquid (Table~\ref{main-tab:simulated_solvent_properties_330K}). The viscosity uncertainty {is} propagated to first order, $\sigma(\Delta D_\mathrm{YH}) = \Delta D_\mathrm{YH}\,\sigma_\eta/\eta$, and added in quadrature.

Experimental self-diffusion coefficients at 298\,K are taken from the compilation of Ref.~{\cite{kabylda2026tauri}} for water, methanol, ethanol, acetic acid, DMF, DMSO, THF, benzene, hexane and tetrachloromethane, from the pulsed-field-gradient NMR measurements of Ref.~{\cite{baba2022}} for propan-2-ol, diethyl ether and chloroform, from Ref.~{\cite{harris2015}} for toluene and from Ref.~{\cite{han2014}} for ethyl methyl carbonate (read off their figure). At 330\,K, measured values {are} interpolated for DMSO and toluene~\cite{harris2015} and ethylene carbonate~\cite{zittlau2024}; for water, hexane and tetrachloromethane, published fits covering 330\,K {are} used~\cite{holz2000,douglass1958,vogel1981,suarez-iglesias2015}; for ethyl methyl carbonate, the data of Ref.~{\cite{han2014}} {are} extrapolated by 7\,K. For the remaining nine liquids no data near 330\,K {are available}, and the 298\,K value {is} scaled as $D(330\,\mathrm{K}) = D(298\,\mathrm{K})\,(330/298.15)\,\eta(298\,\mathrm{K})/\eta(330\,\mathrm{K})$ with the experimental viscosities of Table~\ref{main-tab:simulated_solvent_properties_330K}. For water, this scaling gives a value 3\,\% above the fit of Ref.~{\cite{holz2000}}.

Against experiment at 330\,K, PET-SOL-S + D3 gives smaller diffusion coefficients for 14 of the 16 liquids, with a mean signed deviation of $-25$\,\% and a mean absolute deviation of 27\,\% (Fig.~\ref{fig:si-solvent-diffusion}); restricted to the seven liquids with experimental data at 330\,K (Fig.~\ref{fig:si-solvent-diffusion-measured}), the values are $-23$\,\% and 26\,\%. Chloroform ($+10$\,\%) and tetrachloromethane ($+14$\,\%) diffuse faster than in experiment. PET-MAD-1.5-S + D3 gives $-31$\,\% for water, $-33$\,\% for acetic acid, $-31$\,\% for benzene and $+24$\,\% for chloroform, and PET-SOL-S without D3 $-29$\,\% for water.

\section{Bulk water structure}
\label{sec:si-water-rdf}

\begin{figure*}[htbp]
  \centering
  \includegraphics{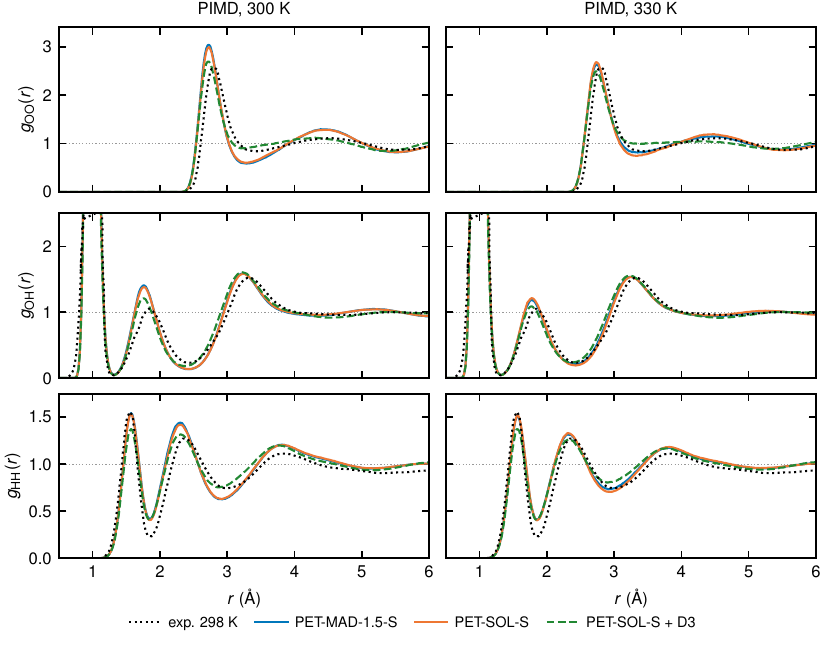}
  \caption{Quantum bulk-water radial distribution functions against experiment, produced at (a) \SI{300}{K} and (b) \SI{330}{K}, for PET-MAD-1.5-S and PET-SOL-S, the latter with and without the D3 dispersion correction. Top: $g_\mathrm{OO}(r)$. Middle: $g_\mathrm{OH}(r)$. Bottom: $g_\mathrm{HH}(r)$.}
  \label{fig:si-pimd-water-rdf}
\end{figure*}

Most of the simulations in this work {are} performed at {$330$\,K, which speeds up slow processes such as water exchange and the decay of stress correlations (Sec.~\ref{main-sec:ion-protocol}). To assess how this choice affects the structure of bulk water, we compare RDFs at $300$\,K and $330$\,K with experiment at $298$\,K.} {SCAN-based} potentials are known to {overstructure} water at {room temperature} and {to raise its} melting {temperature by about $30$\,K~\cite{piaggi_phase_2021}.} {To separate this effect from that of nuclear quantum effects, which are neglected in the classical simulations of the main text, and to match the experimental} $g_\mathrm{HH}(r)$ and {$g_\mathrm{OH}(r)$,} nuclear quantum effects are included through path-integral molecular dynamics simulations {(Fig.~\ref{fig:si-pimd-water-rdf})}.
Trajectories {are} obtained from {NPT simulations of about $100$\,ps.} The PIGLET~\cite{ceri-mano12prl, ceri+09prl2} thermostat {is} adopted to accelerate the simulation by {reducing} the {required} number of ring-polymer beads to 8.
{Even with nuclear quantum effects included, the models without dispersion} clearly {overstructure} water at $300$\,K{, whereas at} $330$\,K {the} O--O RDF {agrees with experiment}. {As for the} ion--O {RDFs,} D3 dispersion leads to less depletion after the first solvation shell and a weaker second solvation shell. This {is consistent} with the unphysically high density of bulk water {with PET-SOL-S + D3 (Fig.~\ref{main-fig:solvent_properties_parity_plot}).} 

\section{Model fine-tuning for water autoionization}
\label{sec:si-autoionization}
Two versions of {the dataset of} Ref.~\cite{cheng_ab_2019} {are} used{: the original one, labeled with revPBE0-D3, and one that we relabel with r$^{2}$SCAN.}
Both {are} used in the fine-tuning.
The fine-tuning is conducted with \texttt{metatrain}, and the full fine-tuning scheme {is} used.
The models are fine-tuned for 100 epochs.
The learning rate is initially $10^{-4}$ and is scheduled by cosine annealing.
The datasets are randomly divided 80:20 into training and validation sets.
The model fine-tuned with the r$^2$SCAN dataset {reaches} a per-atom energy MAE (RMSE) of  {0.29 (0.45)} meV~atom$^{-1}$ and a force MAE (RMSE) of {15.02 (27.31)} meV~\AA$^{-1}$ on the validation set.
The model fine-tuned with the revPBE0-D3 dataset {reaches} a per-atom energy MAE (RMSE) of  {0.64 (0.94)} meV~atom$^{-1}$ and a force MAE (RMSE) of {20.50 (33.35)} meV~\AA$^{-1}$ on the validation set.

\clearpage

\end{document}